\documentclass[twocolumn,epjc3]{svjour3mod}  
\journalname{Eur. Phys. J. C}
\usepackage[utf8]{inputenc}
\usepackage{epsfig,amsfonts,amssymb,latexsym,amsmath,bm,color,array,graphics,dsfont}
\usepackage{enumitem} 
\usepackage{amsmath}
\usepackage{amssymb}
\usepackage{braket} 
\usepackage{lastpage}
\usepackage{graphicx}
\usepackage[dvipsnames,svgnames]{xcolor}
\usepackage[colorlinks,citecolor=blue,urlcolor=blue,linkcolor=blue,breaklinks]{hyperref}
\usepackage{balance,cite}
\usepackage{booktabs}
\usepackage{multirow}
\usepackage{subcaption}
\usepackage{csquotes}
\usepackage[normalem]{ulem}
\usepackage{siunitx}
\usepackage{orcidlink}

\newcommand{\diff}{\text{d}}

\newcommand{\thr}{\text{thr}}

\newcommand{\PSF}{\rho}
\newcommand{\CBF}{\xi}
\newcommand{\STR}{\beta}
\newcommand{\TF}{B}
\newcommand{\VF}{\gamma}
\newcommand{\VP}{\Pi^{\text{SM}}}

\newcommand{\bg}{\mathrm{B}}
\newcommand{\res}{\mathrm{R}}
\newcommand{\ch}{\mathrm{C}}

\newcommand{\Id}{\mathds{1}}
\newcommand{\disc}{\mathrm{disc}\,}
\newcommand{\diag}{\mathrm{diag}}
\renewcommand{\Re}{\mathrm{Re}}
\renewcommand{\Im}{\mathrm{Im}}
\renewcommand{\det}{\mathrm{det}}
\newcommand{\tr}{\mathrm{tr}}

\newcommand{\REAL}{\mathds{R}}

\newcommand{\pipi}{{\pi\pi}}
\newcommand{\piomega}{{\pi^0 \omega}}
\newcommand{\KKbar}{{K\bar{K}}}
\newcommand{\etarho}{{\eta\rho}}
\newcommand{\piK}{{\pi K}}
\newcommand{\KstarK}{{K^*K}}
\newcommand{\epluseminus}{{e^+ e^-}}
\newcommand{\fourpi}{{4\pi}}
\newcommand{\aonepi}{{a_1 \pi}}
\newcommand{\pipieta}{{\pi\pi\eta}}

\newcommand{\Fcal}{\mathcal{F}}
\newcommand{\Lcal}{\mathcal{L}}
\newcommand{\Mcal}{\mathcal{M}}

\newcommand{\Scal}{\mathcal{S}}
\newcommand{\Tcal}{\mathcal{T}}

\newcommand{\widthfactor}[2]{\left(\frac{M_{#1}^2 - M_{#2}^2}{M_{#1}}\right)^3}

\newcommand{\Omnes}{Omn\`es}
\newcommand{\Kallen}{K\"all\'en}

\newcommand{\FpiV}{F_\pi^V}

\newcommand{\Mpi}{M_\pi}
\newcommand{\Mpizero}{M_{\pi^0}}
\newcommand{\MK}{M_K}
\newcommand{\Mrho}{M_\rho}
\newcommand{\Momega}{M_\omega}

\newcommand{\GeV}{\,\text{GeV}}
\newcommand{\MeV}{\,\text{MeV}}

\renewcommand{\Re}{\mathrm{Re}\,}
\renewcommand{\Im}{\mathrm{Im}\,}
\renewcommand{\det}{\mathrm{det}}

\allowdisplaybreaks[1]

\numberwithin{equation}{section}

\usepackage{soul}

\newcommand{\citePIPIfromBABAR}{\cite{BaBar:2009wpw,BaBar:2012bdw}}
\newcommand{\citePIPIfromKLOE}{\cite{KLOE:2008fmq, KLOE:2010qei, KLOE:2012anl, KLOE-2:2017fda}}
\newcommand{\citePIPIfromCMD}{\cite{CMD-3:2023alj,CMD-3:2023rfe}}

\newcommand{\citePRODUCTIONPIOMEGA}{\cite{BaBar:2017zmc, CMD-2:2003bgh, Achasov:2000wy, Achasov:2016zvn}}
\newcommand{\citeDECAYPIOMEGA}{\cite{NA60:2009una, NA60:2016nad}}

\newcommand{\citeALLFOURPI}{\cite{BaBar:2017zmc, BaBar:2012sxt}}

\usepackage{pgf}

\everymath=\expandafter{\the\everymath\displaystyle}
\usepackage{amsmath}
\ifdefined\pdftexversion\else  % non-pdftex case.
\usepackage{fontspec}
\fi
\usepackage{import}

\begin{document}
\emergencystretch 3em

\title{The pion vector form factor with inelasticities}

\author{G.~Chanturia\thanksref{add4,e1}\,\orcidlink{0000-0002-3706-7247} \and \nolinebreak[4]
L.~A.~Heuser\thanksref{add4,e2}\,\orcidlink{0009-0006-0410-6269}
\and \nolinebreak[4]
C.~Hanhart\thanksref{add1}\,\orcidlink{0000-0002-3509-2473}
\and \nolinebreak[4]
M.~Hoferichter\thanksref{add3}\,\orcidlink{0000-0003-1113-9377}
\and \nolinebreak[4]
B.~Kubis\thanksref{add4}\,\orcidlink{0000-0002-1541-6581}}

\thankstext{e1}{e-mail:~\href{mailto:chanturia@hiskp.uni-bonn.de}{chanturia@hiskp.uni-bonn.de}}
\thankstext{e2}{e-mail:~\href{mailto:heuser@hiskp.uni-bonn.de}{heuser@hiskp.uni-bonn.de}}

\institute
{Helmholtz-Institut f\"ur Strahlen- und Kernphysik, Bethe Center for Theoretical Physics, and Cluster of Excellence  ``Color~meets Flavor,'' Universit\"at Bonn, 53115 Bonn, Germany \label{add4}
\and
Forschungszentrum J\"ulich, Institute for Advanced Simulation and Cluster of Excellence  ``Color meets Flavor,'' 52425 J\"ulich, Germany \label{add1}
\and
Albert Einstein Center for Fundamental Physics, Institute for Theoretical Physics, University of Bern, Sidlerstrasse 5, 3012~Bern, Switzerland \label{add3}
}
\date{}

\maketitle

\begin{abstract}
While a precise understanding of hadronic amplitudes in the resonance region constitutes a challenging problem in general, this applies particularly in situations in which a large number of hadronic channels is relevant, such as the pion vector form factor for energies above $1\GeV$. In this regime, its unitarity relation is no longer dominated by elastic $\pi\pi$ intermediate states, and inelastic channels start to play a major role. We develop a coupled-channel formalism that allows for their description respecting constraints from analyticity and unitarity, and demonstrate its application to the pion vector form factor accounting for $\pi\pi$, $4\pi$, $K \bar K$, $\eta\pi\pi$, and $\pi K\bar K$ intermediate states, separating the $4\pi$ channel into a resonant $\pi\omega$ contribution and a non-resonant remainder approximated by $a_1\pi$. We perform extensive fits to the available data to assess the performance of this approach, to be able to quantify overall consistency with the data base. As key application, we study to which extent the current contradictory high-precision data for $e^+e^-\to\pi^+\pi^-$ can be reconciled with data on the various exclusive channels.
\end{abstract}

\section{Introduction}

General principles of the strong interaction, most notably unitarity and analyticity, entail strong constraints on the form of hadronic amplitudes, especially in situations in which only a few channels are relevant~\cite{Battaglieri:2014gca}. Arguably the most compelling examples can be found in the context of form factors at low energies, and here the pion {vector form factor (VFF)} $F_\pi^V(s)$, defined via the current matrix element
\begin{equation}\label{eq:PVFF-def}
	\bra{\pi^+(q_1)\pi^-(q_2)}j_{\mu}^{(I=1)}\ket{0}=(q_1-q_2)_{\mu}F_\pi^V(s)\, ,
\end{equation}
where $j_\mu^{(I=1)} = (\bar{u}\gamma_\mu u-\bar{d}\gamma_\mu d)/2$ is the isovector vector current and $s=(q_1+q_2)^2$, best illustrates this paradigm. Up to the $\pi\omega$ threshold close to $1\GeV$, its unitarity relation is dominated by elastic $\pi\pi$ intermediate states~\cite{Lukaszuk:1973jd,Eidelman:2003uh}, in such a way that in combination with analyticity rigorous dispersive representations in terms of just a few parameters can be derived~\cite{DeTroconiz:2001rip,Leutwyler:2002hm,Colangelo:2003yw,deTroconiz:2004yzs,Ananthanarayan:2011xt,Ananthanarayan:2013zua,Ananthanarayan:2016mns,Hoferichter:2016duk,Hanhart:2016pcd,Colangelo:2018mtw,Colangelo:2020lcg,Colangelo:2021moe,Colangelo:2022prz,Stoffer:2023gba,RuizArriola:2024gwb,Leplumey:2025kvv}.
At higher energies, however, other intermediate states become relevant, and the pion VFF constitutes a particularly challenging case, since several additional channels need to be considered starting around similar thresholds. First, the $\pi\omega$ channel indeed dominates among the inelastic channels, but other $4\pi$ states cannot be ignored either. Moreover, the isovector $K\bar K$ channel couples to the $2\pi$ system, and also $\eta\pi\pi$ as well as $\pi K\bar K$ should be included for a complete description in the critical resonance region up to $2\GeV$.  Apart from phase-space considerations, clustering into resonance structures such as $4\pi\simeq a_1\pi$, $\eta\pi\pi\simeq \eta\rho$, and $\pi K\bar K\simeq K^*\bar K$ qualitatively explains why multi-hadron channels become relevant, rendering the development of a solid theoretical framework capable of describing all these channels rather challenging.

A key observation is that the most sizable inelastic effects ultimately trace back to resonance physics in the system under consideration, that is, the $\rho'\equiv \rho(1450)$ and $\rho''\equiv\rho(1700)$ as excitations of the $\rho(770)$ resonance that no longer predominantly decay to $2\pi$. To efficiently describe the inelastic channels, while maintaining consistency with both analyticity and unitarity of the entire amplitude and the stringent low-energy constraints on the elastic channel, a coupled-channel approach based on the two-potential formalism~\cite{Nakano:1982bc} was proposed in Ref.~\cite{Hanhart:2012wi}, with subsequent applications to other systems following a similar philosophy~\cite{Ropertz:2018stk,VonDetten:2021rax,Holz:2022hwz,Heuser:2024biq,Noel:2024ops}. In this work, we return to the pion VFF to extend the formalism from Ref.~\cite{Hanhart:2012wi} by explicit parameterizations for all hadronic channels that play a role in the $\rho'$, $\rho''$ region and perform a comprehensive phenomenological analysis of $\pi\pi$, $4\pi$, $K \bar K$, $\eta\pi\pi$, and $\pi K\bar K$ data sets.

Phenomenologically, interest in
the pion VFF derives primarily from the connection to the hadronic-vacuum-polarization (HVP) correction to the anomalous magnetic moment of the muon, given that the
$e^+e^- \to \pi^+\pi^-$ production cross section
\begin{equation}
	\sigma_{e^+e^- \to \pi^+\pi^-}(s) =
	\frac{\pi \alpha^2}{3s}
	\big[\sigma_\pi(s)\big]^{3}
	\big|F_{\pi}^V(s)\big|^2\,,
\end{equation}
with $\sigma_\pi(s)=\sqrt{1 - 4\Mpi^2/s}$, yields the dominant contribution to the master formula~\cite{Bouchiat:1961lbg,Brodsky:1967sr},
\begin{equation}\label{eq:hvp-dr}
	a_\mu^\text{HVP,\, LO} = \left(\frac{\alpha m_\mu}{3\pi}\right)^2 \int_{s_\text{thr}}^{\infty} \frac{\diff s}{s^2}\, \hat{K}(s)\, R(s) \, ,
\end{equation}
expressing the leading-order (LO) HVP contribution in terms of the photon-inclusive hadronic cross section $R(s) = \sigma[e^+e^- \to \text{hadrons}(+\gamma)]/\sigma_0$, $\sigma_0=4\pi\alpha^2/(3s)$, via a known kernel function $\hat K(s)$. Apart from the radiative channel $e^+e^-\to\pi^0\gamma$, which determines the integral threshold as $s_\text{thr}=M_{\pi^0}^2$, the $2\pi$ channel is the first channel to open, providing about $70\%$ of the entire integral. Accordingly,  the precision that can be achieved in data-driven evaluations of $a_\mu^\text{HVP,\, LO} $ depends crucially on the precision of the $2\pi$ cross section and thus the pion VFF~\cite{Aoyama:2020ynm,Aliberti:2025beg,Hertzog:2025ssc}.

However, at present tensions in the data base---featuring
SND~\cite{Achasov:2005rg,Achasov:2006vp,SND:2020nwa}, CMD-2~\cite{CMD-2:2001ski,CMD-2:2003gqi,CMD-2:2006gxt,Aulchenko:2006dxz}, BESIII~\cite{BESIII:2015equ}, CLEO~\cite{Xiao:2017dqv},
BaBar~\cite{BaBar:2009wpw,BaBar:2012bdw}, KLOE~\cite{KLOE:2008fmq,KLOE:2010qei,KLOE:2012anl,KLOE-2:2017fda}, and CMD-3~\cite{CMD-3:2023alj,CMD-3:2023rfe}---are so large that the 2025 white paper of the Muon $g-2$ Theory Initiative~\cite{Aliberti:2025beg} did not include data-driven evaluations of the LO HVP contribution in the final recommendation~\cite{Aoyama:2012wk,Volkov:2019phy,Volkov:2024yzc,Aoyama:2024aly,Parker:2018vye,Morel:2020dww,Fan:2022eto,Czarnecki:2002nt,Gnendiger:2013pva,Ludtke:2024ase,Hoferichter:2025yih,RBC:2018dos,Giusti:2019xct,Borsanyi:2020mff,Lehner:2020crt,Wang:2022lkq,Aubin:2022hgm,Ce:2022kxy,ExtendedTwistedMass:2022jpw,RBC:2023pvn,Kuberski:2024bcj,Boccaletti:2024guq,Spiegel:2024dec,RBC:2024fic,Djukanovic:2024cmq,ExtendedTwistedMass:2024nyi,MILC:2024ryz,FermilabLatticeHPQCD:2024ppc,Keshavarzi:2019abf,DiLuzio:2024sps,Kurz:2014wya,Colangelo:2015ama,Masjuan:2017tvw,Colangelo:2017qdm,Colangelo:2017fiz,Hoferichter:2018dmo,Hoferichter:2018kwz,Eichmann:2019tjk,Bijnens:2019ghy,Leutgeb:2019gbz,Cappiello:2019hwh,Masjuan:2020jsf,Bijnens:2020xnl,Bijnens:2021jqo,Danilkin:2021icn,Stamen:2022uqh,Leutgeb:2022lqw,Hoferichter:2023tgp,Hoferichter:2024fsj,Estrada:2024cfy,Deineka:2024mzt,Eichmann:2024glq,Bijnens:2024jgh,Hoferichter:2024vbu,Hoferichter:2024bae,Holz:2024lom,Holz:2024diw,Cappiello:2025fyf,Colangelo:2014qya,Blum:2019ugy,Chao:2021tvp,Chao:2022xzg,Blum:2023vlm,Fodor:2024jyn}, and the lack of a sufficiently precise HVP evaluation limits the reach of the experimental result~\cite{Muong-2:2025xyk,Muong-2:2026qnz,Muong-2:2023cdq,Muong-2:2024hpx,Muong-2:2021ojo,Muong-2:2021vma,Muong-2:2021ovs,Muong-2:2021xzz,Muong-2:2006rrc}. To try and resolve these tensions, most notably among the most precise measurements by BaBar, CMD-3, and KLOE, a number of different avenues are being pursued, including new data~\cite{BaBar:2026pic,BaBar:2026jzp}, the reassessment of radiative corrections~\cite{Campanario:2019mjh,Ignatov:2022iou,Colangelo:2022lzg,Abbiendi:2022liz,BaBar:2023xiy,Budassi:2024whw,Aliberti:2024fpq,Fang:2025mhn,Budassi:2026lmr,PetitRosas:2026iuq,CarloniCalame:2026vfc,CarloniCalame:2026gdm,Fang:2026naz,Delorme:2026qbm}, and improved isospin-breaking corrections to hadronic $\tau$ decays~\cite{Alemany:1997tn,Davier:2023fpl,Castro:2024prg,Hoferichter:2023sli,Colangelo:2025iad,Colangelo:2025ivq,Cirigliano:2026ios,Bruno:2026yba}.

In this work, we address this issue from yet another perspective, by focusing on the interplay with the inelastic channels. In dispersive fits to the VFF in which inelastic contributions are parameterized in terms of a conformal polynomial~\cite{Stoffer:2023gba}, it was observed that the differences among the experiments lead to surprisingly small changes in the $P$-wave $\pi\pi$ scattering phase shift entering the Omn\`es factor~\cite{Omnes:1958hv}, while the conformal parameters can absorb the bulk of the change without revealing a tension with analyticity and unitarity constraints for either of the most precise data sets.
This observation suggests an opportunity to use data for the exclusive inelastic channels to discriminate among the $2\pi$ data sets, by performing global fits not just to the $2\pi$ channel, but at the same time to data sets for all channels that leave a relevant imprint in the critical $\rho'$, $\rho''$ resonance region.

For this program~\cite{Chanturia:2026short}, a coupled-channel formalism is required that is consistent with the analyticity and unitarity constraints, allows one to respect the low-energy constraints for the $P$-wave $\pi\pi$ phase shift derived from Roy equations~\cite{Roy:1971tc,Ananthanarayan:2000ht,Caprini:2011ky}, and is flexible enough to incorporate a system of multiple hadronic channels.
Building on Refs.~\cite{Hanhart:2012wi,Chanturia:2022rcz,Chanturia:2026dhw_url}, we present such a formalism in Sec.~\ref{sec:formalism},
by outlining the general strategy and defining
a selection of interaction vertices.
The application to the six exclusive channels is discussed in Sec.~\ref{sec:channels},  including a detailed discussion of the challenging three- and four-body decays.
The fitting strategy is described in Sec.~\ref{sec:fitting}, defining seven scenarios that illustrate the general performance of our framework in reproducing data in the various channels. We present our results in Sec.~\ref{sec:results}, before closing with a summary and outlook in Sec.~\ref{sec:summary}.

\section{Formalism}
\label{sec:formalism}

\subsection{Multi-channel scattering matrix}
Scattering processes are described using the two-body reaction amplitude $\Mcal$, which is connected to the $\Scal$-matrix via
\begin{align}
	& _{\text{out}}\!\bra{q_{1} q_{2},b} \Scal - 1 \ket{p_1 p_2,a}_\text{in}\nonumber & \\
	&\qquad = i(2\pi)^4\delta^4(p_1+p_2-q_1-q_2)\,\Mcal_{ba} \, ,
\end{align}
with $a,b = 1, \dots, n_\ch$, where $n_\ch$ is the number of open channels. Due to the unitarity of the $\Scal$-matrix, the partial-wave amplitude $\Mcal_{ba}(s)$ satisfies the {discontinuity relation}
\begin{equation}\label{eq:m_disc}
	\disc \Mcal_{ba}(s) = 2i \sum_c \Mcal_{cb}^*(s) \rho_c(s) \Mcal_{ca}(s) \, ,
\end{equation}
where
\begin{equation}
	\rho_c(s)=\frac1{16\pi}\frac{2q_c(s)}{\sqrt{s}}\, , \quad q_c(s)=\frac12\sqrt{\frac{\lambda(s, M_A^2, M_B^2)}{s}} \, .
\end{equation}
$M_{A}$ and $M_{B}$ are the masses of particles in channel $c$ and $\lambda$ denotes the \Kallen{} function, defined as
\begin{align}
	&\lambda(s, M_A^2, M_B^2) \nonumber \\
	&\quad = \left(s - (M_A+M_B)^2\right)\left(s - (M_A-M_B)^2\right) \, .
\end{align}
$\rho_c(s)$ is the {phase space} of channel $c$, while $q_c$ denotes the momentum of the particles in the {center-of-mass system}. Throughout this work, we will also use the notation
\begin{equation}
	\rho(s, x, y) = \frac{\sqrt{\lambda(s, x, y)}}{16\pi s} \, .
\end{equation}
One can collect the phase-space factors in a diagonal matrix,
\begin{equation}\label{eq:PS-matrix}
	\PSF(s) = \begin{pmatrix}
		\PSF_1(s) &  &  \\
		& \ddots &  \\
		&  & \PSF_{n_\ch}(s)
	\end{pmatrix} .
\end{equation}
With this, we obtain a more compact notation for the {discontinuity relation},
\begin{equation}
	\disc \Mcal(s) = 2i \, \Mcal(s)^\dagger \rho(s) \Mcal(s) \, .
\end{equation}
Depending on the composition of the channels and the relevant {partial waves}, interaction vertices may vary, resulting in the emergence of different Lorentz structures. These structures can be absorbed into functions $\CBF_a$, which we call {centrifugal barrier factors}.
We then define $\Tcal(s)$ via
\begin{equation}\label{eq:CBF-definition}
	\Mcal_{ba}(s) =
	\CBF_b(s) \,
	\Tcal_{ba}(s) \,
	\CBF_a(s) \, ,
\end{equation}
where no summation is implied with respect to repeated indices. Similarly to Eq.~\eqref{eq:PS-matrix}, we collect the centrifugal barrier factors in a diagonal matrix
\begin{equation}\label{eq:CBF-matrix}
	\CBF(s) = \begin{pmatrix}
		\CBF_1(s) &  &  \\
		& \ddots &  \\
		&  & \CBF_{n_\ch}(s)
	\end{pmatrix} 
\end{equation}
in order to simplify the notation of Eq.~\eqref{eq:CBF-definition} to
\begin{equation}\label{eq:M-vs-T}
	\Mcal(s) = \CBF(s) \Tcal(s) \CBF(s) \, .
\end{equation}
One can formally decompose $\CBF(s)$ as
\begin{equation}
	\CBF(s) = \STR(s) \TF(s) \, ,
\end{equation}
where the {vertex function} $\STR(s)$ results from the interaction vertex and $\TF(s)$ is the so-called {taming factor}, required to ensure the convergence of dispersion integrals. The functional form of these objects will be specified in Secs.~\ref{sec:structure-functions} and \ref{sec:taming-factors}.

\begin{figure*}[t!]
	\centering
	\includegraphics[height=3.5cm]{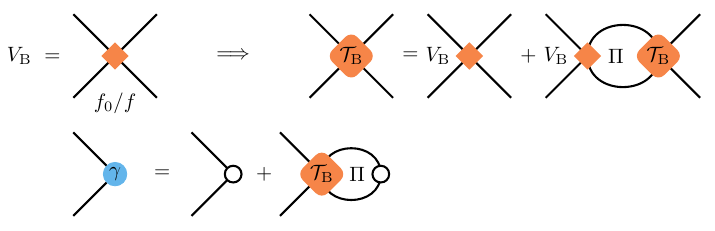}
	\caption{Diagrammatic representation of the background interaction.}
	\label{fig:background-interaction-diagrams}
\end{figure*}

\subsection{Two-potential formalism}
We decompose the full amplitude $\Mcal(s)$ as
\begin{equation}
	\Mcal(s) = \Mcal_\bg(s) + \Mcal_\res(s) \, .
\end{equation}
The indices $\bg$ and $\res$ stand for ``background'' and ``resonance,'' respectively. We build the system under the assumption that the leading contribution stems from vector resonances, contained in $\Mcal_\res$. However, as shown in our previous work~\cite{Heuser:2024biq}, resonances alone cannot account for the precise determination of the complete set of physical quantities. Additional interactions are introduced as a means to provide corrections on top of pure resonance signals. We call this the background interaction and the corresponding amplitude is denoted by $\Mcal_\bg$.

\subsubsection{Background potential}
\label{sec:background_potential}

We model background interactions using the potential $V_\bg(s)$ defined as
\begin{equation}\label{eq:def-Vbg}
	V_\bg(s)_{ab} = \frac{f_{0\, ab}}{f(s)_{ab}} \, ,
\end{equation}
where $f_{0} \in \REAL^{n_\ch \times n_\ch}$ parameterizes the strength of the potential and $f(s)$ introduces an energy-dependent behavior. In Ref.~\cite{Heuser:2024biq}, a conformal polynomial was used to model $f(s)$. This introduces additional left-hand cuts (LHCs) to the system. In this work, we have settled on a constant potential, i.e., we set $f(s)=1$. The background $\Tcal$-matrix can be derived by solving the Lippmann--Schwinger equation,
\begin{equation}\label{eq:LS-Tbg}
	\Tcal_\bg = V_\bg + V_\bg \Pi \Tcal_\bg \, ,
\end{equation}
with $\Pi(s) = \diag \left(\Pi_1(s), \dots, \Pi_{n_\ch}(s)\right)$ and
\begin{equation}\label{eq:self-energy-disp-integral}
	\Pi_a(s) = 
	\frac{s-s_0}{\pi}
	\int_{s_{\thr, a}}^\infty
	\frac{\diff s'}{s'-s_0}
	\frac{\PSF_a(s')\CBF_a(s')^2}{s'-s} + \text{const.}
\end{equation}
The resulting Dyson series sums up to $\Tcal_\bg = \left( \Id - V_\bg \Pi \right)^{-1} V_\bg$.
We define the vertex $\VF(s)$ as 
\begin{align}\label{eq:def-VF}
	\VF_\text{in}^\dagger
	= \Id + \Pi \Tcal_\bg \, ,
	\quad
	\VF_\text{out}
	= \Id + \Tcal_\bg \Pi \, ,
\end{align}
see Fig.~\ref{fig:background-interaction-diagrams} for a diagrammatic representation.
The following discontinuity relations can be derived:
\begin{align}
	\disc \big(\VF_\text{in}^\dagger(s)\big)
	&= 2i \VF_\text{in}^\dagger(s) \rho(s) \Mcal_\bg^*(s) \, , \nonumber \\
	\disc \big( \VF_\text{out}(s) \big)
	&= 2i \Mcal_\bg^*(s) \rho(s) \VF_\text{out}(s) \, .
\end{align}
In the special case of a diagonal potential, one can express the vertices using the {Muskhelishvili--\Omnes(MO) solution}~\cite{Omnes:1958hv, muskhelishvili1953singular},
\begin{equation}\label{eq:Omnes-function}
	\VF(s) = \exp\left(\frac{s}{\pi}\int_{s_{\thr}}^\infty \frac{\diff s'}{s'}\frac{\delta_\bg(s')}{s' - s - i\epsilon}\right) \, ,
\end{equation}
where $\delta_\bg(s)$ is the phase of the background amplitude $\Mcal_\bg(s)$. In the general case, however, one must use the \Omnes{} matrix 
\begin{equation}\label{eq:Omnes-matrix}
	\VF(s)_{ij} = \frac{1}{2\pi i}
	\int_{s_{\thr,1}}^\infty \diff s'
	\frac{\disc \big(\VF(s')\big)_{ij}}{s' - s - i\epsilon} \, ,
\end{equation}
with $s_{\thr,1}$ being the lowest threshold. 
The necessity of a dispersive integral arises from possible LHCs, introduced via $\Tcal_\bg$, to ensure that the form factor is free of such singularities. Already for the case of two channels, the solution of the general coupled-channel MO problem has to proceed numerically~\cite{Donoghue:1990xh}, and a solution in terms of a singular value decomposition of a discretized version~\cite{Moussallam:1999aq} has proved most stable in practical applications; see, e.g., Refs.~\cite{Hoferichter:2012wf,Ropertz:2018stk}. Extending such methods to the full $n_C=7$ system, especially in view of efficiency and stability requirements when combined with the extensive fitting procedure described below, constitutes a challenging task. 

Here, we therefore start with a simplified setup in which LHCs are excluded from the $\Tcal$-matrix from the start, a constraint implemented as described in Sec.~\ref{sec:fitting-regimes}.  
In such a case, the dispersive treatments in Eqs.~\eqref{eq:Omnes-function} and \eqref{eq:Omnes-matrix} are superfluous and introduce unnecessary computational costs, so that we can simply resort to Eq.~\eqref{eq:def-VF}. This strategy amounts to a significant restriction on the space of allowed $\Tcal$-matrices, and as such limits the accuracy that can be achieved in the comparison to data. However, given the manifold challenges that already occur in a global fit to the entire data base, including a wealth of inelastic data, we postpone a more general treatment based on the MO problem~\eqref{eq:Omnes-matrix} to future work.

\subsubsection{Resonance potential}

\begin{figure*}[t!]
	\centering
	\includegraphics[height=3.5cm]{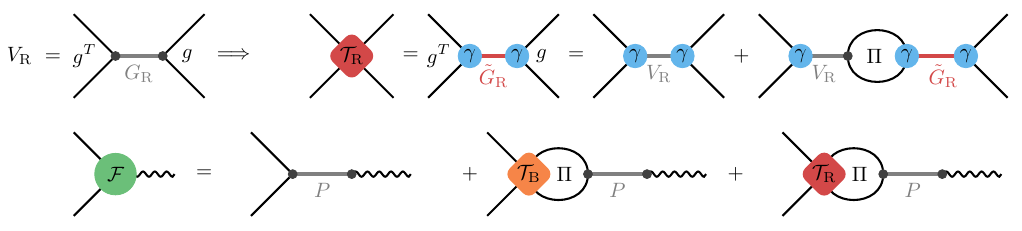}
	\caption{Diagrammatic representation of the resonance interaction.}
	\label{fig:resonance-interaction-diagrams}
\end{figure*}

The system with $n_\res$ resonances is modeled via
\begin{align}
	V_\res(s) &= g^T G_\res(s) g \, ,
\end{align}
where $g \in \REAL^{n_\res \times n_\ch}$ are the channel--resonance coupling constants and $G_\res(s) \in \REAL^{n_\res \times n_\res}$ is the bare resonance propagator, given by
\begin{equation}
	G_\res^{kl}(s) = \frac{\delta_{kl}}{M_k^2 - s},
	\qquad \text{with }~k,l = 1, \dots, n_\res.
\end{equation}
We express the resonance matrix element $\Mcal_\res(s)$ as
\begin{equation}
	\Mcal_\res(s)_{ad}
	= \CBF(s)_a
	\underbrace{
		\VF_{\text{out}}(s)_{ab} \,
		t_\res(s)_{bc} \,
		\VF_{\text{in}}^\dagger(s)_{cd}
	}_{\Tcal_\res(s)_{ad}}
	\CBF(s)_d.
\end{equation}
Note that the rescattering effects due to the background interactions are included through the vertices $\gamma(s)$. This is the essence of the {two-potential formalism}. At the end, both interactions enter the unitarity relations on an equal footing.

The amplitude $t_\res$ satisfies the Lippmann--Schwinger equation,
\begin{equation}\label{eq:LS-tR}
	t_\res = V_\res + V_\res \Sigma t_\res \, ,
\end{equation} 
where $\Sigma(s) = \Pi(s) \VF_{\text{out}}(s) = \VF_{\text{in}}^\dagger(s) \Pi(s)$ denotes the channel {self-energy}, including rescattering through the background interaction.
Solving Eq.~\eqref{eq:LS-tR}, one obtains
\begin{equation}\label{eq:tR-solution}
	t_\res = \left( \Id - V_\res \Sigma \right)^{-1} V_\res \, .
\end{equation}

\subsubsection{Form factor}

In order to model the coupling to the photon, we proceed by defining the point-like source term
\begin{align}
	P(s) = g^T G_\res(s) a \, ,
\end{align}
where $a \in \REAL^{n_\res}$ denotes the photon--resonance coupling. With this, we can define the {form factor}
\begin{equation}
	\Fcal = (\Id + \Tcal \Pi) P.
\end{equation}
Plugging in the definition of $\Tcal = \Tcal_\bg + \Tcal_\res$, we arrive at
\begin{equation}\label{eq:FF-definition}
	\Fcal = \VF_{\text{out}} \left( \Id - V_\res \Sigma \right)^{-1} P \, .
\end{equation}
Equations~\eqref{eq:tR-solution} and \eqref{eq:FF-definition} make it transparent that every amplitude and form factor shares the same denominator, namely, $\det(\Id - V_\res \Sigma)$, which encodes the information about pole positions. Form factors satisfy the {discontinuity relation}
\begin{equation}\label{eq:FF-discontinuity}
	\disc\left(\Fcal(s)\right)
	= 2i \Mcal^*(s) \rho(s) \Fcal(s) \, .
\end{equation}
In particular, in the elastic region the pion VFF fulfills Watson's theorem~\cite{Watson:1954uc}, in that its phase coincides with the $P$-wave $\pi\pi$ scattering phase shift $\delta^1_1$ by construction.

\subsection{Vertex functions}
\label{sec:structure-functions}

The key components that differentiate the contents of individual channels, besides their respective thresholds, are the so-called {centrifugal barrier factors} $\CBF(s)$. They consist of the {vertex functions} $\STR(s)$, stemming from tree-level interaction vertices, and {taming factors} $\TF(s)$, chosen to enforce convergence of dispersion integrals. In the scope of this work we consider pseudoscalar--pseudoscalar ($PP$), vector--pseudoscalar ($VP$), and axial-vector--pseudoscalar ($AP$) channels, all coupled to a vector current.

The interaction between a vector current and a $PP$ state is described using the tensor structure
\begin{equation}
		\raisebox{-0.7cm}{\includegraphics[]{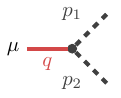}} \sim T_{PP}^\mu(q, p_1, p_2) = (p_1 - p_2)^\mu\,.
\end{equation}
The scalar function $\beta_{PP}(q^2, p_1^2, p_2^2)$ is obtained using
\begin{align}
	\beta_{PP}^2(q^2, p_1^2, p_2^2)
	&\equiv \frac{1}{3} \left|T_{PP}^\mu(q, p_1, p_2)\right|^2
	= \frac{\lambda(q^2, p_1^2, p_2^2)}{3 \, q^2} \, ,
\end{align}
where the factor $1/3$ comes from the {$P$-wave} projection. The ${VVP}$ vertex can be written as
\begin{equation}
		\raisebox{-0.7cm}{\includegraphics[]{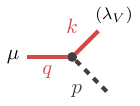}} \sim T_{VP}^{(\lambda_V)\mu}(q, k, p) = \epsilon^{\mu\nu\alpha\beta} n^{(\lambda_V)}_\nu p_\alpha q_\beta \,,
\end{equation}
where the {Levi-Civita symbol} enters the expression due to the negative parity of the transition and $n_\nu^{(\lambda_V)}$ is a polarization vector. To arrive at an unpolarized partial wave, one needs to sum over the polarizations $\lambda_V$ of the outgoing vector meson,
\begin{align}
	\beta_{VP}^2(q^2, k^2, p^2)
	&\equiv \frac{1}{3}
	\sum_{\lambda_V} |T_{VP}^{(\lambda_V)}(q,k,p)|^2\notag\\
	&= \frac{\lambda(q^2, k^2, p^2)}{6} \, .
\end{align}
Finally, we consider a ${VAP}$ vertex, where two independent structures are admitted:
\begin{equation}
		\raisebox{-0.7cm}{\includegraphics[]{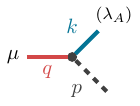}}  \sim T_{AP,1}^{(\lambda_A)\mu}(q, k, p)
		\quad \text{or} \quad
		T_{AP,2}^{(\lambda_A)\mu}(q, k, p) \, .
\end{equation}
 The tensor structures are derived as linear combinations of
\begin{align}
 \tilde T_{AP,1}^{(\lambda_A)\mu}(q,k,p)&=\big(k\cdot q\,g^{\mu\nu}-k^\mu q^\nu\big)n_\nu^{(\lambda_A)}\,,\notag\\
 \tilde T_{AP,2}^{(\lambda_A)\mu}(q,k,p)&=\big(k^2 q^2 g^{\mu\nu}+k\cdot q\,q^\mu k^\nu\notag\\
 &\qquad-k^2 q^\mu q^\nu-q^2 k^\mu k^\nu\big)n_\nu^{(\lambda_A)}\,,
\end{align}
in such a way that they become orthogonal and thus do not cause any interference effects, allowing for an independent treatment of the respective hadronic channels.
Explicitly, we have
\begin{align}
 T_{AP,1}^{(\lambda_A)\mu}(q,k,p)&=\frac{k\cdot q\,\tilde T_{AP,2}^{(\lambda_A)\mu}-k^2q^2 \tilde T_{AP,1}^{(\lambda_A)\mu} }{\sqrt{k^2}[(k\cdot q)^2-q^2k^2]}\,,\notag\\
T_{AP,2}^{(\lambda_A)\mu}(q,k,p)&=\frac{k\cdot q\,\tilde T_{AP,1}^{(\lambda_A)\mu}-\tilde T_{AP,2}^{(\lambda_A)\mu}}{2[(k\cdot q)^2-q^2k^2]}\,.
\end{align}
The resulting polarization sums yield
\begin{align}
	\beta_{AP,1}^2(q^2, k^2, p^2)
	&\equiv \frac{1}{3}
	\sum_{\lambda_A} |T_{AP,1}^{(\lambda_A)}(q,k,p)|^2
	= \frac{q^2}{3} \, , \nonumber \\
	\beta_{AP,2}^2(q^2, k^2, p^2)
	&\equiv \frac{1}{3}
	\sum_{\lambda_A} |T_{AP,2}^{(\lambda_A)}(q,k,p)|^2
	= \frac{1}{6} \, .
\end{align}

\subsection{Taming factors}
\label{sec:taming-factors}

Due to the increasing asymptotic behavior of the discontinuities, the convergence of {dispersion integrals} such as Eq.~\eqref{eq:self-energy-disp-integral} is not guaranteed without the so-called {taming factors} $B(s)$. These functions can be chosen in various ways, e.g., following the Blatt--Weisskopf prescription~\cite{VonHippel:1972fg}, employed in Ref.~\cite{Heuser:2024biq}. In this work, we introduce a simple monomial
\begin{equation}
	B(s) = \frac{s_B}{s + s_B} \, ,
\end{equation}
where the barrier scale introduces a space-like pole and is taken to be $\sqrt{s_B} = 2 \GeV$. It is worth noting that any taming factor exhibits singularities. To remove such poles from the final results, we use the linearity of Eq.~\eqref{eq:FF-discontinuity}, a consequence of which is that the form factors defined up to a multiplicative polynomial satisfy the same discontinuity relation. Exploiting this freedom, we can multiply the final form factor expression by $(s + s_B)$, thus removing the pole without violating dispersive constraints. For this procedure to work, it is imperative that all channels be tamed with the same factor $B(s)$.

\section{Application}
\label{sec:channels}

For the description of inelastic effects in the pion VFF,  we need to consider hadronic {channels} with $I=1$ and $J=1$. Since we are primarily interested in the $\rho'$, $\rho''$ resonance region, we choose those isovector vector channels whose cross sections in $e^+e^-$ annihilation are most sizable.

\subsection[Channel 1: $\pipi$]{Channel 1: ${\pipi}$}
The lowest-lying contribution to this configuration comes from the $\pipi$ channel, described by the pion {VFF} $F_\pi^V(s)$ itself, which can be extracted from the reaction $\epluseminus \to \pi^+\pi^-$ via\footnote{Throughout, we assume $s \gg m_e^2$.}
\begin{equation}\label{eq:pipi-cross-section}
	\sigma_{e^+e^- \to \pi^+\pi^-}^{(0)}(s) = 
	\frac{\pi \alpha^2}{3} \frac{\lambda^{3/2}(s, \Mpi^2, \Mpi^2)}{s^4} |\FpiV|^2 \, .
\end{equation}
The superscript $(0)$ indicates that we are working with a bare cross section, i.e., the photon {vacuum polarization} (VP) is not included.
Using the explicit form of the {vertex function},
\begin{align}
	\STR_1^2(s)
	&\equiv \STR^2_{PP}(s,\Mpi^2,\Mpi^2) = \frac{s - 4\Mpi^2}{3} \, ,
\end{align}
the cross-section expression can be rewritten as
\begin{equation}\label{eq:pipi-cross-section-xi}
	\sigma_{e^+e^- \to \pi^+\pi^-}^{(0)}(s) = 
	\left(\frac{e^2}{s}\right)^2
	\underbrace{\PSF_1(s) \STR_1^2(s)}_{\Im \Pi_{\pipi}(s)}
	|F_\pi^V(s)|^2 \, .
\end{equation}
We will see in the following that the formula
\begin{equation}\label{eq:cross-section-formula}
	\sigma_{e^+e^- \to a}^{(0)}(s) =
	\left(\frac{e^2}{s}\right)^2
	\Im \Pi_{a}(s)
	|F_a(s)|^2
\end{equation}
is general for a hadronic channel $a$ and not necessarily constrained to $\pi^+\pi^-$.

In addition to fitting the cross sections, we also impose the $P$-wave $\pi\pi$ phase shifts $\delta^1_1$ as constrained by Roy equations~\cite{Roy:1971tc,Ananthanarayan:2000ht,Caprini:2011ky}. To this end, we use the results from Ref.~\cite{Stoffer:2023gba} for $\delta^1_1$ for each experiment, as an efficient way to impose the constraints by analyticity, unitarity, and crossing symmetry on the low-energy $\pi\pi$ scattering amplitude. The constraint is implemented as a $\chi^2$ penalty in analogy to the Eidelman--\L{}ukaszuk bound~\cite{Lukaszuk:1973jd,Eidelman:2003uh} in Ref.~\cite{Colangelo:2018mtw}, along a grid of 50 equidistant points and with uncertainties derived from Ref.~\cite{Stoffer:2023gba}.

\subsection[Channel 2: $\piomega$]{Channel 2: ${\piomega}$}\label{sec:channel-piomega}
The $\piomega$ transition form factor $f_\piomega(s)$ can be extracted from either the $\epluseminus \to \piomega$ cross section,
\begin{equation}\label{eq:piomega-cross-section}
	\sigma_{e^+e^- \to \piomega}^{(0)}(s)
	= \frac{\pi \alpha^2}{6} \frac{\lambda^{3/2}(s, \Momega^2,\Mpizero^2)}{s^3} |f_{\piomega}(s)|^2 \, ,
\end{equation}
or the $\omega \to \pi^0\ell^+\ell^-$ differential decay rate,
\begin{align}
	\frac{\diff \Gamma_{\omega \to \pi^0\ell^+\ell^-}}{\diff s}(s)
	&=\frac{2\alpha^2}{9\pi}
	\left( 1 + \frac{2m_\ell^2}{s} \right)|f_{\piomega}(s)|^2  \\
	&\times \frac{\lambda^{1/2}(s, m_\ell^2, m_\ell^2) \lambda^{3/2}(s, \Momega^2,\Mpizero^2)}{16 s^2 \Momega^2}
	 \, .\notag
\end{align}
The {decay width} $\Gamma_{\omega \to \pi^0\gamma}$ can be used to fix the normalization of $f_{\piomega}(s)$~\cite{Schneider:2012ez} via
\begin{align}\label{eq:piomega-normalization-from-partial-width}
	\Gamma_{\omega \to \pi^0\gamma} = \frac{\alpha(\Momega^2 - \Mpizero^2)^3}{24 \Momega^3} |f_{\piomega}(0)|^2.
\end{align}
Defining
\begin{equation}
	\STR_2^2(s) \equiv \STR_{VP}^2(s,\Momega^2,\Mpizero^2) = \frac{\lambda(s, \Momega^2,\Mpizero^2)}{6} \, ,
\end{equation}
we find
\begin{equation}\label{eq:piomega-cross-section-xi}
	\sigma_{e^+e^- \to \piomega}^{(0)}(s)
	= \left(\frac{e^2}{s}\right)^2
	\underbrace{\PSF_2(s) \STR^2_2(s)}_{\Im \Pi_{\piomega}(s)}
	|f_{\piomega}(s)|^2 \, .
\end{equation}
Throughout this section, due to its very narrow width, the $\omega(782)$ is treated as a stable particle. One can improve upon this by introducing a spectral function~\cite{Hoferichter:2014vra,Hoferichter:2018dmo,Hoferichter:2018kwz,Hoferichter:2019mqg,Hoid:2020xjs,Hoferichter:2023bjm,Hoferichter:2025lcz}, as described below in the context of wider resonances. However, considering the very small kinematic region that is affected by such a modification and the quality of $\pi^0\omega$ production data within this region, we proceed with modeling this channel with a stable $\omega$. The only place in which the width of the $\omega$ is considered is the $\pi^+\pi^-$ channel, where the $\omega$ signal is clearly visible on top of the $\rho$ peak; see Sec.~\ref{sec:IB-contributions} for more details about how this isospin-breaking effect is incorporated.

\subsection[Channel 3: $\fourpi$]{Channel 3: ${\fourpi}$}\label{sec:channel-4pi}

We model the remaining non-$\pi^0\omega$ four-pion vector channel through its most prominent~\cite{Kozyrev:2019ial} $\aonepi$ substructure:
\begin{equation}
		\raisebox{-2.2cm}{\includegraphics[]{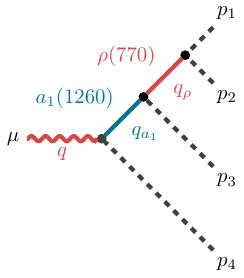}}= H_{\fourpi}^\mu(q, p_1, p_2, p_3, p_4) \,.
\end{equation}
To this end, we define a semistable axial-vector--pseudoscalar channel using the two structures
\begin{align}\label{eq:structures-vap}
	\beta_{3,1}^2(s, q_{a_1}^2) &= \beta_{AP,1}^2(s, q_{a_1}^2, \Mpi^2)
	= \frac{s}{3} \, , \nonumber \\
	\beta_{3,2}^2(s, q_{a_1}^2) &= \beta_{AP,2}^2(s, q_{a_1}^2, \Mpi^2)
	= \frac{1}{6} \, .
\end{align}
Due to the large width of the $a_1(1260)$, we can no longer justify treating it as a stable particle. Instead, we obtain the pertinent discontinuities by using the spectral density integration~\cite{Kallen:1952zz,Lehmann:1954xi,Lomon:2012pn,Moussallam:2013una,Zanke:2021wiq,Crivellin:2022gfu}, i.e.,
\begin{align}
	\disc \Pi_{4\pi,i}(s) &= 2i \int_{(3\Mpi)^2}^{(\sqrt{s}-\Mpi)^2} \diff q_{a_1}^2 \,
	\sigma_{a_1}(q_{a_1}^2)\notag\\
    &\qquad\quad \times\rho(s,q_{a_1}^2,\Mpi^2) \xi_{3,i}^2(s, q_{a_1}^2) \, ,
\end{align}
with
\begin{align}
	\sigma_{a_1}(q_{a_1}^2) &= - \frac{1}{\pi} \Im\big[G_{a_1}(q_{a_1}^2)\big] \, , \nonumber \\
	G_{a_1}(q_{a_1}^2) &= \frac{1}{q_{a_1}^2 - \hat{M}_{a_1}^2 + i \hat{M}_{a_1}\hat{\Gamma}_{a_1}(q_{a_1}^2)} \, .
\end{align}
\begin{figure}[t]
	\centering
    \includegraphics[width=\linewidth]{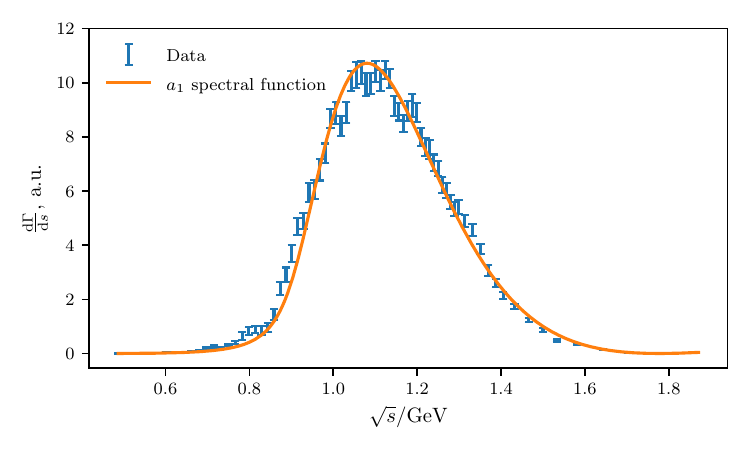}
	\caption{The fit of the $a_1$ spectral function to the $a_1\to3\pi$ differential decay rate; see Eq.~\eqref{eq:a1-sf-to-dGamma}. The overall normalization is arbitrary and does not have an impact on the extracted parameters $\hat{g}_{{a_1}\rho\pi}$ and $\hat{M}_{a_1}$. Data taken from Ref.~\cite{Davier:2013sfa}.}
	\label{fig:a1-sf-fit}
\end{figure}%
The decay width $\hat{\Gamma}_{a_1}(q_{a_1}^2)$ is modeled using the subsequent $a_1 \to \rho\pi \to 3\pi$ transitions,
\begin{equation}
	\hat{\Gamma}_{a_1}(q_{a_1}^2) = \frac{\hat{g}_{a1\rho\pi}^2}{i\hat{M}_{a_1}} \Pi_{\rho\pi}(q_{a_1}^2) \, ,
\end{equation}
with $\Pi_{\rho\pi}(q_{a_1}^2)$ dispersively reconstructed using the discontinuity
\begin{align}
	\disc\Pi_{\rho\pi}(q_{a_1}^2) & = 2i \int_{(2\Mpi)^2}^{\left(\sqrt{q_{a_1}^2}-\Mpi\right)^2} \diff q_{\rho}^2 \,
	\sigma_{\rho}(q_{\rho}^2) \notag\\
    &\qquad\quad\times\PSF(q_{a_1}^2, q_{\rho}^2, \Mpi^2) \, .
\end{align}
Note that no {vertex function} is employed since the $\rho\pi$ sub-channel enters the system via an $S$-wave.
The $\rho$ spectral function reads
\begin{align}\label{eq:rho-spectral-function}
	\sigma_{\rho}(q_{\rho}^2) &= - \frac{1}{\pi} \Im\big[G_{\rho}(q_{\rho}^2)\big] \, , \nonumber \\
	G_{\rho}(q_{\rho}^2) &= \frac{1}{q_{\rho}^2 - \hat{M}_{\rho}^2 + i \hat{M}_{\rho}\hat{\Gamma}_{\rho}(q_{\rho}^2)} \, .
\end{align}
We generate the width of the $\rho$ using the elastic $\pipi$ channel,
\begin{equation}
	\hat{\Gamma}_{\rho}(q_{\rho}^2)
	= \frac{\hat{g}_{\rho\pi\pi}^2}{i\hat{M}_{\rho}} \Pi_{\pi\pi}(q_{\rho}^2) \, .
\end{equation}
The parameters $\hat{g}_{\rho\pi\pi}$ and $\hat{M}_{\rho}$ are selected such that the $\rho$ pole location is exactly reproduced on the second Riemann sheet of the propagator. In practice, this means setting
\begin{align}
	\hat{g}_{\rho\pi\pi}^2 &= -\frac{\Im s_\rho}{\Im \Pi_{\pipi}^\text{II}(s_\rho)} \, , \nonumber \\
	\hat{M}_{\rho}^2 &= \Re s_\rho + \hat{g}_{\rho\pi\pi}^2 \Re \Pi_{\pipi}^\text{II}(s_\rho) \, ,
\end{align}
with $\sqrt{s_\rho} = 0.763 \GeV - i \times 0.073 \GeV$~\cite{Garcia-Martin:2011nna,Hoferichter:2023mgy}. Numerically, we obtain
\begin{equation}\label{eq:rho-spectral-function-parameters}
	\hat{g}_{\rho\pi\pi} = 6.8 \, ,
	\quad
	\hat{M}_{\rho} = 0.813 \GeV \, .
\end{equation}
Such a single-channel treatment of the $\rho(770)$ is sufficient in the context of semistable channels. Any inelastic corrections to the $\rho$ width are very small and do not affect the final curves in a meaningful way. Moreover, we cannot afford the computational costs of fitting the propagator parameters $\hat{g}_{\rho\pi\pi}$ and $\hat{M}_{\rho}$ at runtime. Due to several nested integrals in the definitions of $\Im \Pi_{\fourpi,i}(s)$, varying the parameters introduces a massive bottleneck and makes the fitting unfeasible. Consequently, we fix all necessary coupling constants and bare masses beforehand.

The parameters $\hat{g}_{a_1\rho\pi}$ and $\hat{M}_{a_1}$ can, in principle, be fixed similarly, i.e., using the $a_1$ pole location.  However, due to the large uncertainty of the $a_1$ width and the model-dependence of the extraction procedure, we employ a safer strategy and directly fit the spectral function to the $\tau$-decay data from ALEPH~\cite{Davier:2013sfa}, using
\begin{equation}\label{eq:a1-sf-to-dGamma}
	\frac{\diff \Gamma_{a_1\to3\pi}}{\diff s}
	\propto \frac{1}{s} \left( 1 - \frac{s}{m_\tau^2} \right) \left( 1 + \frac{2s}{m_\tau^2} \right)
	\sigma_{a_1}(s) \, .
\end{equation}
We note that the only analysis \cite{JPAC:2018zwp} that currently enters the {PDG} value for the $a_1$ pole location \cite{ParticleDataGroup:2026mpi} extracts the numbers from the same data set. The fit is illustrated in Fig.~\ref{fig:a1-sf-fit} and results in the following numerical values,
\begin{equation}
	\hat{g}_{a_1\rho\pi} = 8.2 \GeV^{-1} \, ,
	\quad
	\hat{M}_{a_1} = 1.407 \GeV \, .
\end{equation}
The full cross section is then computed by adding the two contributions,
\begin{align}\label{eq:cross-section-fourpi-general}
	\sigma_{e^+e^-\to \fourpi}^{(0)}(s)
	= \left(\frac{e^2}{s}\right)^2 \bigg[&
	\Im\Pi_{\fourpi,1}(s) |f_{a_1\pi}^{(1)}(s)|^2 \nonumber \\
	  +&\,\Im\Pi_{\fourpi,2}(s) |f_{a_1\pi}^{(2)}(s)|^2
	\bigg] \, ,
\end{align}
with $f_{a_1\pi}^{(1,2)}(s)$ being form factors corresponding to the tensor structures in Eq.~\eqref{eq:structures-vap}.

\begin{figure}[t]
	\centering
    \includegraphics[width=\linewidth]{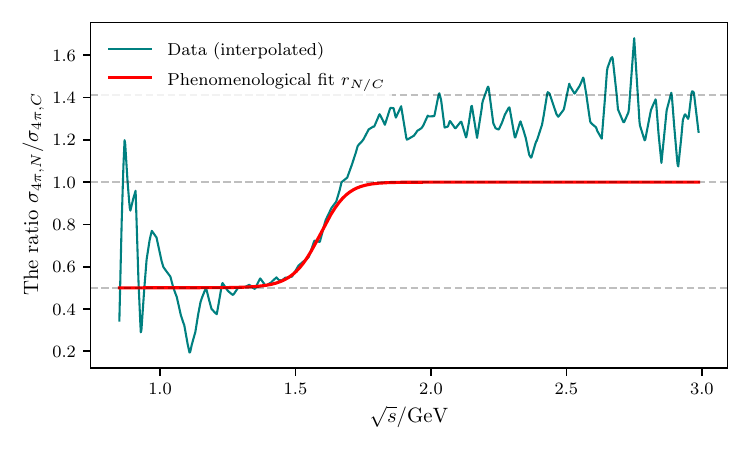}
	\caption{The phenomenological function from Eq.~\eqref{eq:pheno-ratio} fit to the ratio of the neutral and the charged $4\pi$ cross sections based on Refs.~\cite{BaBar:2017zmc,BaBar:2012sxt}. The data has been linearly interpolated to match the $\sqrt{s}$ values when taking the ratio.  See main text for further details.}
	\label{fig:4pi-ratio}
\end{figure}

Equation~\eqref{eq:cross-section-fourpi-general}, however, ignores the difference between the interference effects in $2\pi^0\pi^+\pi^-$ and $2(\pi^+\pi^-)$ channels. To include this, we fit a smooth multiplicative factor
\begin{equation}\label{eq:pheno-ratio}
	r_{N/C}(s) = \frac{1}{2} \bigg[
	1 + {\exp^{-1}\left(\frac{a^2-s}{b^2}\right)}
	\bigg]
\end{equation}
to the ratio of the corresponding cross sections; see Fig.~\ref{fig:4pi-ratio}. To avoid double-counting, we subtract the contribution from the $\piomega$ intermediate state from the cross section, i.e., $\sigma_{\fourpi,N} \equiv \sigma_{e^+e^- \to 2\pi^0\pi^+\pi^-} - \sigma_{e^+e^- \to \pi^0\omega \to 2\pi^0\pi^+\pi^-}$. The numerical values for the parameters in Eq.~\eqref{eq:pheno-ratio} are $a = 1.59 \GeV$ and $b = 0.4 \GeV$.

The function $r_{N/C}(s)$ is designed to smoothly transition from $1/2$ to $1$. These limiting values reflect distinct physical regimes. Close to the $4\pi$ threshold, the $\rho$ and $a_1$ resonances are broad relative to the available phase space, and the ratio $1/2$ arises from the different symmetry factors of the $2\pi^0\pi^+\pi^-$ and $2(\pi^+\pi^-)$ as well as the different phase-space volume of the final states in the broad-resonance limit. This is also observed in the data. At large $\sqrt{s}$, the resonances become effectively narrow: if one pion pair carries an invariant mass near $\Mrho$, all remaining recombinations are kinematically displaced from the resonance peak, so interference between distinct pion pairings is suppressed by the effective narrowness of the $\rho$ spectral function. In this limit, charged and neutral four-pion production proceeds through non-overlapping kinematic configurations and the ratio approaches unity. Hence, even though the data suggests otherwise, there is no way for the $\fourpi$ interference pattern through the $\aonepi$ intermediate state to result in $\sigma_{\fourpi,N} / \sigma_{\fourpi,C} > 1$. This seeming discrepancy can be explained by the fact that after a certain energy, more intermediate channels open up and $\aonepi$ (in addition to $\pi^0\omega$) is not sufficient to model the full $\fourpi$ cross section.

The $a_1(1260)$ spectral function is constructed within the isobar approximation: the rescattering of the spectator pion off the $\rho\pi$ subsystem---a valid component within three-body unitarity---is neglected, leaving no LHCs in the decay amplitude. More rigorous frameworks that include these effects have been developed in Refs.~\cite{Mai:2017vot, Sadasivan:2020syi, Sadasivan:2021emk, Feng:2024wyg} and represent a natural direction for improving the $a_1 \to 3\pi$ description. These treatments are, however, limited to the $a_1 \to 3\pi$ subprocess; extending such rigor to the full production process $\rho \to a_1\pi \to 4\pi$, where all four final-state pions may rescatter, is substantially more complex and is not presently available (cf.\ comparable efforts in a $4\pi$ system with different quantum numbers in Refs.~\cite{Holz:2024lom,Holz:2024diw}). This limitation is part of the motivation for the phenomenological ratio $r_{N/C}$ of Eq.~\eqref{eq:pheno-ratio}.

\subsection[Channel 4: $\KKbar$]{Channel 4: ${\KKbar}$}
\label{sec:channels-kkbar}

The kaon isovector form factor $F_K^v$ is connected to the $\tau$-decay {spectral function} $v_1$ via
\begin{equation}
	v_1(s) =
	\frac{1}{12\pi}
	\frac{\lambda^{3/2}(s, \MK^2, \MK^2)}{s^3}
	|F_K^v(s)|^2 \, .
\end{equation}
In direct analogy with $\pi^+\pi^-$, we define
\begin{equation}
	\STR_4^2(s) = \frac{1}{3} \STR_{PP}^2(s, M_K^2, M_K^2) = \frac{s-4M_K^2}{3} \, ,
\end{equation}
which gives
\begin{equation}
	v_1(s) = \left(\frac{4}{s}\right) \PSF_4(s) \STR_4^2(s) |F_K^v(s)|^2 \, .
\end{equation}
 Direct $\epluseminus \to K^+K^-$ cross-section measurements receive contributions from both the isovector ($I = 1$) and isoscalar ($I = 0$) components of the electromagnetic current, requiring an isospin decomposition that introduces additional model dependence. Since our formalism describes exclusively the isovector sector, we instead use the $\tau^- \to K^-K_S\,\nu_\tau$ spectral function measured by BaBar~\cite{BaBar:2018qry}, which, via the conserved vector current hypothesis, provides direct access to the isovector kaon form factor without such a decomposition. At low energies below the $\KKbar$ threshold, where the $\tau$-decay data have no kinematic reach, we supplement the experimental input with a dispersive determination of the isovector part of the kaon electromagnetic form factor from Ref.~\cite{Stamen:2022uqh}.

\subsection[Channel 5: $\pipieta$]{Channel 5: ${\pipieta}$}
The $\pipieta$ channel is built using the $\rho\eta$ intermediate state,
\begin{equation}
		\raisebox{-1.5cm}{\includegraphics[]{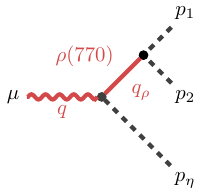}} = H_{\pipieta}^\mu(q, p_1, p_2, p_\eta) \,.
\end{equation}
Similarly to the $\aonepi$ case, we use the spectral function for the $\rho$ meson to calculate the discontinuity of the self-energy,
\begin{align}
	\disc \Pi_{\pipieta}(s) 
    & = 2i \int_{(2\Mpi)^2}^{(\sqrt{s}-M_\eta)^2}
	\diff q_{\rho}^2 \, \sigma_{\rho}(q_{\rho}^2)\notag\\
    &\qquad\quad\times\PSF(s, q_{\rho}^2, M_\eta^2) \,
	\beta_5^2(s, q_{\rho}^2) \, ,
\end{align}
where
\begin{equation}
	\beta_5^2(s, q_{\rho}^2)
	= \beta_{VP}^2(s, q_{\rho}^2, M_\eta^2) \, .
\end{equation}
The $\rho(770)$ spectral function $\sigma_{\rho}$ is identical to the one given by Eq.~(\ref{eq:rho-spectral-function}). A more rigorous dispersive treatment of a related process is carried out in Ref.~\cite{Holz:2015tcg}.

\subsection[Channel 6: $\pi KK$]{Channel 6: ${\pi KK}$}
The $\pi KK$ channel is built using the $K^*K$ intermediate state,
\begin{equation}
	\raisebox{-1.5cm}{\includegraphics[]{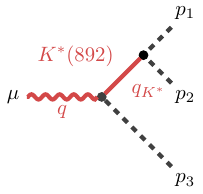}}
		= H_{\pi KK}^\mu(q, p_1, p_2, p_3) \,.
\end{equation}
Again, we smear out the $K^*$ mass using the spectral density,
\begin{align}
	\disc \Pi_{\pi KK}(s) & = 2i \int_{(\Mpi+M_K)^2}^{(\sqrt{s}-M_K)^2}
	\diff q_{K^*}^2 \, \sigma_{K^*}(q_{K^*}^2) \notag\\
    &\qquad\quad\times\tilde{\PSF}(s, q_{K^*}^2, M_K^2) \, ,
\end{align}
where
\begin{equation}
	\tilde{\PSF}(s, q_{K^*}^2, M_K^2) = \frac{1}{3}
	\PSF(s, q_{K^*}^2, M_K^2) \,
	\beta_{VP}^2(s, q_{K^*}^2, M_K^2) \, .
\end{equation}
The $K^*$ spectral function reads
\begin{align}\label{eq:kstar-spectral-function}
	\sigma_{K^*}(q_{K^*}^2) &= - \frac{1}{\pi} \Im\big[G_{K^*}(q_{K^*}^2)\big] \, , \nonumber \\
	G_{K^*}(q_{K^*}^2) &= \frac{1}{q_{K^*}^2 - \hat{M}_{K^*}^2 + i \hat{M}_{K^*}\hat{\Gamma}_{K^*}(q_{K^*}^2)} \, .
\end{align}
We generate the width of the $K^*$ using the $\piK$ channel,
\begin{equation}
	\hat{\Gamma}_{K^*}(q_{K^*}^2)
	= \frac{\hat{g}_{K^*\piK}^2}{i\hat{M}_{K^*}} \Pi_{\piK}(q_{K^*}^2) \, .
\end{equation}
The bare parameters $\hat{g}_{K^*\piK}, \hat{M}_{K^*}$ are obtained building in the $K^*$ pole position $\sqrt{s_{K^*}}= 0.890 \GeV - i \times 0.026 \GeV$ \cite{ParticleDataGroup:2026mpi} and they read
\begin{equation}
	\hat{g}_{K^*K\pi} = 7.07 \, ,
	\quad
	\hat{M}_{K^*} = 0.941 \GeV \, .
\end{equation}
A dispersive analysis of the $K\pi$ scattering amplitude underlying $\hat{\Gamma}_{K^*}$, together with the isospin decomposition of the $\gamma K^*K$ vertex required to project this channel onto the isovector sector, is provided in Ref.~\cite{Dax:2020dzg} and further elaborated in~\ref{app:interactions}.

\subsection[Radiative decay widths $\Gamma_{V\to P\gamma}$]{Radiative decay widths ${\Gamma_{V\to P\gamma}}$}
\label{sec:radiative-decay-widths}

In Sec.~\ref{sec:channel-piomega} we established a connection between the normalization of the $\piomega$ transition form factor and the radiative decay width $\Gamma_{\omega\to\pi^0\gamma}$. The same constraint can be applied to the $\etarho$ and $\KstarK$ form factors, by generalizing Eq.~\eqref{eq:piomega-normalization-from-partial-width} to the relation
\begin{equation}
	\Gamma_{V \to P\gamma} = \frac{\alpha(M_V^2 - M_P^2)^3}{24 M_V^3} |f_{VP}(0)|^2 \, .
\end{equation}
Special care needs to be taken when it comes to the isovector projection. Explicit isospin factors for all pertinent channels are presented in~\ref{app:interactions}.

\subsection{Isospin-breaking contributions}\label{sec:IB-contributions}

The only isospin-breaking effects considered in this work are $\rho$--$\omega$ and $\rho$--$\phi$ mixing~\cite{Hanhart:2016pcd}. The $\omega$ signal is clearly visible on top of the $\rho$ peak in the $\pi^+\pi^-$ channel. Moreover, the most recent {CMD}-3 measurement \citePIPIfromCMD{} offers a very high-resolution picture of the $\phi$ region. We incorporate these effects via a multiplicative factor
\begin{equation}
	F_\pi^V(s) \mapsto F_\pi^V(s) \bigg(
	1 + \sum_{V \in \{\omega, \phi\}} s \, \kappa_V \, \mathrm{BW}_{V}(s)
	\bigg) \, ,
\end{equation}
with
\begin{equation}
\label{BW_propagator}
	\mathrm{BW}_{V}(s) = \frac{1}{s -  M_V^2 + i  M_V \Gamma_V} \, .
\end{equation}
This is the only place in the model where unitarity is compromised. The unitarized alternative would have been explicitly adding isospin-breaking {channels} to incorporate such mixing effects, but the costs for this procedure far outweigh the benefits. For the current application, modeling these narrow signals using the sum of Breit--Wigner distributions is completely sufficient; more rigorous dispersive treatments of such mixing in related processes are available in Refs.~\cite{Colangelo:2022prz,Holz:2022hwz,Hoferichter:2023bjm,Cao:2025ncx}. The parameters $\kappa_{\omega,\phi}, M_{\omega,\phi}$ are determined from fitting, while the widths $\Gamma_{\omega,\phi}$ are fixed to the values from Ref.~\cite{Hoferichter:2023bjm}.\footnote{Note that the mass parameters in Eq.~\eqref{BW_propagator} do not correspond directly to the
masses from Ref.~\cite{ParticleDataGroup:2026mpi}, as the latter include VP effects; see Ref.~\cite{Holz:2022hwz} for more details. For simplicity, we keep the same notation, with the understanding that the fit parameters always refer to the VP-subtracted masses.} The coupling constants $\kappa_{\omega,\phi}$ are allowed to be complex, with small phases, constrained individually for different $\pipi$ data sets. The mass of the $\omega$, $M_\omega$, is also fit to different data sets with individual constraints, based on Ref.~\cite{Stoffer:2023gba}.

\begin{table*}[t]
  \centering
  \renewcommand{\arraystretch}{1.3}
  \scalebox{1}{
  \begin{tabular}{l l l l c}
    \toprule
    Channel & Data set & Process & $N_\text{data}$ & $\sqrt{s}$ \\
    \midrule
    \multirow{3}{*}{$\pi\pi$}
      & BaBar~\cite{BaBar:2012bdw}       & $e^+e^-\to\pi^+\pi^-$ & 337 & $0.30$--$2.95$   \\
      & KLOE~\cite{KLOE-2:2017fda} & $e^+e^-\to\pi^+\pi^-$ & 193 & $0.32$--$0.97$ \\
      & CMD-3~\cite{CMD-3:2023alj}       & $e^+e^-\to\pi^+\pi^-$ & 209 & $0.33$--$1.20$   \\
    \cmidrule(lr){1-5}
    \multirow{4}{*}{$\pi\omega$}
      & BaBar~\cite{BaBar:2017zmc}       & $e^+e^-\to\pi^0\omega$ & 40 & $0.92$--$2.50$ \\
      & CMD-2~\cite{CMD-2:2003bgh}       & $e^+e^-\to\pi^0\omega$ & 25 & $0.94$--$1.38$ \\
      & SND~\cite{Achasov:2000wy, Achasov:2016zvn}        & $e^+e^-\to\pi^0\omega$ & $79$ & $0.92$--$2.00$   \\
      & NA60~\cite{NA60:2016nad,NA60:2009una}         & $\omega\to\pi^0\ell^+\ell^-$ & $43$ & $0.21$--$0.63$ \\
    \cmidrule(lr){1-5}
    \multirow{1}{*}{$4\pi$}
      & BaBar~\cite{BaBar:2017zmc}       & $e^+e^-\to4\pi$ & 96 & $0.61$--$2.99$ \\
    \cmidrule(lr){1-5}
    \multirow{2}{*}{$K\bar{K}$}
      & BaBar~\cite{BaBar:2018qry}       & $\tau\to K\bar K\nu_\tau$    & 15 & $1.00$--$1.60$ \\
      & Stamen et al.\ ~\cite{Stamen:2022uqh} & DR & 60 & $0.00$--$0.98$          \\
    \cmidrule(lr){1-5}
    \multirow{3}{*}{$\eta\pi\pi$}
      & BaBar ~\cite{BaBar:2007qju}       & $e^+e^-\to\eta\pi^+\pi^-$ & 35 & $1.07$--$2.92$    \\
      & CMD-2 ~\cite{CMD-2:2000mlo}       & $e^+e^-\to\eta\pi^+\pi^-$ & 6 & $1.28$--$1.38$ \\
      & SND ~\cite{SND:2014rfi}           & $e^+e^-\to\eta\pi^+\pi^-$ & 33 & $1.23$--$2.00$ \\
    \cmidrule(lr){1-5}
    $\pi K\bar{K}$
      & BaBar ~\cite{BaBar:2007ceh}       & $e^+e^-\to\pi K\bar K$ & 48 & $1.41$--$3.00$    \\
    \bottomrule
  \end{tabular}}
    \caption{Data sets included in the global fit, including number of data points $N_\text{data}$ and energy range in $\sqrt{s}$ (in GeV). The latter
           refers to the center-of-mass energy for the $e^+e^-$ processes and to the invariant
           mass of the dilepton or hadronic system in the decay processes. For the $K\bar K$ channel, the dispersive analysis (DR) from Ref.~\cite{Stamen:2022uqh} is used as additional input. For KLOE~\cite{KLOE-2:2017fda} two data points are removed in accordance with Ref.~\cite{Colangelo:2018mtw}.}
  \label{tab:datasets}
\end{table*}

\section{Fitting}
\label{sec:fitting}

We perform simultaneous fits to the collection of exclusive hadronic cross-section data enumerated in Sec.~\ref{sec:channels}, spanning six distinct channels across a broad energy range. This multi-channel approach introduces non-trivial complications, both on the data side and in the optimization of the model parameters. In the following we describe the relevant challenges and the procedures adopted to address them. The data sets included in the fit are summarized in Table~\ref{tab:datasets}.

\subsection{Data set considerations}
\label{sec:dataset-considerations}

The experimental data sets assembled for this analysis exhibit substantial diversity in their kinematic coverage, statistical precision, and energy reach. Within the $\pipi$ channel, the leading measurements---{BaBar}~\citePIPIfromBABAR{}, {CMD}-3~\citePIPIfromCMD{} and {KLOE}~\citePIPIfromKLOE{}---differ considerably in their kinematic range: the {BaBar} data extends to center-of-mass energies well above $1\GeV$, while the {KLOE} measurements terminate before $1\GeV$ and the {CMD}-3 data ends shortly above the $\phi(1020)$ resonance. All three data sets feature dense energy binning near the $\rho(770)$ peak, where the cross section is largest, but become increasingly sparse at higher energies. Further details of the data for the pion VFF are discussed in \ref{sec:data}.

The situation is qualitatively different in the inelastic channels. The $\fourpi$ cross section has been measured with impressive precision over a wide energy range~\citeALLFOURPI{}, providing a strong constraint on the model. However, the $\aonepi$ isobar approximation used to construct the four-pion self-energy does not capture the complete dynamics of the four-body final state, which, as discussed in Sec.~\ref{sec:channel-4pi}, at higher energies receives contributions from additional substructures beyond the dominant $a_1\pi$ intermediate state, and at low energies may be modified by non-negligible rescattering effects. Consequently, perfect agreement with the $\fourpi$ data cannot be expected from the model by construction, and this channel is fit with the understanding that the isobar treatment provides only an approximate description.

The $\piomega$ channel is probed by two complementary observables, as described in Sec.~\ref{sec:channels}: the $\epluseminus \to \piomega$ production cross section and the $\omega \to \pi^0\ell^+\ell^-$ differential decay rate. The production threshold $\sqrt{s} = \Momega + \Mpizero \simeq 0.92\GeV$ lies just above the $\rho(770)$ peak, so the cross-section data~\citePRODUCTIONPIOMEGA{} cover only the region above the peak. The Dalitz decay data from NA60~\citeDECAYPIOMEGA{}, on the other hand, cover the time-like region up to the kinematic endpoint $\sqrt{s} = \Momega - \Mpizero \simeq 0.65\GeV$, which lies below the $\rho(770)$ peak.\footnote{The steep rise of the Dalitz decay data at maximal dilepton invariant masses is not understood theoretically~\cite{Terschluesen:2010ik,Schneider:2012ez,Danilkin:2014cra,JPAC:2020umo}, despite the role of non-trivial rescattering effects~\cite{Niecknig:2012sj}.} Together, both data sources bracket the $\rho(770)$ region from either side, but leave the peak itself unconstrained by the $\piomega$ channel. This poses an additional challenge to the minimizer, which takes on the responsibility of reconstructing the peak without explicit constraints from data.

\subsection{The D'Agostini bias}
\label{sec:dagostini}

Experimental data sets commonly report correlated systematic uncertainties as multiplicative normalization factors. When the $\chi^2$ function is minimized using a covariance matrix whose correlated components are estimated from the central values of the data themselves, a systematic bias is introduced: the optimizer can reduce the effective $\chi^2$ by deflating the theoretical prediction, since doing so simultaneously reduces the data-derived covariance matrix entries and hence the apparent penalty~\cite{DAgostini:1993arp, DAgostini:2000uvy}. This mechanism, known as the D'Agostini bias, is particularly significant when the systematic uncertainties constitute a non-negligible fraction of the total error budget.

\begin{table*}[t]
	\centering\renewcommand{\arraystretch}{1.3}
    
	\begin{tabular}{lccc}
		\toprule
		\textbf{Parameters}                          & \textbf{$\boldsymbol{n_\ch}$ channels, $\boldsymbol{n_\res}$ resonances} & \textbf{7, 3} &  \textbf{7, 4}\\
		\midrule
		Background strength $f_{0\, ab}$            & $(n_\ch^2 + n_\ch) / 2$           & $28$            & $28$        \\
		Resonances masses $M_k$                     & $n_\res$                                       & $3$     & $4$                          \\
		Channel--resonance couplings $g_a^k$        & $n_\ch \times n_\res$                          & $21$    & $28$                          \\
		Photon--resonance couplings $a_k$           & $n_\res$                                       & $3$         & $4$                      \\
		Mixing parameters $|\kappa_V|, \arg(\kappa_V), M_V, \Gamma_V$ & $n_V \times 4$                                 & $8$    & $8$                           \\\midrule
		\textbf{Total}                              &                                      & $\boldsymbol{63}$& $\boldsymbol{72}$\\
		\bottomrule
	\end{tabular}
	\caption{Number of parameters included in the fit. The effective number of channels is 7 since the $\aonepi$ channel exhibits two independent Lorentz structures. 
    Each additional resonance adds 9 new parameters, 7 from the channel--resonance coupling and another parameter each for its bare mass and coupling to the photon. 
    Even though the masses $M_{\omega,\phi}$ and widths $\Gamma_{\omega,\phi}$ technically enter the fitting routine, they are heavily constrained based on Refs.~\cite{Stoffer:2023gba,Hoferichter:2023bjm}; see Sec.~\ref{sec:IB-contributions} for more details.}
	\label{tab:parameter-number}
\end{table*}

To address this, we adopt the procedure from Ref.~\cite{Ball:2009qv}, in which the multiplicative part of the covariance matrix is constructed using the theoretical prediction at each iteration rather than the experimental central values. In particular, the cost function is given as a quadratic form
\begin{equation}
	\chi^2=(f(x_i)-y_i)^T\text{Cov}^{-1}_{ij}(f(x_j)-y_j) \, ,
\end{equation}
with the data point $(x_i,y_i)$, the model value $f(x_i)$, and the full covariance matrix of the data being the sum of the statistical and systematic covariance matrices
\begin{equation}
	\text{Cov}_{ij}=\text{Cov}^{\mathrm{stat}}_{ij}+\text{Cov}^{\mathrm{sys}}_{ij} \, .
\end{equation}
For the iterative procedure the covariance matrix is redefined at every iteration, so that
\begin{equation}
	\text{Cov}^n_{ij}=\text{Cov}^{\mathrm{stat}}_{ij}+\frac{\text{Cov}^{\mathrm{sys}}_{ij}}{y_iy_j}f^{n-1}(x_i)f^{n-1}(x_j) \, ,
\end{equation}
where $f^{n-1}(x_i)$ are the fit results from previous iteration.
The procedure typically converges after at most a few iterations.
This prescription breaks the feedback loop between the fit parameters and the covariance matrix, preventing the artificial deflation of the theory curve. In practice, the procedure is implemented iteratively: an initial fit is carried out with the covariance matrices estimated from the data, and the resulting theory prediction is subsequently used to recompute the covariance matrices for the next iteration. This cycle is repeated until convergence, yielding an unbiased estimate of the goodness of fit.

\subsection{Optimization and post-processing}
\label{sec:optimization}

The parameter space of the model is large, comprising the bare masses and couplings for three vector resonances $(\rho,\, \rho',\, \rho'')$, the background potential matrix $f_0$, and the isospin-breaking mixing parameters for the $\omega$ and $\phi$, summarized in Table~\ref{tab:parameter-number}. This results in a high-dimensional and non-convex optimization landscape with multiple local minima. To navigate this space effectively, we employ two complementary minimization strategies: a gradient-based minimizer~\cite{James:1975dr,iminuit} for efficient local descent, and a global optimizer based on the differential evolution algorithm~\cite{Storn1997,VERMA2026131451,Virtanen:2019joe} for broad exploration of the parameter space.

The large number of free parameters raises the risk of overfitting. We guard against this by restricting the default resonance content to the minimal set physically motivated in the energy region under consideration: three $\rho$ states, as enumerated above. In addition, to assess the stability of the fit results, we also tested the influence of a fourth resonance, increasing the number of parameters as given in Table~\ref{tab:parameter-number}.

A further complication is the appearance of spurious narrow resonances as fitting artifacts. This is most likely to occur when the data binning is coarse, as the optimizer may insert a narrow structure between adjacent data points to reduce the local $\chi^2$ without physical justification. We filter such solutions in a post-processing step by discarding curves with excessively large derivatives in the cross section, which serve as a diagnostic for anomalously narrow structures.

Finally, the pion VFF is expected to decrease as $1/s$ at large $s$~\cite{Chernyak:1977as,Chernyak:1980dj,Efremov:1978rn,Efremov:1979qk,Farrar:1979aw,Lepage:1979zb,Lepage:1980fj}, implying that the phase of $\FpiV(s)$ should asymptotically approach $\pi$. This behavior is not automatically enforced by the {two-potential formalism}. We address this through two complementary methods: (a) in certain fitting configurations, pseudodata points at high energies guide the fit towards the correct asymptotic phase already at the minimization stage; (b) a post-processing filter is applied to discard solutions whose phase deviates substantially from $\pi$ in the region around $5$ GeV.

\subsection{Fitting regimes}
\label{sec:fitting-regimes}

Beyond the individual data and model-side considerations above, several higher-level choices govern the fitting protocol.

\paragraph{Background structure.}
We consider a full background, in which all entries of the symmetric matrix $f_0 \in \mathbb{R}^{n_\ch \times n_\ch}$ are treated as free parameters. However, the parameter space is limited. As can be deduced from Eqs.~\eqref{eq:FF-definition} and~\eqref{eq:def-VF}, the background parameters can create poles for space-like values of $s$, i.e., $s<0$. 
To avoid the occurrence of such poles during the fitting, we implement two separate tests for each set of parameters with which the formalism is evaluated. We perform a closed-contour integration around the real axis in the region $-\mu^2\leq s <s_{\mathrm{thr},\pipi}$, where $\mu\simeq 10^{5} \GeV$; according to the Cauchy integration formula, this integral will vanish if no poles lie within the contour. However, if multiple poles are included, their residues can cancel to the level of numerical noise of a pole-free integration. For that reason, we implement, in addition, a check for peaks on a fine grid along the real axis in the same region.
Together both methods work well to prohibit the fit from forming these spurious poles, which ensures that the restricted setup from Sec.~\ref{sec:background_potential} is implemented. In the $\Tcal$-matrix, space-like poles could be tolerated as an approximation of LHCs, but then a multi-channel MO treatment as in Eq.~\eqref{eq:Omnes-matrix} would be required to ensure that no such singularities appear in the VFF. We leave such an extension to future work, and checked explicitly that the resulting VFF fulfills its dispersion relation, which would be spoiled in the presence of unphysical left-hand singularities.

\paragraph{Data set weights.}
In the default scenario, all data sets contribute to the total $\chi^2$ on equal footing. We additionally explore scenarios in which the $\chi^2$ contributions from the $\pipi$ data sets are enhanced by different numerical factors $w > 1$, i.e., the uncertainties reduced by $\sqrt{w}$, artificially increasing their relative importance beyond what the experimental uncertainties alone would dictate. This serves two purposes: obtaining better initial conditions for subsequent fitting iterations, and testing whether the model is capable of reproducing the pion VFF to high precision in isolation---a relevant check given that current dispersive approaches fit only to $\pipi$ data below $1\GeV$ and do not include explicit inelastic contributions. In particular, 
the final results presented in Sec.~\ref{sec:results}
explore the transition from the equal-weight case to the $\pi\pi$-dominated scenario. 

\paragraph{Covariance matrix treatment.}
Incorporating the full experimental covariance matrices---including all bin-to-bin correlations---significantly complicates the fitting procedure and impedes diagnostics. As a practical strategy, at the early stages of optimization decorrelated covariance matrices are used, in which only the diagonal elements are retained. This reduces the sensitivity to off-diagonal correlations and simplifies the identification of poorly constrained regions. Solutions obtained with decorrelated configurations then serve as starting points for subsequent fits in which the full covariance matrices are reinstated.

\paragraph{Iterative ensemble construction.}
We perform fits for three cases, corresponding to the three most precise $\pipi$ data sets: {BaBar}, {CMD}-3, and {KLOE}. In each case, the pion production data are drawn only from the corresponding experiment, while the inelastic channel data remain identical across all three. To retain the high-energy signal shape of the pion {VFF}, we use the {BaBar} tail for {CMD}-3 and {KLOE} fits. However, to accommodate the systematic differences between the data sets, we modify the uncertainties of the tail by adding a fully correlated systematic covariance matrix with 2\% relative errors.

The $\pi\pi$ {$P$-wave} phase shift, used as an external constraint on the dispersive reconstruction of the background, is taken individually for each case from Ref.~\cite{Stoffer:2023gba}, which provides data-set-consistent dispersive determinations of this phase. The bounds on the $\rho$--$\omega$ mixing parameters are similarly drawn from the same reference. These inputs are not independent of the pion data: they have been derived in a framework that is consistent with the respective $\pipi$ measurements, ensuring a coherent treatment of the three cases.

To reduce the risk of being trapped in suboptimal local minima, we adopt an iterative cross-feeding procedure: upon completing each fitting iteration, the final parameter sets obtained for the three data sets are exchanged and used as initial conditions for the next iteration of the other two. Whenever one data set finds an improved minimum, the corresponding configuration is thereby shared across the ensemble. After a sufficient number of such iterations---combining gradient-based and global minimization at various stages---we obtain ensembles of fits for each data set. The distributions of per-data-set $\chi^2$ values over these ensembles constitute an important figure of merit for the comparison of {BaBar}, {CMD}-3, and {KLOE}.

\section{Results}
\label{sec:results}

\begin{table}[t]
	\centering\renewcommand{\arraystretch}{1.3}
	\begin{tabular}{lccc}
		\toprule
		\textbf{Fit}     & $\boldsymbol{n_\res}$& \textbf{Weights} & \textbf{Covariance matrix} \\
		\midrule
		Fit \#1 & 3       & equal   & correlated        \\
		Fit \#2 & 3   & equal   & decorrelated        \\
		Fit \#3 & 4       & equal & correlated        \\
		Fit \#4 & 3       & unequal (9)   & correlated        \\ 
		Fit \#5 & 3       & unequal (9)   & decorrelated        \\ 
		Fit \#6 & 3       & unequal (4)   & correlated        \\ 
		Fit \#7 & 3       & unequal (2)   & correlated        \\ \bottomrule
	\end{tabular}
	\caption{Summary of the seven fitting configurations presented in Sec.~\ref{sec:results}. The second column gives the number of poles build into the formalism. Equal weights means all channels contribute proportionally to their experimental uncertainties; unequal weights indicates that the $\pipi$ covariance matrices are multiplied by a factor $w$. ``Decorrelated'' or ``correlated'' in the last column indicates whether the off-diagonal elements of the covariance matrices are discarded or retained.}
	\label{tab:fit-configurations}
\end{table}

To best portray the results of the fitting strategies discussed in Sec.~\ref{sec:fitting-regimes}, we present seven different fit configurations, listed in Table~\ref{tab:fit-configurations}. Fit~\#1 is performed using the full (symmetric) background potential, with no artificial enhancement of selected data sets, minimized using the correlated covariance matrices. To see the effect of correlations, Fit~\#2 uses only diagonal covariance matrices. To understand how a better description of the pion data influences the compatibility of the different experiments, fits with unequal weights are used. Fit~\#7 enhances the contribution of the pion VFF data by $w=2$, Fit~\#6 uses $w=4$, and Fit~\#4 uses $w=9$. The weights are chosen such that the transformation of the maximum weight scenario to the equal weights scenario can be investigated. To understand the behavior of the correlation better in the unequal weights case, Fit~\#5 uses decorrelated covariance matrices and $w=9$. Furthermore, we include Fit~\#3, which changes the number of resonances we explicitly build into the formalism to $n_\mathrm{R}=4$. In this way we can try to understand the effect additional freedom has on the description of the data.

To evaluate the fit quality and behavior, we present the comparison to data and the distribution of the $\chi^2$ in several different ways, starting with Fit~\#1 in Sec.~\ref{ssec:corr_equ}. The other fit configurations listed in Table~\ref{tab:fit-configurations} were evaluated based on the same diagnostics, with the key conclusions discussed in the subsequent sections.

% --- figures for Fit 1
\begin{figure*}[t]
	\centering
	\includegraphics[width=0.8\linewidth]{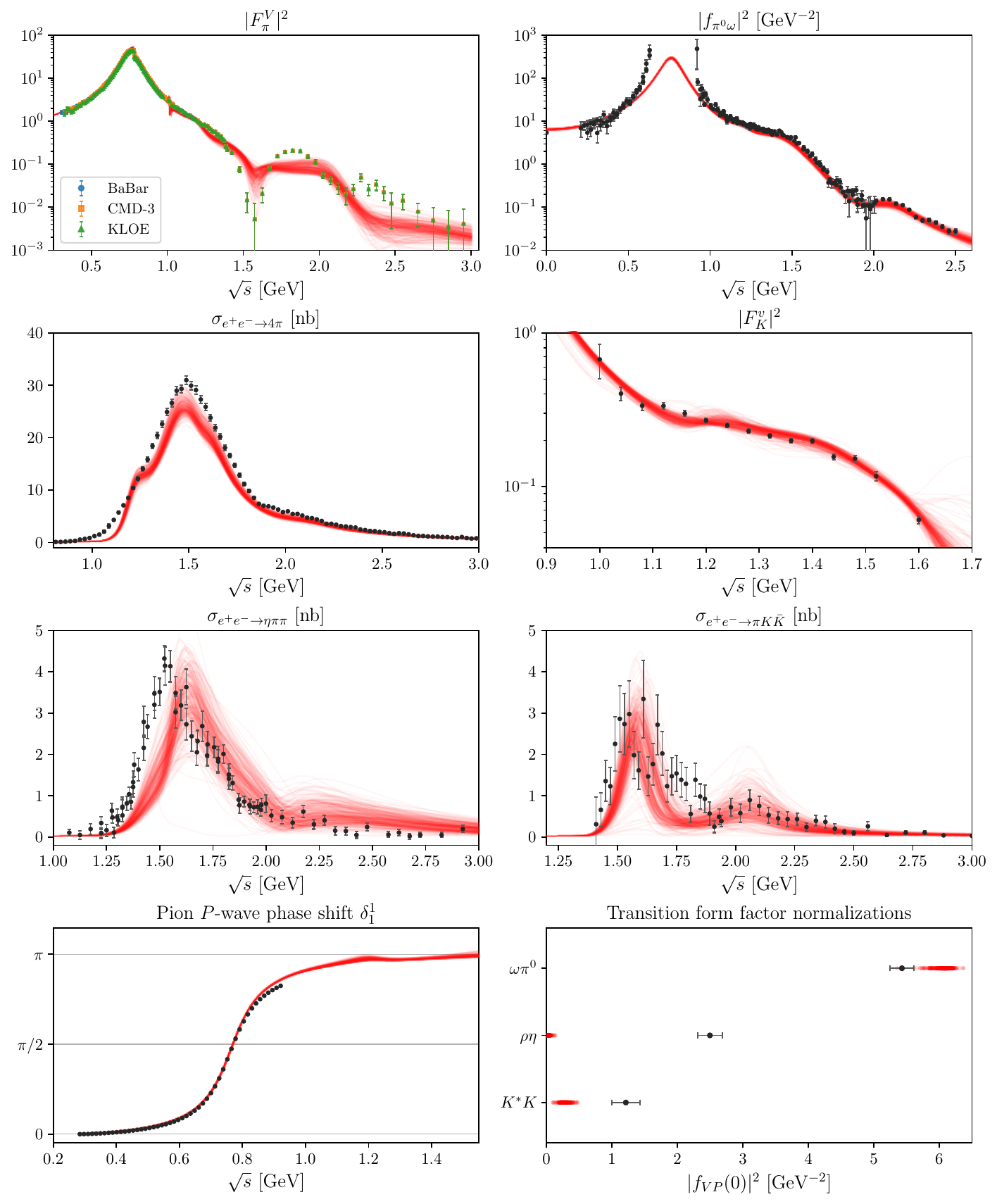}
	\caption{Model performance for Fit~\#1 (corr, $w=1$), comparing the ensemble of fits to the data. For $\pi\pi$, $\pi^0\omega$ (first row), and $K\bar K$ (fourth figure), we convert the cross-section data to the form factor squared, while $4\pi$ (third figure), $\eta\pi\pi$, and $\pi K\bar K$ (third row) are best compared at the cross-section level. The last row shows the $\pi\pi$ $P$-wave phase shift and the normalizations of the transition form factors.}
	\label{fig:FIT1_curves}
\end{figure*}

\begin{figure*}[t!]
    \centering
    \includegraphics[width=\linewidth]{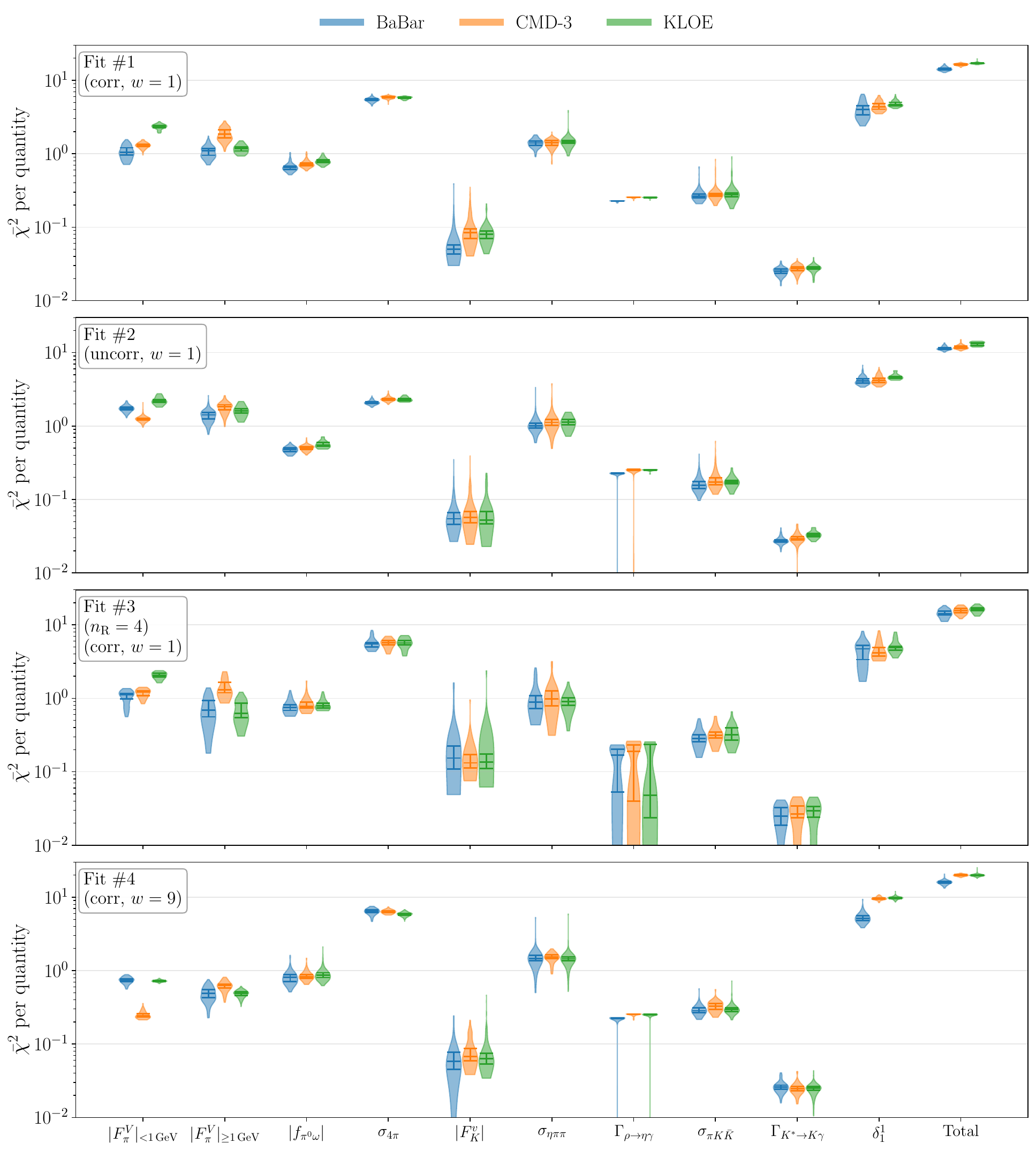}
    \caption{Violin plots of the individual reduced $\chi^2$ contributions per quantity for Fit~\#1, \#2, \#3, and \#4.}
    \label{fig:violin_plot}
\end{figure*}

\begin{figure*}[t]
	\centering
	\includegraphics[width=\linewidth]{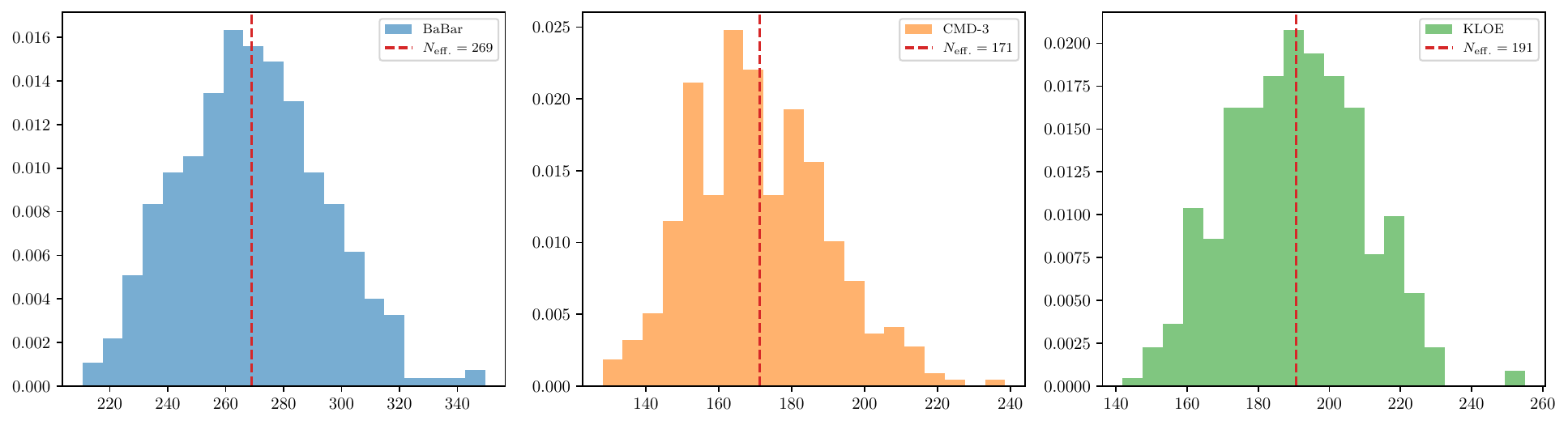}
	\caption{Determination of the effective number of degrees of freedom $N_\text{eff}$ for Fit~\#1. The peak value (red line) is determined by fitting a $\chi^2$ distribution to the histograms.}
	\label{fig:fit-N1-chi2-fullbg-111111-decorr-Neff}
\end{figure*}

\subsection{Correlated fit with equal weights}
\label{ssec:corr_equ}

\paragraph{Performance of the fit.}
Figure~\ref{fig:FIT1_curves} illustrates the performance of Fit~\#1, including the ensembles for all three $\pi\pi$ data sets in the same set of figures. Since the $\chi^2$ function exhibits a highly non-convex landscape in the high-dimensional parameter space, a single best fit is not representative of the overall fit performance. We therefore retain all solutions that satisfy a minimal set of quality criteria, a cut in $\chi^2$ and the absence of unphysical resonance artifacts, as detailed in Sec.~\ref{sec:optimization}. In particular, Fig.~\ref{fig:FIT1_curves} illustrates to what extent the model is able to reproduce, simultaneously, the various inelastic data sets. It is obvious that at several places the description leaves room for improvement, indicating the quality that can be achieved without explicit LHC structures in the $\Tcal$-matrix.

\paragraph{Individual ${\chi^2}$ contributions.}
This observation can be made more quantitative in terms of the individual $\chi^2$ contributions shown in Fig.~\ref{fig:violin_plot}, in terms of violin plots 
that represent the $\chi^2$ distributions across the respective fit ensembles, now displayed separately for BaBar, CMD-3, and KLOE, while  Fig.~\ref{fig:FIT1_curves} represents the combination of all three.

The $\pipi$ channel is divided into two energy regions, separated at $\sqrt{s} = 1\GeV$, in accordance with the convention established in previous dispersive studies~\cite{Colangelo:2018mtw,Colangelo:2022prz,Stoffer:2023gba,Leplumey:2025kvv}. This division is necessary for a fair comparison of the three data sets: BaBar data extend to center-of-mass energies well beyond $1\GeV$, whereas KLOE measurements terminate before this threshold, and CMD-3 data end shortly above the $\phi(1020)$ resonance. Judging the fit quality of KLOE or CMD-3 based on the high-energy tail, where only the BaBar data provide constraints, would therefore not constitute an unbiased comparison, even though a $2\%$ fully correlated systematic uncertainty has been added to the BaBar tail when it is used together with the other data sets; see Sec.~\ref{sec:fitting-regimes}. Moreover, the number of data points, $N_i$, even in the same energy region below $1\GeV$ is sufficiently different for the three $\pi\pi$ data sets that corrections are necessary for meaningful comparisons of normalized $\chi^2$ values, while a direct comparison, such as in Fig.~\ref{fig:violin_plot}, becomes inaccurate.  For a proper qualitative and quantitative comparison we consider two separate bootstrap procedures, as described in the following. 

\paragraph{Bootstrapping and resampling.} 
A common remedy is subsampling, i.e., the $m$-out-of-$n$ bootstrap without replacement, in which the $\chi^2$ is repeatedly evaluated on the same number $m$ of randomly drawn points from each data set. This, however, introduces an additional resampling uncertainty. 

For this reason, it is preferable to avoid the resampling procedure and directly normalize the $\chi^2$ values below $1\GeV$ in a way that can, in principle, be interpreted in a statistical sense. To this end, we devised a bootstrapping procedure as follows.
The results of a given fit are taken as center points of distributions, which are used together with the original covariance matrices to generate new pseudodata sets that are centered around the original fit. To keep comparability between the procedures for each experiment, the noise around the center values for all inelastic data is synchronized, while the $\pi\pi$ data sets have noise that is independent of each other. The pseudodata are used to perform new fits, starting from the fit parameters used to create the pseudodata. This is repeated and the $\chi^2$ distribution is gathered. The center of the distributions, shown in Fig.~\ref{fig:fit-N1-chi2-fullbg-111111-decorr-Neff} for Fit~\#1, gives us the effective number of degrees of freedom for each data set $N^i_\text{eff}$.

\begin{table}[t]
\centering
\begin{tabular}{lccc}
\toprule
 & BaBar & CMD-3 & KLOE \\
\midrule
$N$ & 270 & 172 & 193 \\
\midrule
Fit~\#1 & $269 $  & $171 $ & $191 $ \\
Fit~\#2 & $267 $ & $171 $ & $191 $ \\
Fit~\#3 & $269 $ & $171 $ & $191$ \\
Fit~\#4 & $268 $ & $170 $ & $190 $ \\
Fit~\#5 & $265 $ & $169 $ & $190 $ \\
Fit~\#6 & $269 $ & $170 $ & $190$ \\
Fit~\#7 & $269 $ & $170 $ & $191 $ \\
\bottomrule
\end{tabular}
\caption{Effective number of degrees of freedom $N_\text{eff}$ of the $\pi\pi$ data below $1\GeV$ for each fit and data set (mean and uncertainty from the bootstrap approach), compared to the number of data points $N$.}
\label{tab:fit_neff}
\end{table}

Repeating this procedure for all fit variants, we obtain the effective degrees of freedom collected in Table~\ref{tab:fit_neff}. In most cases, the fit requires only about $1$ to $3$ degrees of freedom, suggesting that the formalism spends most of its degrees of freedom accommodating the inelastic data and the $\pi\pi$ phase shifts. In the following, we use the resulting values of $N_\text{eff}$ to normalize the $\chi^2$ values for the $\pi\pi$ channel below $1\GeV$.

\begin{figure*}
    \centering
    \includegraphics[width=0.75\linewidth]{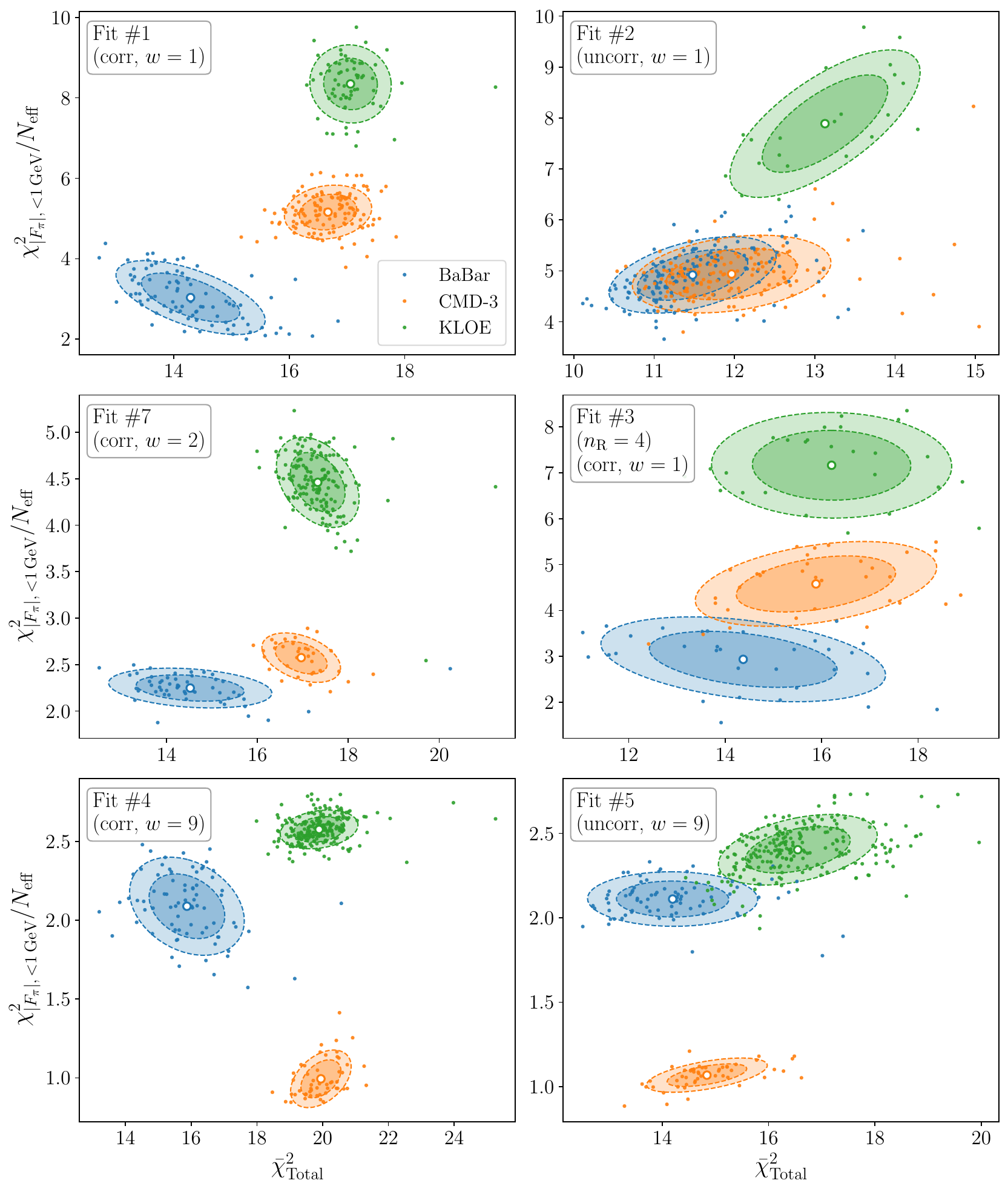}
    \caption{Reduced $\chi^2$ distributions for $\pi\pi$ below $1\GeV$, using the effective degrees of freedom given in Table~\ref{tab:fit_neff}, vs.\ total $\chi^2$ for Fit~\#1, \#2, \#3, \#4, \#5, and \#7. The inner ellipses refer to the one-dimensional $1\sigma$ projections (39\% C.L.), the outer ellipses to the two-dimensional $1\sigma$ range (68\% C.L.).}
    \label{fig:below_1GeV_alone}
\end{figure*}

\paragraph{$\chi^2$ distributions.}
Based on the normalizations determined from the bootstrapping procedure, we consider 
scatter plots with the total reduced $\chi^2$ as $x$-coordinate and the $\chi^2$ contribution in the pion VFF below $1\GeV$ as $y$-coordinate, as in Fig.~\ref{fig:below_1GeV_alone}, to analyze clustering of the fits in our ensembles in terms of the corresponding error ellipses. These ellipses can be used to compare the discriminatory power of the $\pi\pi$ and inelastic data among the three data sets: they measure how well each of the three pion data sets is described in the sub-$1\GeV$ region within a simultaneous fit to all six hadronic channels. 

We emphasize that these reduced $\chi^2$ values should not be directly compared with Refs.~\cite{Colangelo:2018mtw,Colangelo:2022prz,Stoffer:2023gba,Leplumey:2025kvv}, since the Roy-equation constraints are only implemented in an indirect manner, using phase shifts and $\omega$ parameters from Ref.~\cite{Stoffer:2023gba}. In Fig.~\ref{fig:violin_plot} the contribution from $\delta^1_1$ is shown separately, and would need to be included for a full comparison. In either case, without increasing the weight of the $\pi\pi$ data sets, the resulting reduced $\chi^2$ is rather poor, for all three data sets, which makes it important to study the stability of the resulting picture among all fit variants listed in Table~\ref{tab:fit-configurations}. In the following sections we discuss the most important points repeating these studies in the context of Fit~\#1 for the other scenarios.

% --- figures for Fit 2
\begin{figure*}[t]
	\centering
	\includegraphics[width=0.8\linewidth]{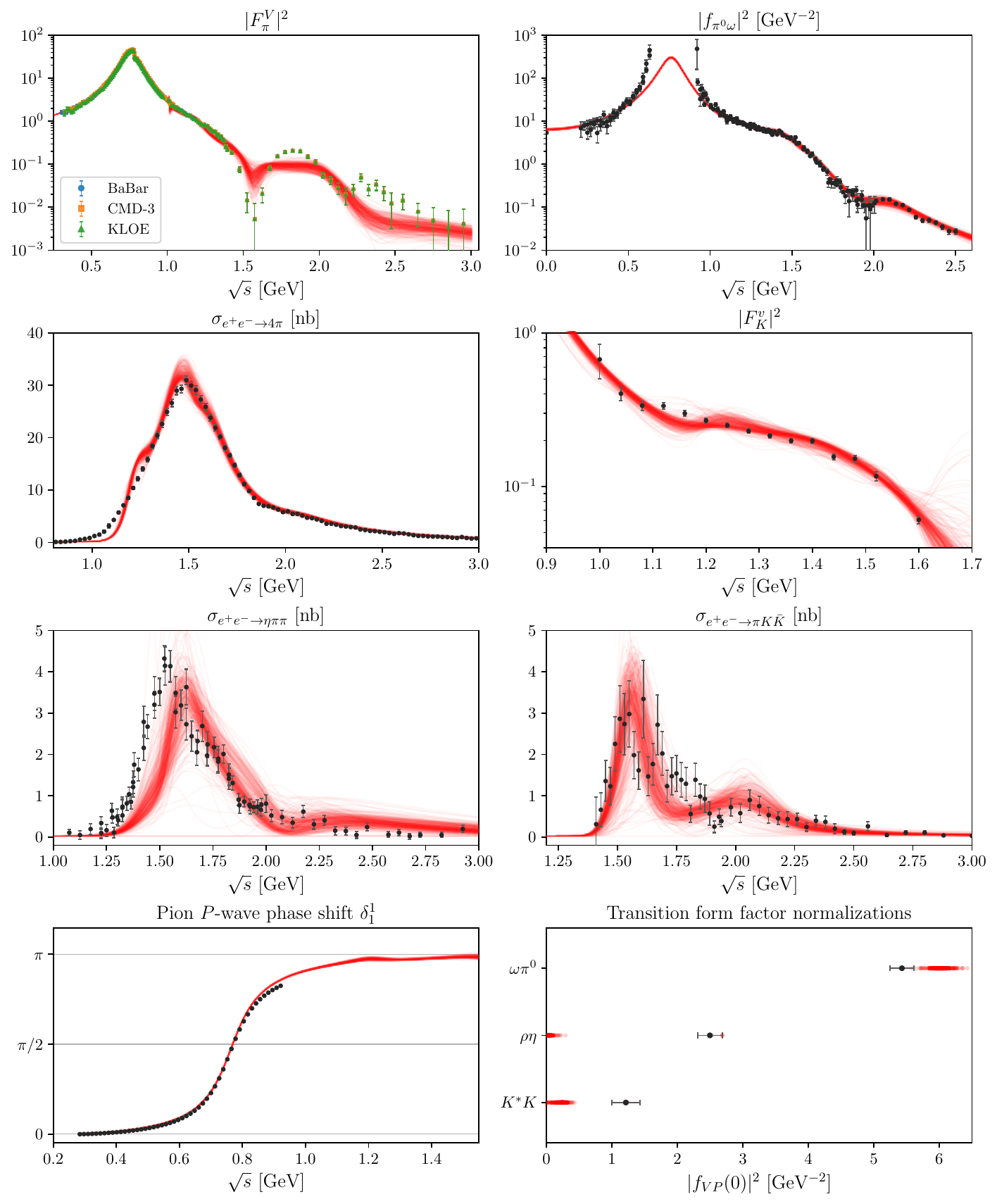}
	\caption{Model performance for Fit~\#2 (uncorr, $w=1$), in analogy to Fig.~\ref{fig:FIT1_curves}.}
	\label{fig:FIT2_curves}
\end{figure*}

\subsection{Decorrelation and fourth resonance}
\label{ssec:decorr_fourth}

\paragraph{Fit~\#2.}
Fit~\#2 still employs equal weights, but the covariance matrix of every set of data is taken to be diagonal. This will illustrate the influence of the correlation between data points in our fits. Figure~\ref{fig:FIT2_curves} shows the ensemble curves of the uncorrelated fit. The main change that can be observed is that the ensemble curves are qualitatively closer to the displayed data points, mainly observable in the $4\pi$ cross section and the $\pi^0\omega$ form factor data. The reason for this is that in Fig.~\ref{fig:FIT1_curves} the large correlations included in the fit allowed for systematic deviations from the data points. 

The individual $\chi^2$ contributions are also included in Fig.~\ref{fig:violin_plot}.
Even though the total $\chi^2$ is comparable to Fit~\#1, the contribution of the $4\pi$ cross section and the $\pi^0\omega$ form factor is smaller.
The most relevant changes become visible in 
the scatter plot shown in  Fig.~\ref{fig:below_1GeV_alone}. 
The ellipses are less well distinguished, partly as consequence of the different structure of the covariance matrices of the three $\pi\pi$ data sets. In particular, the BaBar and CMD-3 ellipses are no longer separated.

\begin{figure*}[t]
	\centering
	\includegraphics[width=0.8\linewidth]{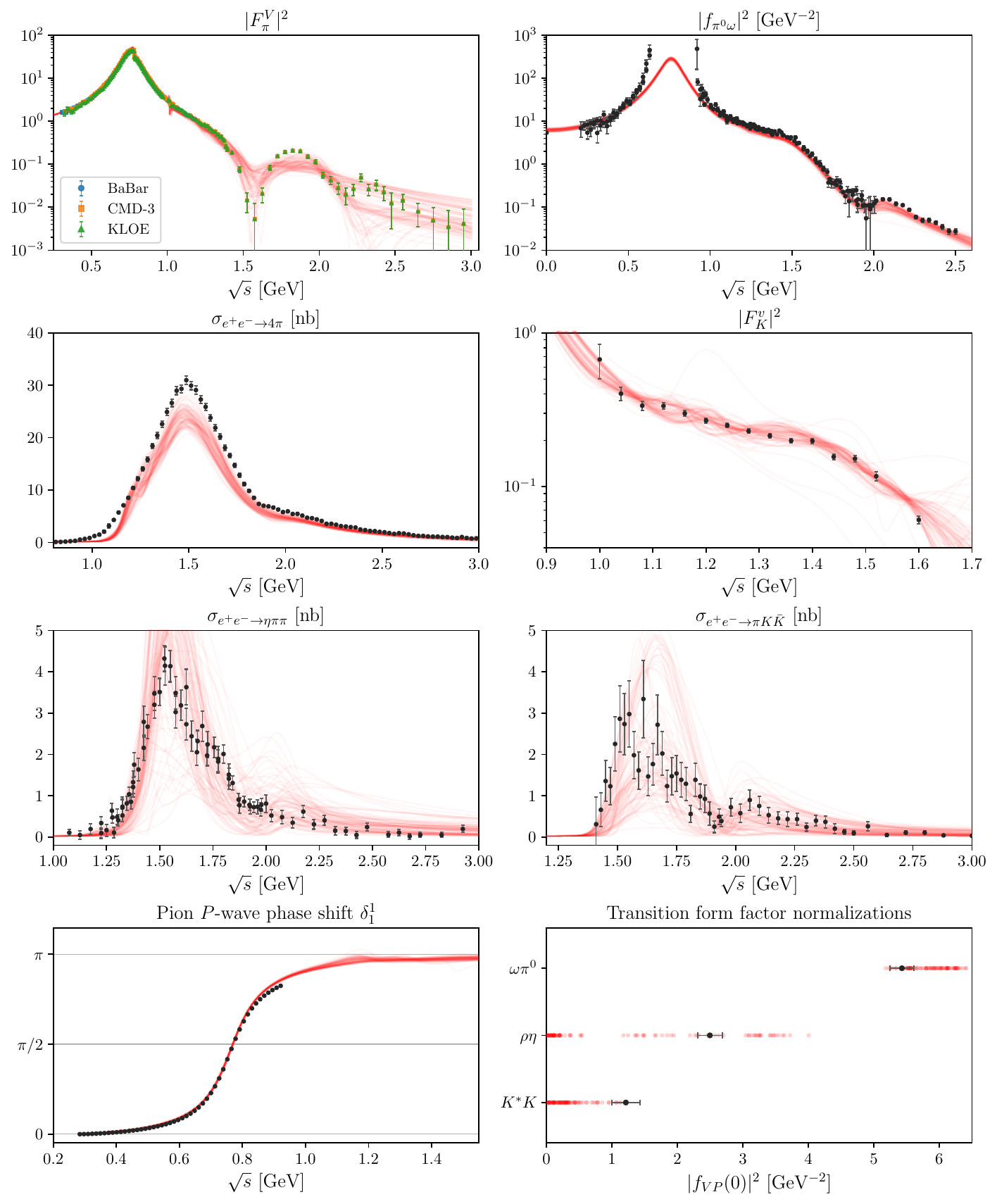}
    \caption{Model performance for Fit~\#3 ($n_\res=4$, corr, $w=1$), in analogy to Fig.~\ref{fig:FIT1_curves}.}
	\label{fig:FIT3_curves}
\end{figure*}

\paragraph{Fit~\#3.}
Fit~\#3 employs equal weights and the full covariance matrices, but an additional resonance is built into the model. This changes the physics content, allowing for more freedom in terms of an additional resonance that could account for  structure beyond the energy range in which $\rho$, $\rho'$, and $\rho''$ are expected.  The resulting curve ensembles are shown in 
Fig.~\ref{fig:FIT3_curves}. We observe an additional strong energy dependence for most fits at energies above $\simeq  1.9\GeV$, best visible in the pion VFF as a new minimum around $2.4\GeV$, which traces back to the fourth (bare) resonance included in the fit.  
Overall, the additional resonance structure renders the fits less stable, with fitting artifacts appearing more frequently, so that after post-processing the ensemble statistics is reduced compared to the $n_\res=3$ fits.

The $\chi^2$ contributions can be seen in Fig.~\ref{fig:violin_plot}.
No data set is described significantly better, instead, the new degree of freedoms seem to be shared among all data sets. Only the normalization of the transition form factors, as well as the cross sections of the related channels, show a large quantitative improvement. Still, in the scatter plot in Fig.~\ref{fig:below_1GeV_alone} one can see a small improvement in the description of the pion VFF data below $1\GeV$  compared to Fit~\#1 for all three experiments, while the hierarchy among them remains largely unchanged.

\begin{figure}[t]
    \centering
    \includegraphics[width=\linewidth]{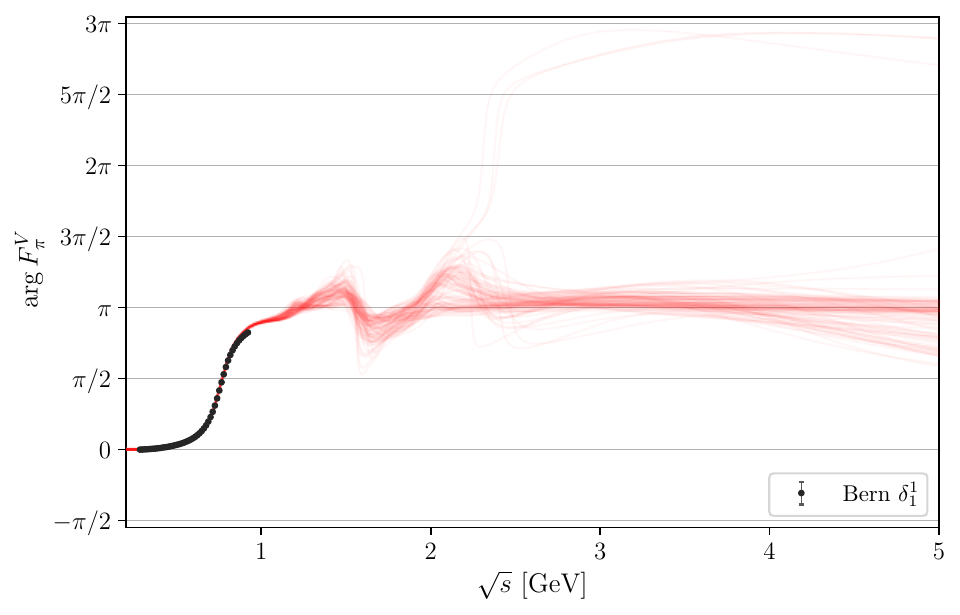}
    \caption{Pion VFF phases of Fit~\#3 up to the energy of $\sqrt{s}=5\GeV$.}
    \label{fig:FIT3_phase_5GeV}
\end{figure}

\begin{figure}[t]
    \centering
    \includegraphics[width=\linewidth]{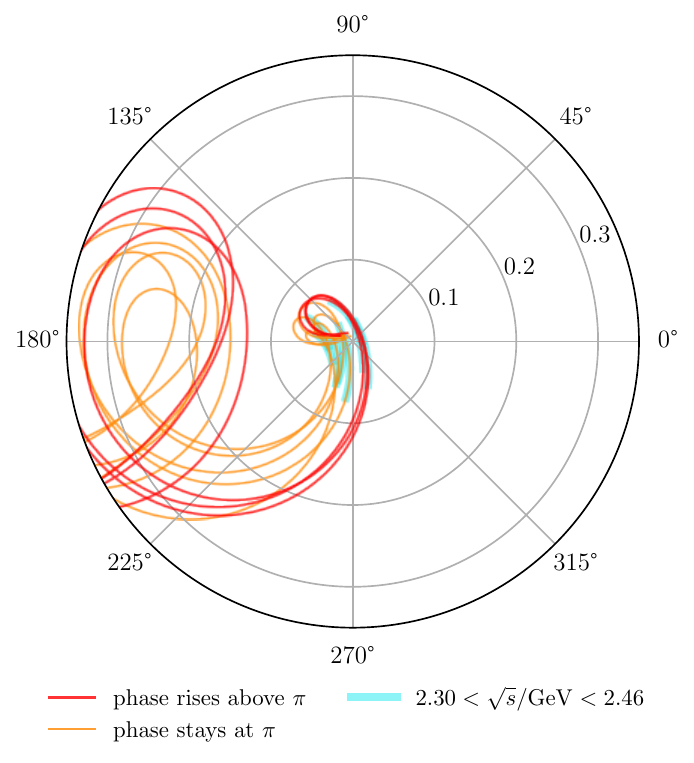}
    \caption{Pion VFF polar plot of a few example fits taken from the ensemble Fit~\#3, with radius $|F_\pi^V|$. 
    The blue highlighted region indicates the range $2.30\GeV<\sqrt{s}<2.46\GeV$. }
    \label{fig:FIT3_argand}
\end{figure}

A further feature of this ensemble is that the phase of the VFF
rises above $\pi$ and approaches a multiple of $\pi$ at high energies for some of the fits in the ensemble. This phase behavior is shown 
 in a larger region of $\sqrt{s}$ in Fig.~\ref{fig:FIT3_phase_5GeV}.
In dispersion theory, the high-energy behavior of a form factor is tied to the
asymptotic behavior of its phase. For a single-channel form factor without zeros, given by
the Omn\`es function
\begin{equation}
    \Omega(s) = \exp\left\{ \frac{s}{\pi} \int_{4M_\pi^2}^{\infty}
    \frac{\mathrm{d}s'}{s'}\, \frac{\delta(s')}{s'-s} \right\}\,,
\end{equation}
a phase with $\lim_{s\to\infty}\delta(s) = n\pi$ implies
\begin{equation}
    \Omega(s) \simeq s^{-n} \qquad \text{for}\quad s\to\infty\,.
\end{equation}
A phase that approaches $2\pi$ or $3\pi$ would therefore give a falloff
faster than the $1/s$ expected from perturbative QCD.
However, the phase determines the form factor only up to a polynomial. The
general solution reads
\begin{equation}
    F(s) = P_m(s)\,\Omega(s), \qquad P_m(0) = 1\,,
\end{equation}
where $P_m$ is a polynomial of degree $m$, so that $F(s) \simeq s^{m-n}$ asymptotically. The
price for this freedom is that $F$ inherits the $m$ zeros of $P_m$ in the
complex plane, which for the pion VFF would contradict general expectations~\cite{Leutwyler:2002hm}. 
A phase approaching $n\pi$ is therefore compatible with the
expected $1/s$ behavior if the form factor has $m = n-1$ zeros. All our fits
whose phases approach multiples of $\pi$ have the corresponding number of
zeros, and all of these zeros lie outside the region rigorously excluded by the arguments given in Refs.~\cite{Ananthanarayan:2011xt,RuizArriola:2024gwb}.  We further note that the differences between fits that have completely different VFF phase behavior are not necessarily large. In Fig.~\ref{fig:FIT3_argand} one can observe that the difference between the fits with phases rising above $\pi$ and staying at or around $\pi$ are small but enough for some fits to revolve around zero, picking up the additional phase. These zeros in the VFF appear either as pairs in the complex plane, e.g., in the vicinity of the new minimum around $2.4\GeV$ in fits with $n_\res=4$, see Fig.~\ref{fig:FIT3_argand} for the phase behavior in such an example, or for large space-like $s$. These observations should not be interpreted as evidence for zeros in the VFF, but suggest that the interplay of the various inelastic channels in the resonance region is sufficiently intricate that the occurrence of zeros cannot be strictly excluded at present. 

\subsection{Fits with increased $\pi\pi$ weight}\label{ssec:pipi_weight}

\begin{figure*}[t]
	\centering
	\includegraphics[width=0.8\linewidth]{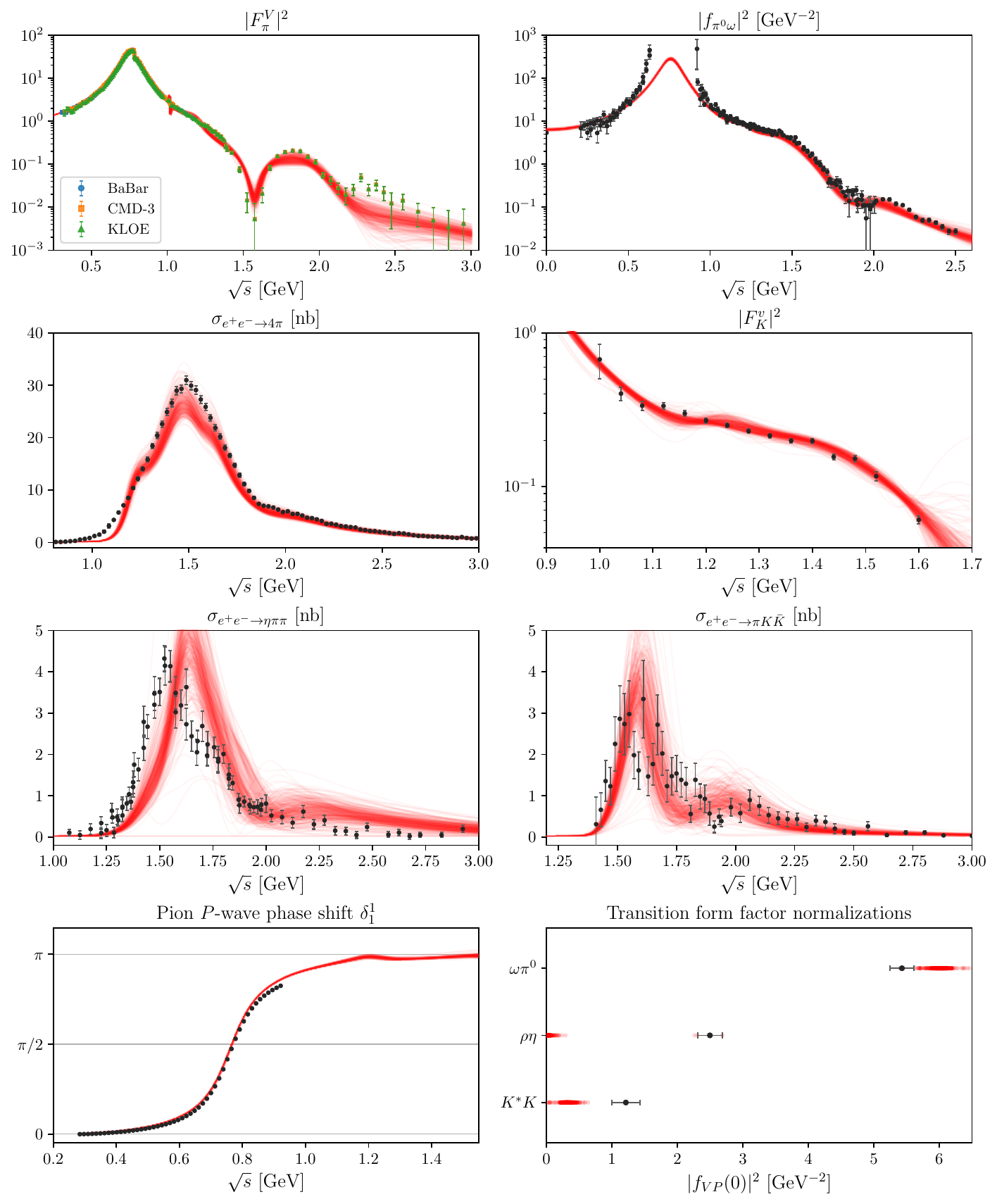}
    \caption{Model performance for Fit~\#4 (corr, $w=9$), in analogy to Fig.~\ref{fig:FIT1_curves}.}
	\label{fig:FIT4_curves}
\end{figure*}

\paragraph{Fit~\#4.}
Fit~\#4 employs unequal weights, while keeping the full covariance matrix. 
The weight of the pion VFF data is increased by a factor of $w=9$ on the level of the $\chi^2$, which amounts to decreasing the errors by a factor of three. This fit allows us to study the compatibility of the different pion VFF data sets with the inelastic data if we demand that the VFF data be described better than within the equal weight treatment of $\pi\pi$ and inelastic channels. The resulting fit ensemble curves are given in Fig.~\ref{fig:FIT4_curves}. Even in these fits with high weight for the $\pipi$ data, we observe a bump-like structure in the pion form factor at energies around $\simeq 1.2\GeV$; this is a consistent feature in all fit ensembles. Using the speed of the matrix element as defined in \ref{app:features}, we can analyze this structure and show that it is driven by the inelasticity due to the effective $4\pi$ channel, $a_1\pi$. For further discussions of this and other features of Fit~\#4, see \ref{app:features}.

Comparing Fit~\#4 to the fit with equal weights, Fit~\#1,
we observe a better description especially of the tail of the pion VFF. At the same time, the other data sets show no obvious deterioration; see Fig.~\ref{fig:violin_plot} for the corresponding $\chi^2$ distributions.
As is to be expected, the $\chi^2$ for the $\pi\pi$ channel improves considerably, but also the overall distribution of the $\chi^2$ contribution of the inelastic data remains roughly compatible with Fit~\#1. This pattern is observed more clearly in Fig.~\ref{fig:below_1GeV_alone}, reflecting the substantial improvement for the pion VFF, balanced by at most a moderate deterioration in the total $\chi^2$.  

In this particular scenario, the hierarchy between BaBar and CMD-3 changes compared to Fit~\#1, and to assess the robustness of conclusions regarding the relative degree of compatibility of the different $\pi\pi$ data sets with the inelastic data it is important to understand what is driving this change.
We will address this point in detail in Sec.~\ref{ssec:movement}, and consider intermediate cases with weights $w=4$, $w=2$, and the effect of correlations in the remainder of this section. 

\paragraph{Fit~\#5.}
Fit~\#5 uses the same weights as Fit~\#4, however, with diagonal covariance matrix. This allows for a direct comparison to the analogous changes between Fit~\#1 and Fit~\#2; see Fig.~\ref{fig:below_1GeV_alone}. The main effect when increasing the weights, the change in hierarchy between BaBar and CMD-3, also occurs in the uncorrelated case, albeit less pronounced given the less distinct separation of ellipses in the uncorrelated fit especially for $w=1$. For higher weights, however, we observe that the impact of correlations on the $\chi^2$ distributions becomes smaller, and the loss in discriminatory power compared to the correlated case is mitigated.

\paragraph{Fits~\#6 and~\#7.}
Fits~\#6 and~\#7 use weights $w=4$ and $w=2$, respectively, to interpolate between Fits~\#1 and~\#4 (all these fits use the full covariance matrix).
Figure~\ref{fig:below_1GeV_alone} includes Fit~\#7 as an example, which shows how the hierarchy gradually changes when increasing the weight of the pion VFF. 

Comparing all fit variants, as summarized by Fig.~\ref{fig:below_1GeV_alone}, we find that the general pattern is reasonably stable, apart from the changes that occur when increasing the weight of the $\pi\pi$ data below $1\GeV$. To elucidate the origin of this behavior, we consider the trajectory of results as a function of $w$ in the following section.

\subsection{Trajectory of results with different weights}
\label{ssec:movement}

\begin{figure}[t]
	\centering
	\includegraphics[width=\linewidth]{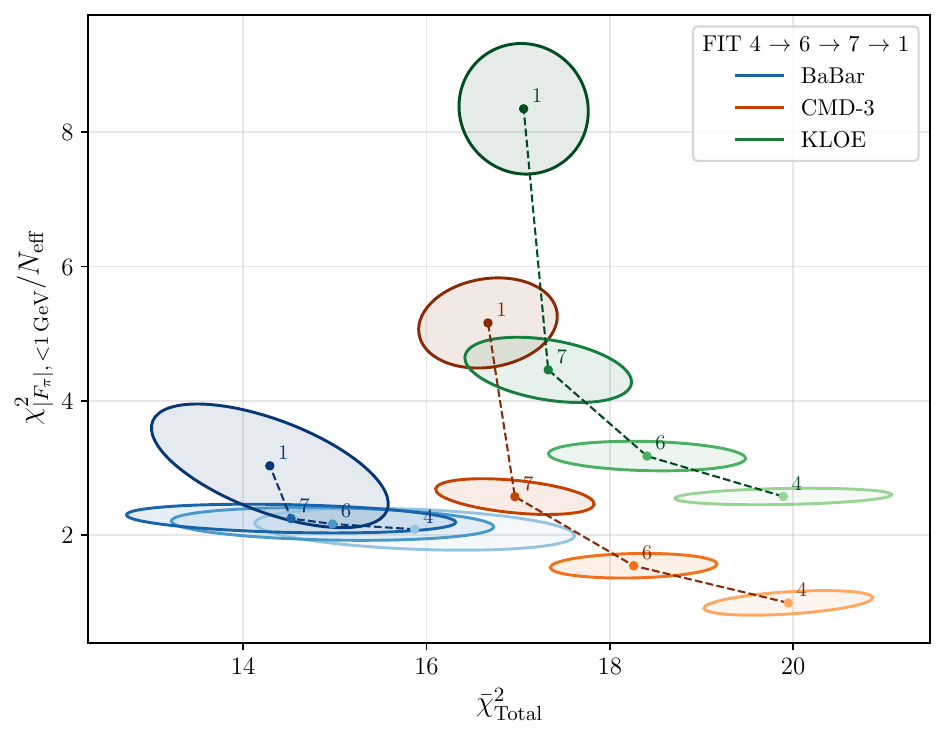}
	\caption{Trajectory of the reduced $\chi^2$ ellipses for $\pi\pi$ below $1\GeV$, using the effective degree of freedom calculated in Table~\ref{tab:fit_neff}, vs.\ total $\chi^2$ for Fit \#4, \#6, \#7, and \#1, corresponding to weights $w=9\to 4\to 2\to 1$.}
	\label{fig:ellipse_movement}
\end{figure}

\paragraph{Observation.}
In Secs.~\ref{ssec:corr_equ} and~\ref{ssec:pipi_weight} we presented results for the behavior of the ensembles for different pion VFF weights ranging from $w=9$ to $w=1$. Before we can draw any conclusion on the compatibility of the three data sets with the inelastic data we have to understand the movement of the results over these weights and whether they are consistent in terms of description of the data. In Fig.~\ref{fig:ellipse_movement} we summarize the trajectory of the two-dimensional $1\sigma$ ellipses for the experiments and the different fit setups. The first observation is that qualitatively all the ensembles describe a similar trajectory. As long as the pion VFF has additional weight applied in the fit, the changes remain small, up to about $w=2$, at which point a sharp increase towards a larger $\chi^2$ value for $\pi\pi$ occurs.  
This behavior is consistent with the observation that the fit is rather sensitive to the introduction of any weight $w>1$.

\begin{figure*}[t]
	\centering
	\includegraphics[width=\linewidth]{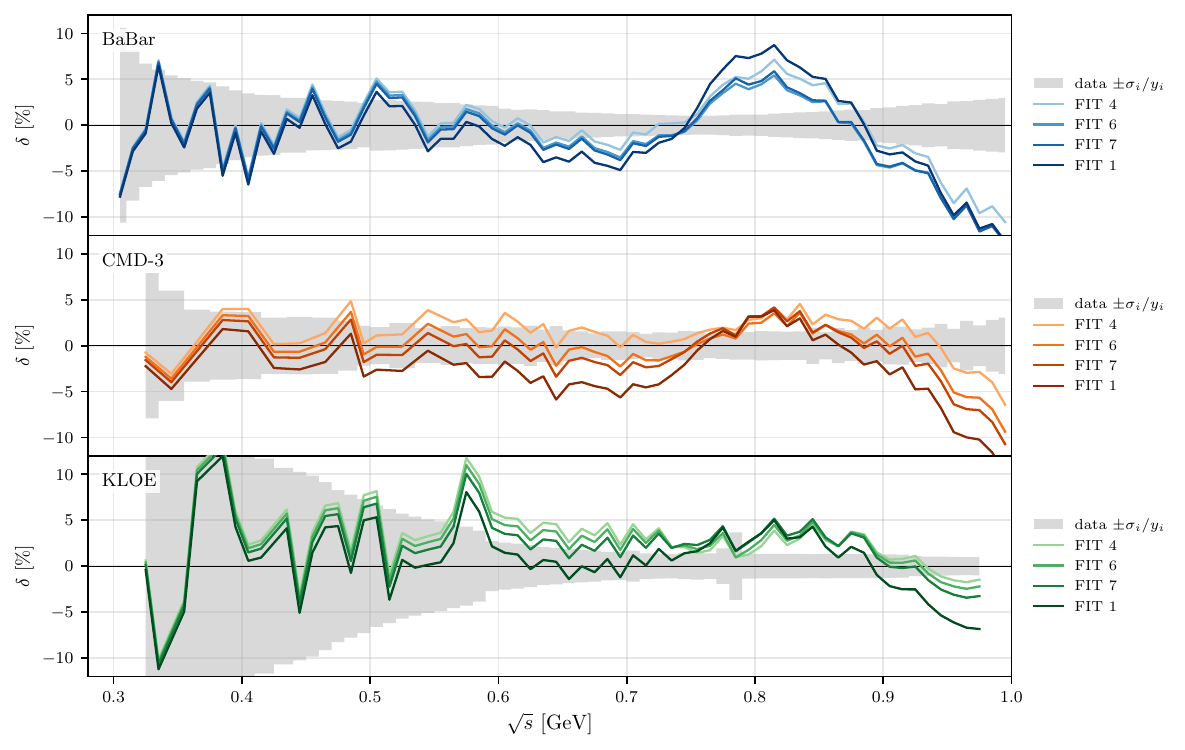}
	\caption{The differently shaded curves are median relative deviations of Fit \#4, \#6, \#7, and \#1 to the corresponding pion VFF data below $1\GeV$. The gray band is the diagonal error band of the given experiment. All curves are binned in $10\MeV$ intervals.}
	\label{fig:deviation_shape}
\end{figure*}

A striking feature of the moving ellipses is the trajectory of BaBar. While the other fits display a clear deterioration in the pion VFF $\chi^2$ in each weight-reduction step, BaBar stays almost consistently at the same value, which is ultimately why the hierarchy with respect to CMD-3 changes. To understand this behavior and test if there is a physical reason for it, we have to consider the description of the data by the respective fits and the correlation matrices of the different experiments in more detail. First, we observe that the mismatch between fit curves and experimental data follows a similar pattern for all experiments and fit ensembles. In Fig.~\ref{fig:deviation_shape} the relative deviation $\delta=(F^j_i-y_i)/y_i$ is shown, with $F^j_i$ the median of Fit~\#$j$ ($j\in \{4, 6,7,1\}$) at the position of the $i$th data point $y_i$. For better visibility the center-of-mass energy $\sqrt{s}$ was binned in intervals of $10\MeV$, where the mean of all points in that bin is taken. The diagonal error band of the data is shown in gray. In every setup the low-energy region is dominated by local deviations, which then develop into a wave-like deviation around the peak of the $\rho(770)$. While for KLOE and especially CMD-3 the shape of that wave changes, until for CMD-3 in Fit~\#4 it almost looks like a constant normalization, BaBar's deviation stays almost the same. To understand this behavior in the context of the trajectory of the ellipses, we need to take a closer look at the covariance matrices of the experiments.

\begin{figure}[t]
	\centering
	\includegraphics[width=\linewidth]{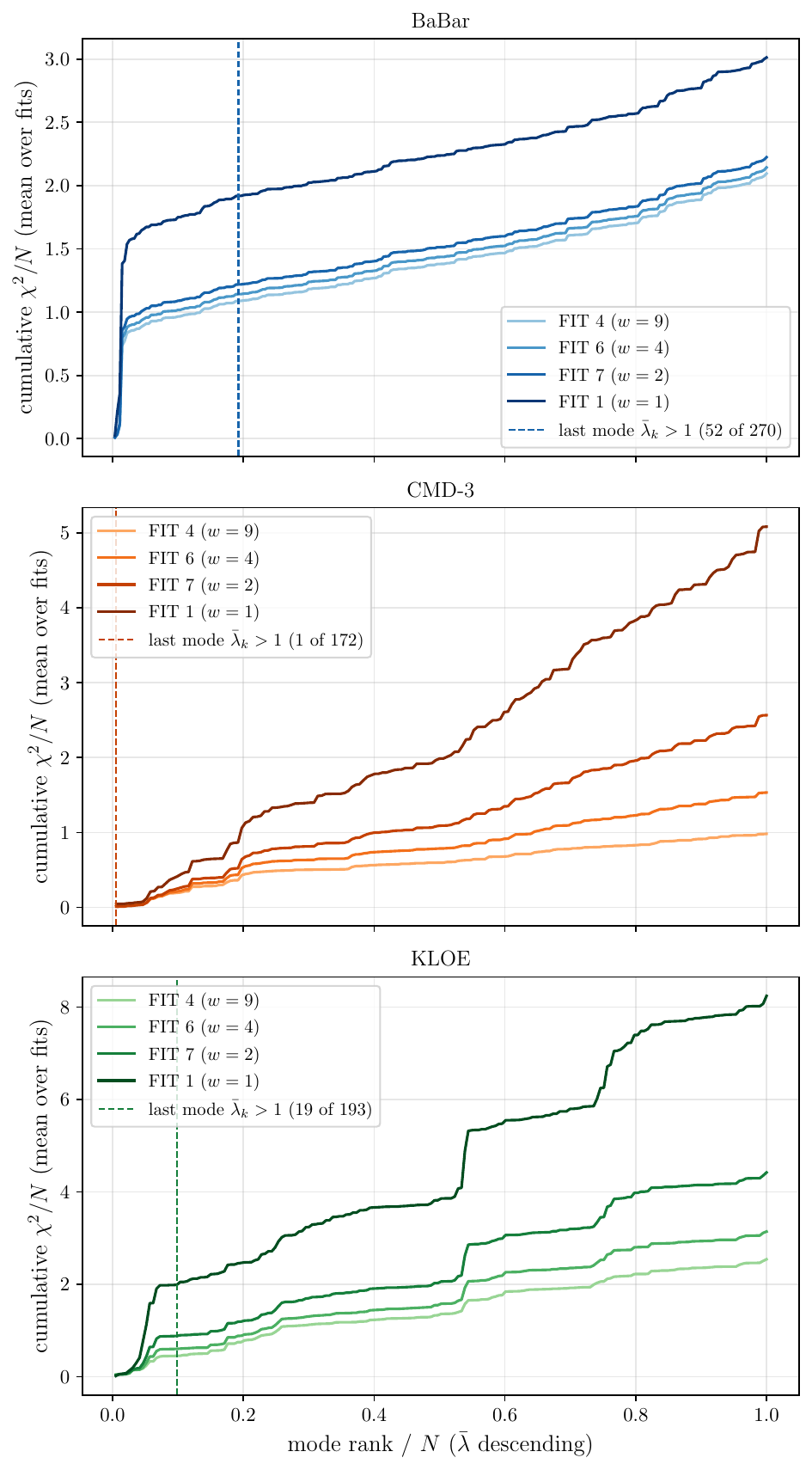}
	\caption{Analysis of cumulative performance $\chi^2/N$ in correlation modes of Fit \#4, \#6, \#7, and \#1 for the three experiments. Vertical dashed lines mark the region of discounted modes with $\bar\lambda_k>1$; see main text for details.}
	\label{fig:corr_modes}
\end{figure}

\paragraph{Modes of the covariance.}
We can decompose the correlation matrices of the three experiments into eigenmodes as described in~\ref{ssec:modes_covariance}, to see which modes are important for which experiment and how they add up. In particular, this decomposition allows us to see which deviations are favored in the correlated case compared to the decorrelated case. In Fig.~\ref{fig:corr_modes} the results of this analysis are shown, using the D'Agostini-bias-corrected full covariance matrices (sum of statistical and systematic covariances).\footnote{We checked that the influence of the correction is marginal and irrelevant for the present discussion.} On the $x$-axis, the mode rank $k$ for the set of eigenvalues $\bar\lambda_k$ of the correlation matrix is shown, sorted in descending order. Larger $\bar \lambda_k$ correspond to less well determined modes. The dashed lines are the respective borders where $\bar\lambda=1$, i.e., where the discount of deviation compared to the uncorrelated case ends, as described in~\ref{ssec:modes_covariance}: modes with $\bar\lambda_k>1$ contribute less to the correlated $\chi^2$ than to the uncorrelated one, vice versa for $\bar\lambda_k<1$. On the $y$-axis the cumulative performance $\chi^2/N$ in correlation modes are shown.

BaBar and CMD-3 differ markedly in the number of discounted modes, i.e.,
eigenmodes of the correlation matrix with $\bar \lambda_k$ above the dashed line
in Fig.~\ref{fig:corr_modes}. For CMD-3 only a single mode is discounted; its
sign-change fraction vanishes, so it corresponds to an overall normalization as discussed in Sec.~\ref{ssec:corr_equ}.
For BaBar more than $50$ modes are discounted, and these are predominantly
smooth. Hence, BaBar can absorb smooth, energy-dependent deviations at little
cost in the $\chi^2$, whereas for CMD-3 any deviation beyond a normalization is
penalized at the level of the statistical uncertainties; see~\ref{ssec:modes_covariance} for details.

We can use Eq.~\eqref{eq:corr_decomp_chi} to calculate the cumulative $\chi^2$ for the different fits; see Fig.~\ref{fig:corr_modes}. We observe three completely different behaviors. Our fits to BaBar have deviations that are to a large extent discounted (compared to the decorrelated case), almost half of the total $\chi^2$ of the pion VFF data below $1\GeV$ comes from the $\simeq 50$ discounted modes. CMD-3's $\chi^2$ rises more slowly, meaning its $\chi^2$ contributions come more or less equally from many different modes. Especially in the case of Fit~\#4 the $\chi^2$ rises linearly in a large region and reaches 1, i.e., the fit is at noise level. KLOE has a smaller discounted region than BaBar, in which it does gain a sizable part of its $\chi^2$ contributions, however, the rest is distributed over the complete mode spectrum.

\paragraph{Conclusion.}
We interpret the trajectory of the ellipses in Fig.~\ref{fig:ellipse_movement} as a model deficiency shared by our description of all three experiments, whose impact on the $\chi^2$ is governed by the eigenmode structure of the respective covariance matrices. For BaBar, the deviation between fit and data is smooth and lies almost entirely in the span of the leading, large-eigenvalue modes, which are associated with its correlated systematic uncertainties and therefore carry little weight in the $\chi^2$. The contribution of the remaining modes is compatible with statistical expectations. 

Changing the weight of the $\pi\pi$ data in the fit thus shifts the curve predominantly along directions that BaBar barely penalizes, so that its $\chi^2$ is nearly insensitive to the weight and the BaBar ellipses remain close to the same minimum, which explains the change in their ordering relative to the other experiments. 
For CMD-3 and KLOE, the same deviation cannot be absorbed in this way. The smallest-eigenvalue modes of CMD-3 are themselves smooth, while KLOE possesses only a few correlated systematic modes, so that any smooth deviation beyond them is penalized at the level of the statistical uncertainties. Consequently, their description of the pion VFF deteriorates markedly in terms of $\chi^2$ as the weight of the $\pi\pi$ data is reduced.
This interpretation can be made explicit: the difference between Fit~\#1 and Fit~\#4 for BaBar is almost entirely contained in the span of the leading $\simeq 50$ eigenmodes of its covariance matrix, as shown in Fig.~\ref{fig:corr_modes}.

\subsection{Decorrelation effects}
\label{sec:correlations}

The decomposition of the covariance matrix as discussed in Sec.~\ref{ssec:movement} also helps explain the movement of the ellipses in the comparison of Fit~\#1 and Fit~\#2 as well as Fit~\#4 and Fit~\#5; see Fig.~\ref{fig:below_1GeV_alone}.

A key conclusion from Fig.~\ref{fig:corr_modes} is that the BaBar correlation matrix involves a significant fraction of modes that permit tolerating 
large deviations in the central values because 
of a suppression with the respective eigenvalues, while the correlations in the case of CMD-3 imply almost no such discounted modes. 
KLOE lies somewhere in between these two extremes.

The consequences are clearly visible in the comparison of  Fit~\#1 and Fit~\#2 in Fig.~\ref{fig:below_1GeV_alone}. Since such a large $\chi^2$ contribution of BaBar originates from the discounted modes ($\simeq 2$ of a total of $\simeq 3$), an overall similar fit coming from a refit with correlation turned off results in a significantly worse $\chi^2$, while for CMD-3 almost no change occurs when the correlations are turned off. 
For the weighted case, however, the effect is less pronounced, as in this case a smaller fraction of 
the BaBar cumulative $\chi^2$ arises from modes that profit from the eigenvalue suppression.

\subsection{Inelastic data and Roy-equation constraint}

In this section we further dissect the compatibility of the different pion
VFF data sets with the inelastic data. To this
end, we focus on Fit~\#4, for which the deviation from all three $\pi\pi$ data
sets is smallest. Introducing weights for the $\pi\pi$ data, one needs to verify to what extent the conclusions depend on these weights, motivating the consideration of the trajectories shown in Fig.~\ref{fig:ellipse_movement}, 
 and to what extent quantitative statements can be justified.

Regarding the first point, the discussion in Sec.~\ref{ssec:movement} shows that the movement
and reordering of the ellipses under a change of weight do not by themselves
carry information on compatibility. Instead, they reflect how the different
covariance structures of the experiments respond to a model deficiency common
to all fits. Accordingly, it is natural 
to consider Fit~\#4 as a representative case for the
discussion of compatibility, given that in this case reasonable agreement with the $\pi\pi$ data is enforced. 

\begin{figure}[t]
	\centering
	\includegraphics[width=\linewidth]{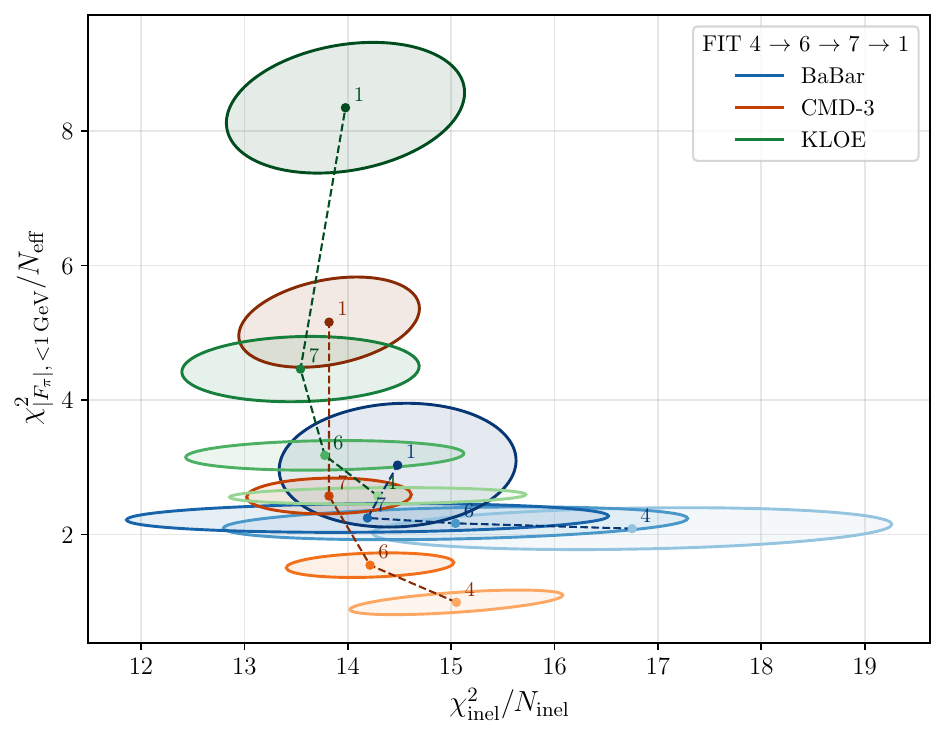}
	\caption{Trajectory of the reduced $\chi^2$ ellipses for the $\pi\pi$ data
	below $1\GeV$, using the effective number of degrees of freedom of Table~\ref{tab:fit_neff},
	vs.\ the inelastic contribution to the $\chi^2$, for Fits~\#4, \#6, \#7,
	and~\#1.}
	\label{fig:ellipse_movement_inelst}
\end{figure}

Regarding the second point, it is instructive to decompose the total $\chi^2$ into the
contributions of the pion VFF below and above $1\GeV$, the
$P$-wave phase shift $\delta_1^1$, and the inelastic data. The central values
of these contributions are listed in Table~\ref{tab:split} for all correlated
fits and experiments. For Fit~\#4, the description of the inelastic data
differs by only $(5$--$15)\%$ among the three experiments, with the lowest
$\chi^2_\text{inel}$ obtained for KLOE, followed by CMD-3 and BaBar.
Figure~\ref{fig:ellipse_movement_inelst} shows the movement of the ellipses with
$\chi^2_\text{tot}$ replaced by $\chi^2_\text{inel}$.

\begin{table*}[t]
\centering\small
\begin{tabular}{llrrrrrr}
\toprule
set & FIT ($w$) & $\chi^2_{\pi\pi<1}$ & $\chi^2_{\pi\pi>1}$ & $\chi^2_{\pi\pi}$ & $\chi^2_{\delta_1^1}$ & $\chi^2_\text{inel}$ & $\chi^2_\text{tot}$ \\
\midrule
BaBar & 4 $(9)$ &  570 &  340 &  870 & 4080 & 6920 & 11870 \\
      & 6 $(4)$ &  580 &  470 & 1010 & 3950 & 6350 & 11310 \\
      & 7 $(2)$ &  600 &  550 & 1120 & 3860 & 5990 & 10970 \\
      & 1 $(1)$ &  820 &  820 & 1600 & 3080 & 6110 & 10790 \\
\midrule
CMD-3 & 4 $(9)$ &  170 &  420 &  630 & 6470 & 6350 & 13440 \\
      & 6 $(4)$ &  260 &  560 &  890 & 5420 & 6000 & 12310 \\
      & 7 $(2)$ &  440 &  720 & 1280 & 4330 & 5830 & 11430 \\
      & 1 $(1)$ &  880 & 1290 & 2360 & 3050 & 5830 & 11240 \\
\midrule
KLOE  & 4 $(9)$ &  490 &  330 &  820 & 6640 & 6030 & 13490 \\
      & 6 $(4)$ &  610 &  400 & 1010 & 5660 & 5810 & 12480 \\
      & 7 $(2)$ &  850 &  490 & 1340 & 4690 & 5720 & 11750 \\
      & 1 $(1)$ & 1590 &  800 & 2390 & 3280 & 5900 & 11570 \\
\bottomrule
\end{tabular}
\caption{Total $\chi^2$ split into its different components for the ensembles with different weights on the pion VFF data ($w$) and with full covariance matrix, shown for fits to all three experiments. $\chi^2_{\pi\pi}$ is calculated using the whole $\pi\pi$ range up to $3\GeV$. Because of cross-correlation of the windows $<1\GeV$ and $>1\GeV$, both windows do not necessarily add up to $\chi^2_{\pipi}$.}
\label{tab:split}
\end{table*}

Increasing the weight of the pion VFF improves its description
at the cost of a moderate increase in $\chi^2_\text{inel}$ and a
considerably larger increase in $\chi^2_{\delta_1^1}$. While the inelastic data
are described almost equally well for all three experiments within the spread
of the fit ensembles, the differences in the total $\chi^2$ of Fit~\#4 are
dominated by the phase-shift contribution. The largest relative deviations,
and hence the dominant contributions to $\chi^2_{\delta_1^1}$, arise within the
first $\simeq 200\MeV$ above threshold. This is where we expect our formalism to have deficiencies, since the phase shift to which we fit is obtained from a Roy-equation
analysis~\cite{Roy:1971tc,Ananthanarayan:2000ht,Caprini:2011ky,Colangelo:2018mtw,Stoffer:2023gba} and therefore incorporates the LHC contributions
imposed by crossing symmetry, whereas our $\Tcal$-matrix contains no LHC
structure at present. Near threshold, where the phase shift is small and its
LHC contributions are most important, this deficiency
cannot be compensated by the fit parameters. We therefore attribute the
dominant part of $\chi^2_{\delta_1^1}$ to the formalism rather than to the
pion VFF data, and do not consider it informative on their compatibility.

Taken together, Fig.~\ref{fig:ellipse_movement_inelst} suggests that the inelastic data are described at a comparable level for
all three experiments, while below $1\GeV$ only the CMD-3 data are reproduced
at the level of their quoted uncertainties. The deviations from BaBar and KLOE exceed them, for BaBar confined to the directions associated with its
correlated systematic uncertainties. From this perspective,
one would conclude that the CMD-3 data are best compatible with the inelastic
data considered in this work. A more detailed analysis in the context of the implications for the anomalous magnetic moment of the muon is provided in Ref.~\cite{Chanturia:2026short}.

\section{Summary and outlook}
\label{sec:summary}

In this work, we developed a coupled-channel representation of the pion vector form factor that allows for a simultaneous description of the isovector $e^+e^-$ cross sections of the most relevant hadronic channels in the energy region up to $\sqrt{s}=2\GeV$, while respecting constraints from analyticity and unitarity. Apart from the $\pi\pi$ channel, this formalism includes the inelastic contributions from $4\pi$, $K\bar K$, $\eta\pi\pi$, and $\pi K\bar K$, where $4\pi$ is further separated into a resonant $\pi\omega$ contribution and a non-resonant remainder approximated by $a_1\pi$. Since the latter is described by two independent amplitudes, this leads to a seven-channel system, with interrelations among the various channels imposed by unitarity.    

The coupled-channel $\Tcal$-matrix and form factors are constructed based on the two-potential formalism, which ensures that analyticity and coupled-channel unitarity are fulfilled. The required dispersive calculation of  self energies, combined with spectral functions for broad resonances, renders the calculation numerically costly, especially for the basis of large-scale fits to the available data base---which we perform as the main application of our framework.   

To navigate the large parameter space required in the $\chi^2$ minimization, we developed a fitting strategy that allows us to reliably map the set of relevant local minima. In particular, we find that to best characterize the performance of the model, the configuration for a single best fit is insufficient, but that the spread over ensembles of minima that fulfill basic requirements, including a $\chi^2$ cut and the absence of unphysical spikes, represents a better measure of the effective systematic uncertainty. We conclude that the model in the present form does not yet permit a perfect simultaneous description of all channels, which we trace back to a simplifying assumption in the construction of the $\Tcal$-matrix that prohibits left-hand singularities. Their consideration would require the solution of a coupled-channel Muskhelishvili--Omn\`es problem, which we postpone to future work.  
At the present level of accuracy, it is important to trace the origin of the deficiencies in the data description, which we address by considering fit ensembles corresponding to a number of different fitting conditions, including 
weight factors $w$ for the $\pi\pi$ channel, decorrelation effects, and additional bare resonances in the two-potential formalism.

The ultimate goal of the approach is to assess whether compatibility with the inelastic data can help shed light on the discrepancies among the BaBar, CMD-3, and KLOE data sets for $e^+e^-\to\pi^+\pi^-$, given that dispersive analyses of each data set separately indicate that the differences can be absorbed by a conformal polynomial that describes inelastic effects. From this perspective, especially the comparison of fit variants with increased $w$ proves revealing, since the trajectory of the $\chi^2$ distributions, such as Fig.~\ref{fig:ellipse_movement_inelst}, provides information about whether a given hierarchy among the $\pi\pi$ data sets is robust. We find that the different data sets follow rather different trajectories, largely a consequence of the structure of their covariance matrices, with an overall picture that favors the CMD-3 data set. A more detailed analysis of the implications for the hadronic-vacuum-polarization contribution to $a_\mu$ is provided in Ref.~\cite{Chanturia:2026short}.      

There are multiple natural continuations of the current work. First, we consider the admission of left-hand singularities into the $\Tcal$-matrix, leading to a coupled-channel Muskhelishvili--Omn\`es problem, the most promising avenue towards an improved simultaneous description of the entire data base, to decrease the sensitivity of the conclusions to weight factors that impose better agreement for a given channel. 
An additional refinement could concern the description of the $4\pi$ channel, by
a more careful analysis of the interference patterns of the different charge states in the final state instead of using the current phenomenological factors to account for these at different energies.
Further applications, besides the implications for $a_\mu$, concern spectroscopy  in the $\rho'$--$\rho''$ region, which requires
a careful analytic continuation of the channels with unstable particles into the complex plane, but  should lead to improved determinations of the complex pole positions for $\rho'$ and $\rho''$. Finally, the amplitudes and form factors obtained from the global fit open the avenue towards a number of applications in the construction of hadronic matrix elements beyond $\pi\pi$ intermediate states, whenever information on inelastic channels in the isovector system constitutes the limiting factor.

\begin{acknowledgements}
We thank Hannah Sch\"afer for comments on the manuscript.
The authors gratefully acknowledge access to the Marvin cluster of the University of Bonn, as well as computing time on the supercomputer JURECA~\cite{JURECA} at Forschungszentrum J\"ulich under Grant No.~cjikp03, provided by Andreas Nogga.
This work is supported in part 
 by the MKW NRW under the funding code NW21-024-A,
 by the Konrad-Adenauer-Stiftung e.V.\ with funds from the BMBF,
 by the Volkswagenstiftung (Grant No.~93562), 
 by the cluster of excellence ``Color meets Flavor'' under Germany's Excellence Strategy -- EXC 3107 -- Project-ID 533766364,
 and by the Swiss National Science Foundation (Project No.\ TMCG-2\_213690).
We acknowledge the use of Claude (Anthropic) to help write the code for some of the figures and for minor work on our analysis code. All AI-assisted code and the resulting figures were checked by the authors.
\end{acknowledgements}

\appendix

	\section{Interactions}
	\label{app:interactions}
	
	This appendix collects the explicit hadronic and electromagnetic interaction vertices for the processes relevant to the six channels of Sec.~\ref{sec:channels}. The primary purpose is to make the isospin structure of each coupling transparent. In particular, the $\gamma VP$ vertices derived below fix the normalizations of the transition form factors at zero momentum transfer, which serve as inputs to the radiative decay width constraints of Sec.~\ref{sec:radiative-decay-widths}.
	
	We adopt the standard octet field matrices~\cite{Klingl:1996by}. The {Goldstone bosons} are assembled into
	\begin{equation}
		\Phi = \begin{pmatrix}
			\pi^0 + \frac{1}{\sqrt{3}}\eta
			& \sqrt{2}\pi^+
			& \sqrt{2}K^+
			\\ \sqrt{2}\pi^-
			& -\pi^0 + \frac{1}{\sqrt{3}}\eta
			& \sqrt{2}K^0
			\\ \sqrt{2}K^-
			& \sqrt{2}\bar{K}^0
			& \frac{-2}{\sqrt{3}}\eta
		\end{pmatrix}\,,
	\end{equation}
	and the {vector} mesons into
	\begin{equation}
		V_\mu = \begin{pmatrix}
			\rho + \omega
			& \sqrt{2}\rho^+
			& \sqrt{2}K^{*+}
			\\ \sqrt{2}\rho^-
			& -\rho + \omega
			& \sqrt{2}K^{*0}
			\\ \sqrt{2}K^{*-}
			& \sqrt{2}\bar{K}^{*0}
			& \sqrt{2}\phi
		\end{pmatrix}_\mu \, .
	\end{equation}
	The $\sqrt{2}$ prefactors on the off-diagonal entries ensure canonical normalization of the kinetic terms for the charged states.
	
	\paragraph{Vector--pseudoscalar--pseudoscalar vertices.}
	The {VPP} Lagrangian in the octet basis reads~\cite{Klingl:1996by}
	\begin{equation}
		\Lcal_{VPP} = i \frac{g_{VPP}}{4} \tr\big(V_\mu \left[\partial^\mu\Phi, \Phi\right]\big)\,.
	\end{equation}
	Expanding the trace and commutator in component fields yields the coupling constants for each channel. For the $\pipi$ channel (Channel~1) one obtains, with $g_{\rho\pipi} \equiv g_{VPP}/2$, 
	\begin{align}
		\Lcal_{\rho^0\pipi} &= i g_{\rho\pipi} \, \rho^{0}_{\mu} \left(
		\pi^-\partial^\mu\pi^+ -
		\pi^+\partial^\mu\pi^-
		\right)\,, \nonumber \\
		\Lcal_{\rho^+\pipi} &= i g_{\rho\pipi} \, \rho^{+}_{\mu} \left(
		\pi^0\partial^\mu\pi^- -
		\pi^-\partial^\mu\pi^0
		\right)\,, \nonumber \\
		\Lcal_{\rho^-\pipi} &= i g_{\rho\pipi} \, \rho^{-}_{\mu} \left(
		\pi^+\partial^\mu\pi^0 -
		\pi^0\partial^\mu\pi^+
		\right)\,.
	\end{align}
	For the $\KKbar$ channel (Channel~4), the $SU(3)$ Clebsch--Gordan structure introduces a relative factor of $1/2$ in the neutral $\rho^0$ vertex compared to the $\pipi$ case, with $g_{\rho\KKbar} \equiv g_{VPP}/2$,
	\begin{align}
		\Lcal_{\rho^0\KKbar} &= i \frac{g_{\rho\KKbar}}{2} \, \rho^{0}_{\mu} \big(
		K^- \partial^\mu K^+ -
		K^+ \partial^\mu K^- \nonumber \\ 
		&\qquad\qquad\qquad +
		K^0 \partial^\mu \bar{K}^0 -
		\bar{K}^0 \partial^\mu K^0
		\big)\,, \nonumber \\
		\Lcal_{\rho^+\KKbar} &= i \frac{g_{\rho\KKbar}}{\sqrt{2}} \, \rho^{+}_{\mu} \left(
		K^- \partial_\mu K^0 -
		K^0 \partial_\mu K^-
		\right)\,, \nonumber \\
		\Lcal_{\rho^-\KKbar} &= i \frac{g_{\rho\KKbar}}{\sqrt{2}} \, \rho^{-}_{\mu} \left(
		K^+ \partial_\mu \bar{K}^0 -
		\bar{K}^0 \partial_\mu K^+
		\right)\,.
	\end{align}
	The $\piK$ channel, which enters the semistable $\pi KK$ channel (Channel~6) through the $K^*(892)$ substructure, introduces all four $K^*$ charge states,
	\begin{align}
		\Lcal_{K^{*0}\piK} &= i \frac{g_{K^*\piK}}{2\sqrt{2}} \, K^{*0}_{\mu} \big(
		2\left(
		\pi^+ \partial^\mu K^- -
		K^- \partial^\mu \pi^+
		\right) \nonumber \\ 
		&\qquad\qquad -
		\sqrt{2}\left(
		\pi^0 \partial^\mu \bar{K}^0 -
		\bar{K}^0 \partial^\mu \pi^0
		\right)
		\big)\,, \nonumber \\
		\Lcal_{\bar{K}^{*0}\piK} &= i \frac{g_{K^*\piK}}{2\sqrt{2}} \, \bar{K}^{*0}_{\mu} \big(
		2\left(
		K^+ \partial^\mu \pi^- -
		\pi^- \partial^\mu K^+
		\right) \nonumber \\ 
		&\qquad\qquad -
		\sqrt{2}\left(
		K^0 \partial^\mu \pi^0 -
		\pi^0 \partial^\mu K^0
		\right)
		\big)\,, \nonumber \\
		\Lcal_{K^{*+}\piK} &= i \frac{g_{K^*\piK}}{2\sqrt{2}} \, K^{*+}_{\mu} \big(
		2\left(
		\pi^- \partial^\mu \bar{K}^0 -
		\bar{K}^0 \partial^\mu \pi^-
		\right) \nonumber \\ 
		&\qquad\qquad -
		\sqrt{2}\left(
		K^- \partial^\mu \pi^0 -
		\pi^0 \partial^\mu K^-
		\right)
		\big)\,, \nonumber \\
		\Lcal_{K^{*-}\piK} &= i \frac{g_{K^*\piK}}{2\sqrt{2}} \, K^{*-}_{\mu} \big(
		2\left(
		K^0 \partial^\mu \pi^+ -
		\pi^+ \partial^\mu K^0
		\right) \nonumber \\ 
		&\qquad\qquad -
		\sqrt{2}\left(
		\pi^0 \partial^\mu K^+ -
		K^+ \partial^\mu \pi^0
		\right)
		\big)\,.
	\end{align}
	
	\paragraph{Vector--vector--pseudoscalar vertices.}
	The {VVP} processes relevant for Channels 2, 5, and 6 involve a parity change at the vertex and therefore require the {Levi-Civita symbol}. The corresponding Lagrangian reads
	\begin{equation}
		\Lcal_{VVP} = \frac{g_{VVP}}{4} \epsilon^{\mu\nu\alpha\beta} \tr\big((\partial_\mu V_\nu)V_\alpha(\partial_\beta\Phi)\big) \, ,
	\end{equation}
	where, by convention, $g_{VVP}$ carries the units of an inverse mass. The $\piomega$ channel (Channel~2) is described by a single vertex,
	\begin{align}
		\Lcal_{\rho^0\omega\pi^0} &= \frac{g_{\rho\omega\pi}}{2} \epsilon^{\mu\nu\alpha\beta}
		(\partial_\mu \rho^0_\nu) \omega_\alpha (\partial_\beta\pi^0) \, .
	\end{align}
	For the $\pi KK$ channel (Channel~6), the $\rho \to K^*K$ transition involves three charge combinations,
	\begin{align}
		\Lcal_{\rho^0\KstarK} &= \frac{g_{\rho\KstarK}}{2} \epsilon^{\mu\nu\alpha\beta}
		(\partial_\mu \rho^0_\nu) \big(
		K^{*-}_\alpha (\partial_\beta K^+) \nonumber \\
		&\qquad\qquad\qquad\qquad\qquad -
		\bar{K}^{*0}_\alpha (\partial_\beta K^0)
		\big)\,, \nonumber \\
		\Lcal_{\rho^+\KstarK} &= \frac{g_{\rho\KstarK}}{\sqrt{2}} \epsilon^{\mu\nu\alpha\beta}
		(\partial_\mu \rho^+_\nu)
		K^{*-}_\alpha (\partial_\beta K^0)\,, \nonumber \\
		\Lcal_{\rho^-\KstarK} &= \frac{g_{\rho\KstarK}}{\sqrt{2}} \epsilon^{\mu\nu\alpha\beta}
		(\partial_\mu \rho^-_\nu)
		\bar{K}^{*0}_\alpha (\partial_\beta K^+)\,.
	\end{align}
	Finally, for the $\pipieta$ channel (Channel~5), the $\rho\eta$ substructure yields
	\begin{align}
		\Lcal_{\rho^0\rho\eta} &= \frac{g_{\rho\rho\eta}}{2\sqrt{3}} \epsilon^{\mu\nu\alpha\beta}
		(\partial_\mu \rho^0_\nu) \rho^0_\alpha (\partial_\beta\eta)\,, \nonumber \\
		\Lcal_{\rho^+\rho\eta} &= \frac{g_{\rho\rho\eta}}{2\sqrt{3}} \epsilon^{\mu\nu\alpha\beta}
		(\partial_\mu \rho^+_\nu) \rho^-_\alpha (\partial_\beta\eta)\,, \nonumber \\
		\Lcal_{\rho^-\rho\eta} &= \frac{g_{\rho\rho\eta}}{2\sqrt{3}} \epsilon^{\mu\nu\alpha\beta}
		(\partial_\mu \rho^-_\nu) \rho^+_\alpha (\partial_\beta\eta)\,.
	\end{align}

	\begin{figure*}[t]
		\centering
		\includegraphics[width=0.9\linewidth]{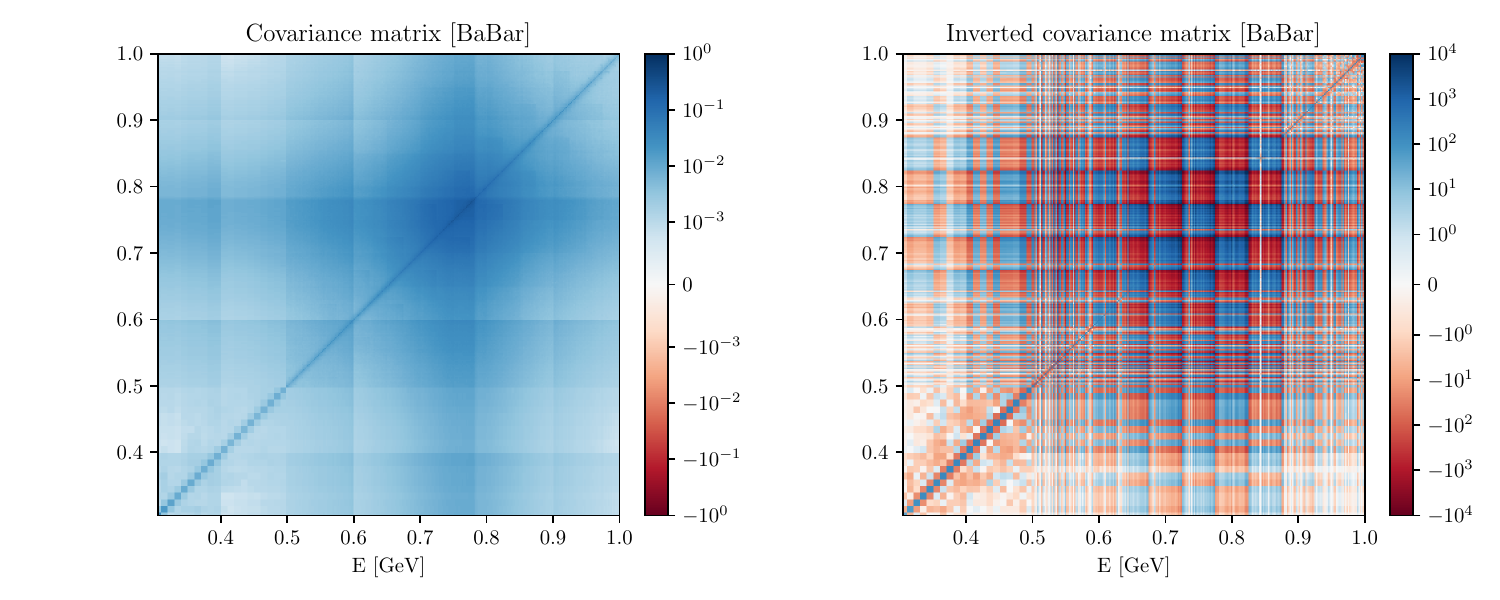}
		\caption{Total covariance matrix and its inverse, plotted below $1\GeV$, for the pion {VFF} data from BaBar~\citePIPIfromBABAR{}.}
		\label{fig:data-F1-BaBar-cov-inverted}
	\end{figure*}

	\paragraph{Electromagnetic vertices and radiative decay widths.}
	The coupling of the vector mesons to the photon is described by~\cite{Klingl:1996by, Dax:2020dzg}
	\begin{equation}
		\Lcal_{\gamma VP} = \frac{e \, d_{V}}{4} \epsilon^{\mu\nu\alpha\beta} F_{\mu\nu} \tr\big(\{Q,V_\alpha\}(\partial_\beta\Phi)\big)\,,
	\end{equation}
	where $F_{\mu\nu} = \partial_{\mu}A_{\nu}-\partial_\nu A_\mu$ is the field-strength tensor of the electromagnetic field $A_\mu$ and $Q = \mathrm{diag}(2/3, -1/3, -1/3)$ is the quark charge matrix. The anticommutator $\{Q, V_\alpha\}$ projects onto the electromagnetic coupling structure. Expanding the trace yields the relevant component vertices,
	\begin{align}
		\Lcal_{\gamma\omega\pi^0} &= ed_{\omega} \tilde F^{\mu\nu} \omega_\mu (\partial_\nu\pi^0) \, ,  \\
		\Lcal_{\gamma\rho\eta} &= \frac{ed_{\rho}^{\eta}}{\sqrt{3}} \tilde
		F^{\mu\nu} \rho_\mu (\partial_\nu\eta) \, , \nonumber \\
		\Lcal_{\gamma K^{*} K}^{\mathrm{c}} &= \frac{ed_{K^{*}}^{\mathrm{c}}}{3}  \tilde F^{\mu\nu} \left(
		K^{*+}_\mu (\partial_\nu K^-) +
		K^{*-}_\mu (\partial_\nu K^+)
		\right)\,, \nonumber \\
		\Lcal_{\gamma K^{*} K}^{\mathrm{n}} &= -\frac{2e d_{K^{*}}^{\mathrm{n}}}{3} \tilde F^{\mu\nu} \left(
		K^{*0}_\mu (\partial_\nu \bar{K}^0) +
		\bar{K}^{*0}_\mu (\partial_\nu K^0)
		\right)\,,\notag
	\end{align}
	where $d_\omega$, $d_\rho^\eta$, $d_{K^*}^{\mathrm{c}}$, $d_{K^*}^{\mathrm{n}}$ are effective coupling constants  for the charged (c) and neutral (n) $K^*$ channels, respectively, and $\tilde F^{\mu\nu}=\epsilon^{\mu\nu\alpha\beta}F_{\alpha\beta}/2$. The normalizations of the corresponding form factors at $s = 0$ are fixed by these couplings. Together with the general formula of Sec.~\ref{sec:radiative-decay-widths}, they determine the radiative decay widths,
	\begin{align}
		\Gamma_{\omega \rightarrow \pi^0\gamma}
		&= \frac{\alpha}{24} d_{\omega}^2 \widthfactor{\omega}{\pi^0}\,, \nonumber \\
		\Gamma_{\rho \rightarrow \eta\gamma}
		&= \frac{\alpha}{24} \left(\frac{d_{\rho}^{\eta}}{\sqrt{3}}\right)^2 \widthfactor{\rho}{\eta}\,, \nonumber \\
		\Gamma_{K^{*\pm} \rightarrow K^{\pm}\gamma}
		&= \frac{\alpha}{24} \left(\frac{d_{K^{*}}^{\mathrm{c}}}{3}\right)^2 \widthfactor{K^{*}}{K}\,, \nonumber \\
		\Gamma_{K^{*0} \rightarrow K^{0}\gamma}
		&= \frac{\alpha}{24} \left(\frac{2 d_{K^{*}}^{\mathrm{n}}}{3}\right)^2 \widthfactor{K^{*}}{K}\,.
	\end{align}

	\paragraph{Isovector projection for $\KstarK$.}
	The $\piomega$ and $\etarho$ channels couple exclusively to the isovector photon by construction. The $\KstarK$ channel, however, receives contributions from both the charged and neutral $K^*$ transitions, which carry a mixture of $I=0$ and $I=1$ components. Since the formalism of Sec.~\ref{sec:channels} is restricted to the isovector sector, one must project onto $I=1$. This projection, and its role as an input to coupled-channel analyses, is discussed in Refs.~\cite{Kubis:2015sga, Dax:2020dzg}. The isovector combination of the $\gamma K^*K$ coupling constants is
	\begin{equation}
		d_{K^{*}}^{(1/2)} = \frac{d_{K^{*}}^{\mathrm{c}}}{3} + \frac{2d_{K^{*}}^{\mathrm{n}}}{3} \, ,
	\end{equation}
	which gives the purely isovector vertex
	\begin{align}
		\Lcal_{\gamma K^{*} K}^{(1/2)} &= \frac{ed_{K^{*}}^{(1/2)}}{2} \tilde F^{\mu\nu} \big(
		K^{*+}_\mu (\partial_\nu K^-) \\
		&+
		K^{*-}_\mu (\partial_\nu K^+) -
		K^{*0}_\mu (\partial_\nu \bar{K}^0) -
		\bar{K}^{*0}_\mu (\partial_\nu K^0)
		\big)\,.\notag
	\end{align}
	The normalization of the $\KstarK$ form factor at zero momentum transfer is therefore
	\begin{equation}
		|F_{\KstarK}(0)| = \frac{d_{K^{*}}^{(1/2)}}{2} \, ,
	\end{equation}
	which enters the radiative decay width constraint $\Gamma_{K^{*\pm} \to K^\pm\gamma}$ via Sec.~\ref{sec:radiative-decay-widths}.
	
	\begin{figure*}[t]
		\centering
		\includegraphics[width=0.9\linewidth]{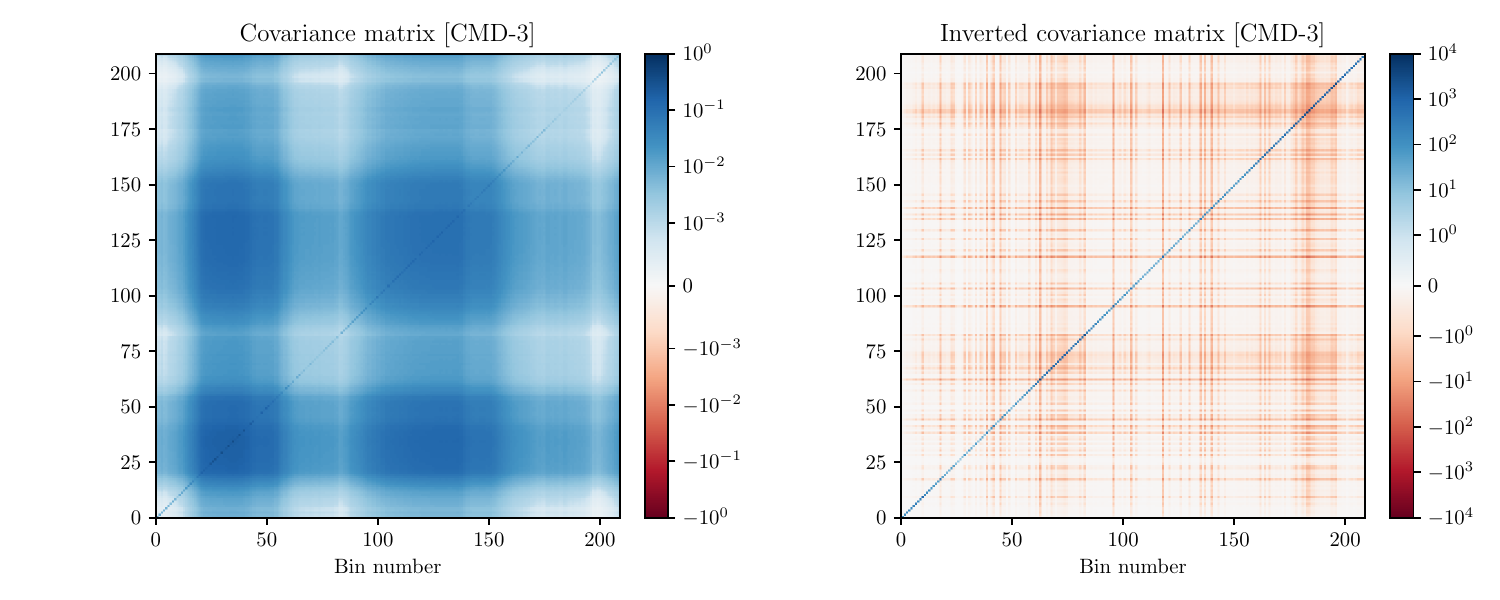}
		\caption{Total covariance matrix and its inverse, plotted below $1\GeV$, for the pion {VFF} data from CMD-3~\citePIPIfromCMD{}.}
		\label{fig:data-F1-CMD3-cov-inverted}
	\end{figure*}
    
	\section{Data for the pion vector form factor}
	\label{sec:data}

	\subsection{Vacuum polarization and final-state radiation}
	\label{sec:vac-pol-FSR}
	
	$e^+e^-$ experiments typically define the pion VFF using the dressed cross section, i.e., including the VP  correction,
	\begin{align}
		\sigma_{e^+e^- \to \pi^+ \pi^-}(s)
		&= \frac{\pi \alpha^2}{3s}
	\big[\sigma_\pi(s)\big]^{3} |\hat{F}_\pi^V(s)|^2
		\, .
	\end{align}
	In contrast, the pion VFF relevant for the application to the anomalous magnetic moment of the muon follows Eq.~\eqref{eq:pipi-cross-section} and thus satisfies
	\begin{align}
		|F_\pi^V(s)|^2
		&= \left|\frac{\alpha}{\alpha(s)} \right|^2|\hat{F}_\pi^V(s)|^2 \nonumber \\
		&\equiv 
		|1 - \VP(s)|^2
		|\hat{F}_\pi^V(s)|^2 \, ,
	\end{align}
	where $\VP(s)$ denotes the full Standard-Model VP function.
	Bare cross-section data, on the other hand, are often provided including {final-state radiation (FSR)}, where the conversion proceeds via
	\begin{equation}
		\sigma_{e^+e^- \to \pi^+ \pi^-(\gamma)}^{(0)}(s)
		= \left[ 1 + \frac{\alpha}{\pi}\eta(s) \right] \sigma_{e^+e^- \to \pi^+ \pi^-}^{(0)}(s) \, ,
	\end{equation}
where~\cite{Hoefer:2001mx,Gluza:2002ui,Czyz:2004rj,Bystritskiy:2005ib}
	\begin{align}\label{eq:eta-fsr}
		\eta(s) &= \frac{3(1+\sigma_\pi^2(s))}{2\sigma_\pi^2(s)} - 4\log\sigma_\pi(s) \nonumber \\
		&\quad + 6\log\frac{1+\sigma_\pi(s)}{2}
		+ \frac{1+\sigma_\pi^2(s)}{\sigma_\pi(s)} F(\sigma_\pi(s)) \nonumber \\
		&\quad - \frac{(1-\sigma_\pi(s))\big(3+3\sigma_\pi(s)-7\sigma_\pi^2(s)+5\sigma_\pi^3(s)\big)}{4\sigma_\pi^3(s)} \nonumber \\
		&\quad \times \log\frac{1+\sigma_\pi(s)}{1-\sigma_\pi(s)} \, .
	\end{align}
	Here $\sigma_\pi(s) = \sqrt{1-4\Mpi^2/s}$ is the pion velocity and
	\begin{align}
		F(x) &= -4\operatorname{Li}_2(x)+4\operatorname{Li}_2(-x)+2\log (x)\log\left(\frac{1+x}{1-x}\right) \nonumber \\
		&\quad + 3\operatorname{Li}_2\!\left(\frac{1+x}{2}\right) - 3\operatorname{Li}_2\!\left(\frac{1-x}{2}\right) + \frac{\pi^2}{2} \, , \nonumber \\
		\operatorname{Li}_2(x) &= -\int_0^x \!\diff t\,\frac{\log(1-t)}{t} \, .
	\end{align}
Whenever possible, we use the bare cross-section data, removing FSR to obtain the pion VFF. In the case of CMD-3, we use the high-resolution $\VP(s)$ data from Ref.~\cite{Ignatov:VP}.

	\subsection{The pion vector form factor from BaBar}

	The {BaBar} experiment \citePIPIfromBABAR{} measures the $e^+e^- \to \pipi$ cross section via the {initial-state-radiation (ISR)} method, providing the bare cross section $\sigma^{(0)}$ over a wide energy range, up to $3\GeV$. We convert to $|\FpiV(s)|^2$ using the {FSR}-correcting prefactor, as described in~\ref{sec:vac-pol-FSR}.

    \begin{figure*}[t]
		\centering
		\includegraphics[width=0.9\linewidth]{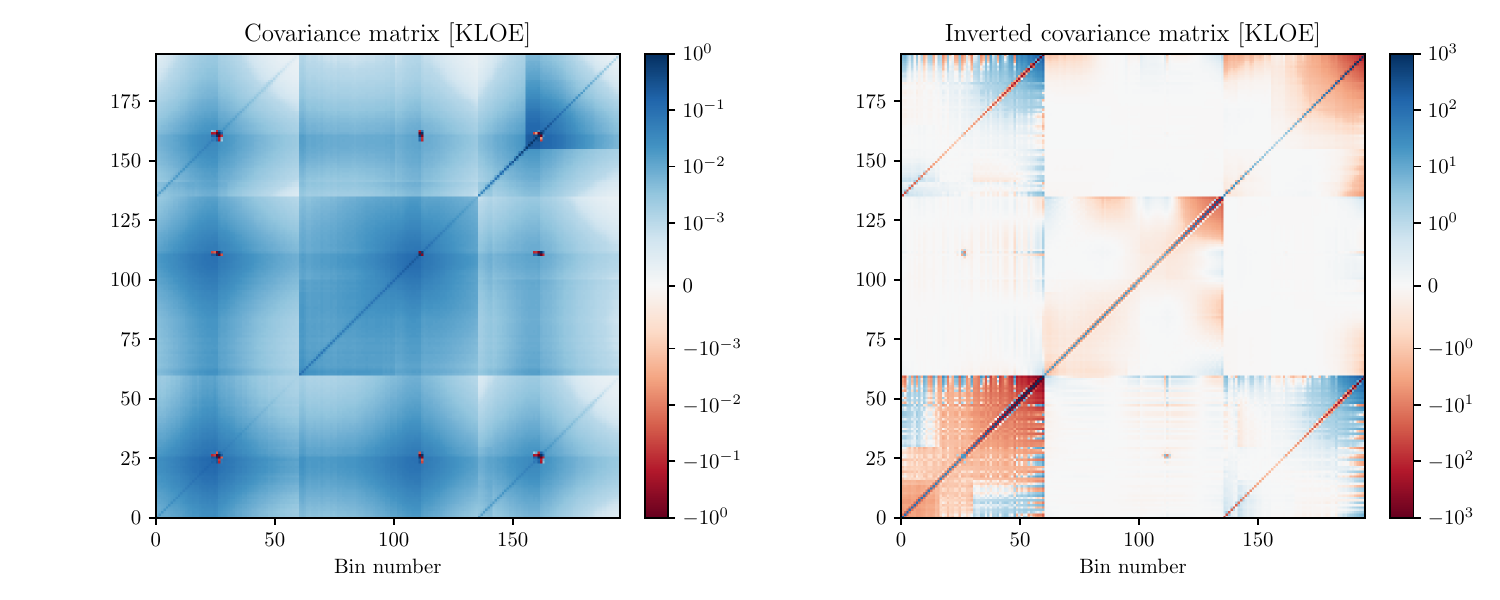}
		\caption{Total covariance matrix and its inverse, plotted below $1\GeV$, for the pion {VFF} data from KLOE~\citePIPIfromKLOE{}.}
		\label{fig:data-F1-KLOE-cov-inverted}
	\end{figure*}
	
	The statistical uncertainty is provided as a full covariance matrix. Systematic uncertainties are reported as eleven separate, named sources---covering selection efficiency, background estimation, {FSR} modeling, and luminosity determination---each applied as a fully correlated contribution over the relevant energy range. These are added independently to the total systematic covariance matrix.
	The total covariance matrix along with its inverse is shown in Fig.~\ref{fig:data-F1-BaBar-cov-inverted}.

	\subsection{The pion vector form factor from CMD-3}

	The {CMD}-3 experiment~\citePIPIfromCMD{} provides $|\FpiV(s)|^2$ from three separate run periods (2013, 2018, 2020), which we concatenate into a single data set. Unlike {BaBar} and {KLOE}, {CMD}-3 publishes the dressed form factor $|\hat{F}_\pi^V(s)|^2$ directly---that is, with the VP already included---rather than the bare cross section. We therefore apply  the VP correction from Ref.~\cite{Ignatov:VP}.
	
	Statistical uncertainties are provided as uncorrelated (point-by-point), while the systematic uncertainty is quoted as a single flat value of $0.7\%$, applied in a fully correlated manner across all energy bins.
    The total covariance matrix along with its inverse is shown in Fig.~\ref{fig:data-F1-CMD3-cov-inverted}.

	\subsection{The pion vector form factor from KLOE}

	The {KLOE} collaboration has published four measurements of the $e^+e^- \to \pipi$ cross section via the {ISR} method: KLOE08~\cite{KLOE:2008fmq}, KLOE10~\cite{KLOE:2010qei}, KLOE12~\cite{KLOE:2012anl}, and the KLOE-2 combination KLOE17~\cite{KLOE-2:2017fda}. The latest combination, KLOE17, provides a single joint covariance matrix (encompassing both statistical and systematic contributions) for the three earlier data sets simultaneously. We use this combination as our ``{KLOE}'' data set, and refer to it as such throughout.
	
	The {KLOE} data covers only the region below $1\GeV$, which needs to be accounted for when comparing $\chi^2$ contributions across experiments; see Sec.~\ref{sec:results}. The conversion from the bare cross section to $|\FpiV(s)|^2$ follows the same {FSR}-correction procedure as for {BaBar}.
	The total covariance matrix along with its inverse is shown in Fig.~\ref{fig:data-F1-KLOE-cov-inverted}.

    \subsection{Covariance matrix structure}
    \label{ssec:modes_covariance}
    
    \paragraph{Decomposition.}
        Each data set's covariance matrix $\text{Cov}_{ij}$ can be decomposed in terms of an orthonormal basis of eigenvectors $u_k$ (for eigenvalues $\lambda_k$)~\cite{Cowan:1998}
\begin{equation}
    \text{Cov}=\sum_k \lambda_k u_k u^T_k\,, \qquad u_k^Tu_l=\delta_{kl}\,.
\end{equation}
The eigenvalues $\lambda_k$ encode information about how well a certain pattern is constrained, i.e., a small $\lambda_k$ means that particular pattern is well constrained, while a large $\lambda_k$ tells us the opposite. We can rewrite the residuals of a given fit to data $r_i=f(x_i)-y_i$, with the fit $f(x_i)$, in terms of the eigenvectors $u_k$,
\begin{equation}
    r=f(x)-y=\sum_k a_k u_k\,, \quad a_k=u_k^Tr.
\end{equation}
In this basis the $\chi^2$ can be written as
\begin{equation}
    \chi^2=r^T\text{Cov}^{-1}r=\sum_k \frac{a_k^2}{\lambda_k}\,.
\end{equation}
This relation tells one directly why some deviations are cheap and some are expensive in terms of $\chi^2$. Say, a given fit has a deviation from the data that has a large projection $a_k$ for a mode $k$. If $\lambda_k$ is large, this deviation is discounted. On the opposite side, small $\lambda_k$ can enhance certain deviations. To decide whether a mode is discounted or not, one can switch from the covariance matrix to the correlation matrix.
In the covariance basis a large eigenvalue $\lambda_k$ means that a deviation along $u_k$ is cheap only relative to the errors of the data points on which the mode lives.
To obtain an absolute measure we divide each residual by its own uncertainty, $\bar r_i \equiv r_i/\sigma_i$, which is the pull, and decompose the correlation matrix
$\bar C_{ij} \equiv \text{Cov}_{ij}/(\sigma_i\sigma_j) $, with $\text{Cov}_{ii}\equiv\sigma_i^2$. We can perform the same decomposition as before to obtain
\begin{equation}
  \chi^2 = \bar r^T \bar C^{-1} \bar r = \sum_k \frac{\bar a_k^2}{\bar \lambda_k}\,,\qquad \bar a_k=\bar u_k^T \bar r\,,
  \label{eq:corr_decomp_chi}
\end{equation}
with the eigenvectors of the correlation matrix ($\bar u_k$) and the corresponding eigenvalues ($\bar \lambda_k$). The eigenvalues have to sum up to $N$, the number of points in the experiment, because $\text{Tr}\,\bar C=N$. We can compare Eq.~\eqref{eq:corr_decomp_chi} with the uncorrelated $\chi^2$,
\begin{equation}
    \chi^2_{\text{uncorr}} = \bar r^T \bar r
    =\sum_{k}\bar a_k^2\,,
\end{equation}
which shows that $\bar \lambda_k$ is directly the discount of mode $k$:
modes with $\bar \lambda_k > 1$ are cheaper than for uncorrelated errors, modes with $\bar \lambda_k < 1$ are more expensive.
The eigenmodes of $\bar C$ differ from those of $C$, only the total $\chi^2$ is the same in both bases.

\begin{figure}[t]
	\centering
	\includegraphics[width=\linewidth]{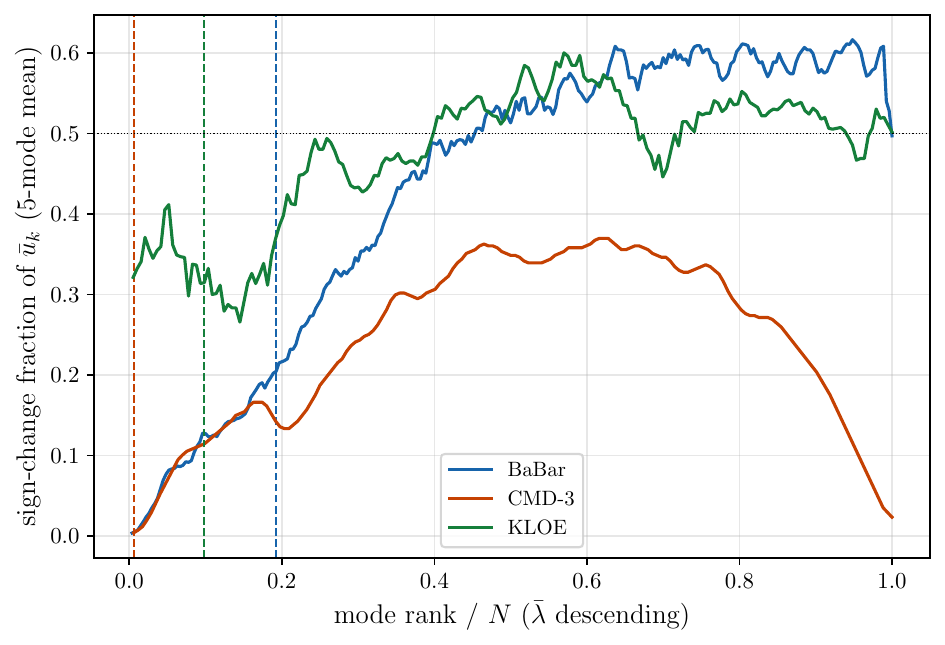}
	\caption{Analysis of modes of the covariance matrix of the three experiments in terms of sign-change fractions. Vertical dashed lines mark the region of discounted modes with $\bar\lambda_k>1$; see text for details.}
	\label{fig:corr_modes_sgncf}
\end{figure}

\paragraph{Sign-change fraction.}
The sign-change fraction is defined as 
\begin{align}
\rho_k &= \frac{1}{N-1}\sum_{i=1}^{N-1} s_{k,i}\,,\notag\\
s_{k,i} &=
\begin{cases}
1, & \operatorname{sgn}(\bar u_{k,i+1}) \neq \operatorname{sgn}(\bar u_{k,i})\\[2pt]
0, & \text{otherwise}
\end{cases}\,,
\end{align}
with the number of points in a given experiment $N$ and where $\rho_k \in [0,1]$. For convenience, in Fig.~\ref{fig:corr_modes} we show an averaged value defined as
\begin{align}
\bar\rho_k &= \frac{1}{|W_k|}\sum_{l \in W_k}\rho_l\,,\notag\\
W_k &= \{\,l : |l-k| \le 2,\ 1 \le l \le N\,\}\,,
\end{align}
where we average over five modes. The sign-change fractions for the three experiments are shown in Fig.~\ref{fig:corr_modes_sgncf}. $\rho_k$ is a meaningful measure of smoothness only if the
eigenmodes of the correlation matrix are well defined and ordered by
smoothness. This is the case for BaBar. Its statistical uncertainties are
correlated between neighboring points, which yields a clear ordering from
smooth modes at large $\bar \lambda_k$ to rough modes at small $\bar\lambda_k$.

For CMD-3, the statistical uncertainties are uncorrelated and the systematic
uncertainty is assumed to be fully correlated. The correlation matrix therefore has a single
large eigenvalue, associated with the normalization-like mode, while all other
eigenvalues lie between $0.54$ and $0.99$. Since these are nearly degenerate,
the corresponding eigenvectors are not uniquely defined, and their sign-change
fraction carries no physical information.

For KLOE, the three subsets KLOE08, KLOE10, and KLOE12 are measured at nearly
the same energies. Neighboring points in the combined data vector thus often
belong to different subsets, so that modes acting on a single subset appear
rough even if they are smooth within that subset.
For CMD-3 and KLOE, the relevant information is therefore the number of
discounted modes rather than their shape.

\section{General fit features and resonance poles}
\label{app:features}

In its present form, the model described in Sec.~\ref{sec:formalism} still exhibits
systematic deficiencies in the description of the inelastic data, as reflected by the $\chi^2$ values in the respective distributions in Fig.~\ref{fig:below_1GeV_alone}. We believe that improvements would require allowing for LHCs in the $\Tcal$-matrix, see Sec.~\ref{sec:background_potential}, but it is instructive to investigate where the current description leaves most room for improvement. 

The dominant
contributions of these deficiencies to the total $\chi^2$ arise from $\sigma_{e^+e^-\to 4\pi}$ and
$|f_{\pi^0\omega}|^2$, whereas deviations in the normalizations of the
transition form factors contribute little by comparison. In particular, the
left flank of the $\sigma_{e^+e^-\to 4\pi}$ cross section cannot be reproduced perfectly
in a simultaneous fit to all data. Although this is by far the most
model-dependent channel, its shape can be reproduced if the $4\pi$ data are
weighted in the same way as the $\pi\pi$ data before, at the expense of a worse
description of all other channels, most notably $\pi\pi$. The same holds for
each of the cross sections considered: the model is able to reproduce every
individual energy dependence, but not all of them within one common fit. In
particular, each pion VFF data set can be described at the
level of its quoted uncertainties if the inelastic data are discarded.

\begin{figure}[t]
    \centering
    \includegraphics[width=\linewidth]{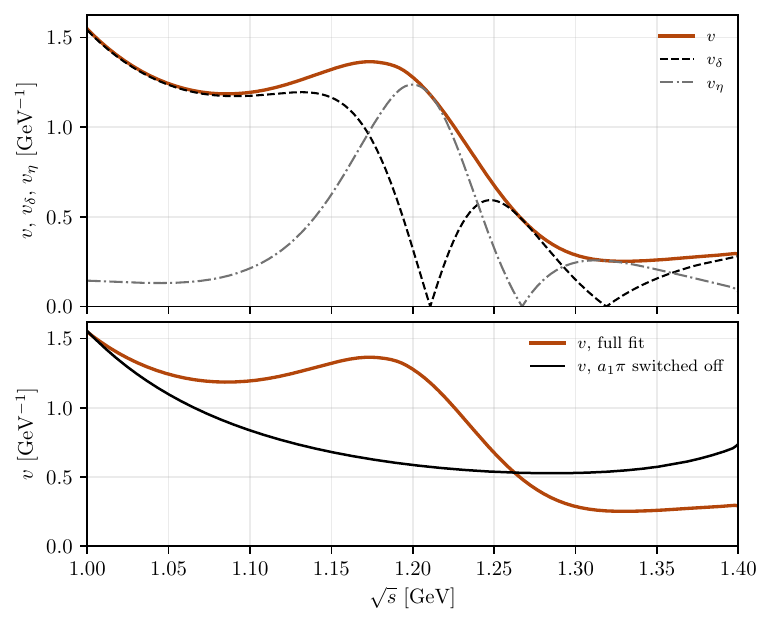}
    \caption{Speed $v$ and its decomposition in the region where we observe an additional energy dependence (top) as well as speed if the effective $4\pi$ channel is turned off (bottom). Curves calculated from a fit taken from the ensemble of Fit~\#4.}
    \label{fig:shoulder_speed}
\end{figure}

A further feature common to all fits is a local energy dependence around
$(1.1$--$1.2)\GeV$, which appears with varying strength in every fit, including
fits outside the ensembles presented in Figs.~\ref{fig:FIT1_curves}, \ref{fig:FIT2_curves}, \ref{fig:FIT3_curves}, and~\ref{fig:FIT4_curves}. To understand the origin of this feature we turn to the ``speed'' of the amplitude~\cite{Hohler:1992ru, Hohler:1993lbk} 
\begin{align}
    v=\left| \frac{d \mathcal{M}_{11}}{ds} \right|=\left|\frac{1}{2i} \frac{d (S_{11})}{ds} \right|&= \left|\eta\frac{d\delta_1^1}{ds} \right|+\frac{1}{2}\left|\delta_1^1 \frac{d\eta}{ds} \right|\notag\\
    &\equiv v_{\delta}+v_{\eta}\,,
\end{align}
with the pion--pion $\Scal$-matrix element $S_{11}$, its elasticity $\eta=|S_{11}|$, the pion scattering phase $\delta_1^1$, and $\mathcal{M}_{11}$ defined as in Eq.~\eqref{eq:m_disc}. The speed $v$ and its decomposition are shown in Fig.~\ref{fig:shoulder_speed}.

We observe that the rise at $\simeq 1.2\GeV$ is driven by the elasticity. In this energy region the effective $4\pi$ channel $a_1\pi$ opens up rapidly. To test whether the rise in speed can be explained by the opening of the $a_1\pi$ channel, we plot the speed $v$ once with and without the channel $a_1\pi$ (all couplings set to zero). As can be seen from Fig.~\ref{fig:shoulder_speed}, the rise completely disappears from the curve. 
We attribute this strong rise in elasticity to our modeling choices for the effective $4\pi$ channels.

In principle, the speed $v$ can be used to extract information about the resonance positions, which we cannot derive from our model parameters directly, since the bare mass parameter $m$ is heavily renormalized by the real part of the self energies $\Pi_i$ as well as the mixing with the other resonances. To that end we note that in almost every single fit, the third (and fourth) resonance has a mass parameter $m_{3/4}$ of multiple tens of $\GeV$. However, checking the influence of the self energies, this parameter can still create zeros in the real part of the denominator of the model at $\simeq 1\GeV$. The proper way to extract information on the resonances would be a pole search on the unphysical sheets of the model, an analysis that we postpone to future work.  

 Instead, we note that we consistently find three peaks in the ensemble Fit~\#4 using the speed method,
 which comprises a peak check and a check of rotation in the Argand plot (a typical resonance should have a small spread in radius). We observe the $\rho(770)$ at a pole position $\sqrt{s_\rho}=\big[\num{761.1 \pm 0.8} - \frac{i}{2}\num{145.2 \pm0.8}\big]\MeV$, in perfect agreement with Refs.~\cite{Garcia-Martin:2011nna,Hoferichter:2023mgy} (the uncertainties only cover the spread observed within the Fit~\#4 ensemble). Furthermore, we find two peaks in the speed centered around $M=\num{1567\pm34}\MeV$ with a full-width-at-half-maximum (FWHM) of $\Gamma=\num{296\pm77}\MeV$ and $M=\num{2003\pm60}\MeV$ with FWHM $\Gamma=\num{375\pm71}\MeV$, respectively.
 We emphasize that such an extraction cannot replace the proper analytic continuation, to obtain a rigorous spectroscopic understanding of the states besides the $\rho(770)$, but take these simplified extractions as a  consistency check that our model reproduces the expected number of resonance states.

\bibliographystyle{utphysmod.bst}
\balance
\bibliography{refs}

\end{document}